\documentclass[11pt]{article}

\usepackage[margin=1in]{geometry}
\usepackage{amsmath,amssymb,amsthm,mathtools}
\usepackage{booktabs,array,tabularx,multirow}
\usepackage{algorithm,algpseudocode}
\usepackage[dvipsnames,table]{xcolor}
\usepackage{graphicx}
\usepackage{enumitem}
\usepackage{caption}
\usepackage{placeins}
\usepackage{tikz}
\usetikzlibrary{arrows.meta,positioning,calc,fit}
\usepackage[numbers,sort&compress]{natbib}
\usepackage[colorlinks=true,linkcolor=blue!60!black,citecolor=green!40!black,urlcolor=blue!60!black]{hyperref}
\usepackage[capitalise,nameinlink]{cleveref}

\newcolumntype{P}[1]{>{\raggedright\arraybackslash}p{#1}}
\newcolumntype{L}{>{\raggedright\arraybackslash}X}
\renewcommand{\arraystretch}{1.22}
\definecolor{tabnavy}{HTML}{1E3A5F}
\definecolor{tabheadbg}{HTML}{EAF0F7}
\definecolor{tabstripe}{HTML}{F7F9FC}
\definecolor{tabhl}{HTML}{E6F3EE}
\definecolor{tabrule}{HTML}{B8C7D9}
\newcommand{\thead}[1]{\textbf{\color{tabnavy}#1}}
\newcommand{\ttoprule}{\arrayrulecolor{tabnavy}\specialrule{1.15pt}{0pt}{0pt}\arrayrulecolor{tabrule}}
\newcommand{\tmidrule}{\arrayrulecolor{tabnavy}\specialrule{0.7pt}{0pt}{0pt}\arrayrulecolor{tabrule}}
\newcommand{\tbottomrule}{\arrayrulecolor{tabnavy}\specialrule{1.15pt}{0pt}{0pt}\arrayrulecolor{black}}
\newcommand{\tsep}{\arrayrulecolor{tabrule}\specialrule{0.4pt}{0pt}{0pt}\arrayrulecolor{tabrule}}

\theoremstyle{plain}
\newtheorem{theorem}{Theorem}

\newtheorem{corollary}{Corollary}[theorem]
\newtheorem{proposition}{Proposition}[theorem]
\theoremstyle{definition}
\newtheorem{definition}{Definition}
\newtheorem{assumption}{Assumption}
\crefname{assumption}{Assumption}{Assumptions}

\newtheorem{problem}{Problem}
\newtheorem{openproblem}{Open Problem}
\theoremstyle{remark}
\newtheorem{remark}{Remark}[theorem]

\providecommand{\C}{\mathbb{C}}
\renewcommand{\C}{\mathbb{C}}
\newcommand{\R}{\mathbb{R}}
\newcommand{\Z}{\mathbb{Z}}
\newcommand{\T}{\mathbb{T}}
\newcommand{\D}{\mathbb{D}}
\newcommand{\Hilb}{\mathcal{H}}
\newcommand{\Sym}{\operatorname{Sym}}
\newcommand{\supp}{\operatorname{supp}}
\newcommand{\rms}{\operatorname{rms}}
\newcommand{\ReNum}{\mathrm{Re}}
\newcommand{\op}{\mathrm{op}}
\newcommand{\inj}{\mathrm{inj}}
\newcommand{\prodn}{\mathrm{prod}}
\newcommand{\csym}{c_{\mathrm{sym}}}
\newcommand{\Pacc}{P_{\mathrm{accept}}}

\newcommand{\wrap}{\operatorname{wrap}}
\providecommand{\ket}[1]{|#1\rangle}
\providecommand{\bra}[1]{\langle #1|}

\newcommand{\qmeter}[2]{%
  \node[draw=black,fill=white,minimum width=0.58cm,minimum height=0.46cm,inner sep=0pt] (#1) at (#2) {};
  \draw[line width=0.55pt] ($(#1.south)+(-0.18,0.12)$) arc[start angle=160,end angle=20,radius=0.19cm];
  \draw[line width=0.55pt,-{Stealth[length=2.8pt]}] ($(#1.south)+(0,0.09)$) -- ($(#1.north)+(0.13,-0.10)$);
}

\title{Dyson Carleman Quantum Algorithm \\for nonlinear differential equations}

\author{Mehul Pandita$^{1,2}$, Soumyadip Das$^{1}$, Frederic Cadet$^{2,3}$, Pejman Rowshan Farzad$^{1}$ \\ and Jingbo B.\ Wang$^{1}$\\[6pt]
\small $^{1}$Centre for Quantum Information, Simulation and Algorithms,\\
\small The University of Western Australia, Perth, Australia\\
\small $^{2}$University Paris City \& University of Reunion, France\\
\small $^{3}$PEACCEL, Quantum for Biologics, Paris, France}
\date{}

\begin{document}
\maketitle

\begin{abstract}
Quantum algorithms for nonlinear fluid partial differential equations face two obstacles: compilation overhead from diffusive stiffness, spectral shifts, and intrinsic mathematical barriers of linearizing nonlinear dynamics. Existing quantum lower bounds rely on chaos or inviscid instability and leave globally dissipative, non-chaotic viscous flows uncharacterized, while finite-dimensional Carleman convergence criteria degenerate in the continuum limit. We tackle both obstacles for periodic 1D viscous Burgers and 2D viscous vorticity Navier--Stokes equations. Compiling the terminating interaction-picture Dyson--Carleman series on a dealiased Fourier--Galerkin register with zero-mode padding removes linear-system inversion, history-state dilution, spectral shifts, and grid-resolution stiffness, while achieving evaluated normalizations within $1.1\times$--$1.5\times$ of a provable two-copy operator-norm floor that strictly exceeds the physical product-state norm. We also show that fixed-copy heat-base quantum homotopy is algebraically identical to Carleman linearization without classical base-flow access. With compilation errors reduced below $10^{-4}$, we characterize the surviving truncation wall through Cole--Hopf zeros, proving finite-time divergence despite global stability, and prove via phase covariance and Nevanlinna's Two-Constants theorem that every holomorphic quantum circuit suffers degree-independent exponential post-selection collapse past this pole even though physical state distinguishability remains uniformly bounded. Finally, we prove that continuum integral observables remain analytic strictly further in time up to a wider contour-pinch horizon (moving the 1D Burgers horizon from $t_* = 0.973$ to $T_{\mathrm{pinch}} \approx 1.77$, a $\approx 1.8\times$ extension) with grid-independent readout complexity. Four gate-level circuits are compiled and verified by exact statevector and noiseless shot-sampling simulation.
\end{abstract}

% =============================================================================
% SECTION 1: INTRODUCTION
% =============================================================================
\section{Introduction}
\label{sec:intro}

Many problems in fluid mechanics, transport, and geophysical dynamics reduce to integrating a nonlinear dissipative partial differential equation (PDE), with the one-dimensional viscous Burgers equation and the two-dimensional incompressible Navier--Stokes equations serving as canonical prototypes. Quantum algorithms can store an $N$-point spatial field in $O(\log N)$ qubits and act on it coherently, and quantum linear-system and linear-ODE solvers make this representation powerful for linear dynamics. Because unitary evolution is linear, however, nonlinear dynamics require a linear embedding. Carleman linearization introduces tensor powers $u^{\otimes m}$ of the state and truncates the resulting infinite linear hierarchy at degree $K$, underlying the first efficient quantum algorithm for dissipative quadratic ODEs~\cite{Liu2021PNAS} as well as a rapidly growing body of subsequent refinements~\cite{Krovi2023Quantum,An2023CMP,Wu2025SISC,Jennings2026General,Jennings2025CFD,Berntson2026Plasma,Gakkhar2026Semigroups,Wang2026Pivot,Li2026FastForward,Sabharwal2026PMR,Kanno2026LBM,Ueno2026Obstacle,Setty2025QSVT,Sanavio2024ADR}. Parallel homotopy perturbation and homotopy analysis methods (HPM/HAM) linearize around a base flow~\cite{Xue2021QHPM,Xue2024QHAM,Bharadwaj2025QHA,Choi2026LHAM,Yuan2026FOQHAM,Tan2026CompressibleNS}, while near-term hardware demonstrations rely on classical variational optimization~\cite{daCostaJesus2026,Mastorakis2025,Demirdjian2026VQLS}, classical nonlinear updates reloaded each step~\cite{Quanscient2026LBM}, or classical linearizing transforms~\cite{Tousi2025ColeHopf}.

Across this 2021--2026 literature (\Cref{tab:landscape}), two fundamentally distinct obstacles have remained entangled. First, \emph{compilation and discretization overhead} (Layer~1): direct finite-difference Carleman and homotopy circuits inherit diffusive stiffness ($\|D_2\| = \Theta(k_{\max}^2)$) in block-encoding norms or linear-system condition numbers~\cite{Setty2025QSVT,Sanavio2024ADR,Sabharwal2026PMR,Tan2026CompressibleNS}, while indefinite off-diagonal Carleman couplings force stabilizing spectral shifts $e^{\delta_{\mathrm{sh}} T}$ in LCHS and Lindblad solvers (reaching $6.1\times 10^{15}$ in~\cite{Yuan2026FOQHAM}). Lattice-Boltzmann Carleman QSVT circuits~\cite{Kanno2026LBM,Ueno2026Obstacle} avoid $k_{\max}$ in their block-encoding norm, but pay it through acoustic time-stepping $N_t \propto N_x$ ($d_{\mathrm{QSVT}} = 71{,}001$). Yuan et al.~\cite[Sec.~3.4]{Yuan2026FOQHAM} explicitly flag removing this overhead via spectral bases, an interaction picture, or structured block encodings as an open problem.

Second, \emph{intrinsic mathematical barriers in non-chaotic viscous fluids} (Layer~2): finite-dimensional Carleman convergence criteria ($R < 1$, $R_P < 1$, $R_r < 1$) degenerate in the PDE continuum limit $N \to \infty$~\cite{Liu2021PNAS,An2023CMP,Wu2025SISC,Jennings2026General,Wang2026Pivot}, and semigroup relative-bound methods fail for standard second-order viscosity, requiring sixth-order hyperviscosity $\Delta^3$~\cite{Gakkhar2026Semigroups}. Meanwhile, existing quantum lower bounds~\cite{Lewis2024Quantum,Ameri2026LowerBounds} rely on real-space state discrimination (chaos or inviscid instability) and yield no obstruction for globally dissipative, non-chaotic viscous flows---a gap explicitly left open in~\cite[Sec.~5]{Lewis2024Quantum} and~\cite[Sec.~6]{Ameri2026LowerBounds}. Conformal-map LCU fixes~\cite{Zhu2026AnalyticContinuation} likewise leave their post-selection 1-norm unbounded past complex singularities.

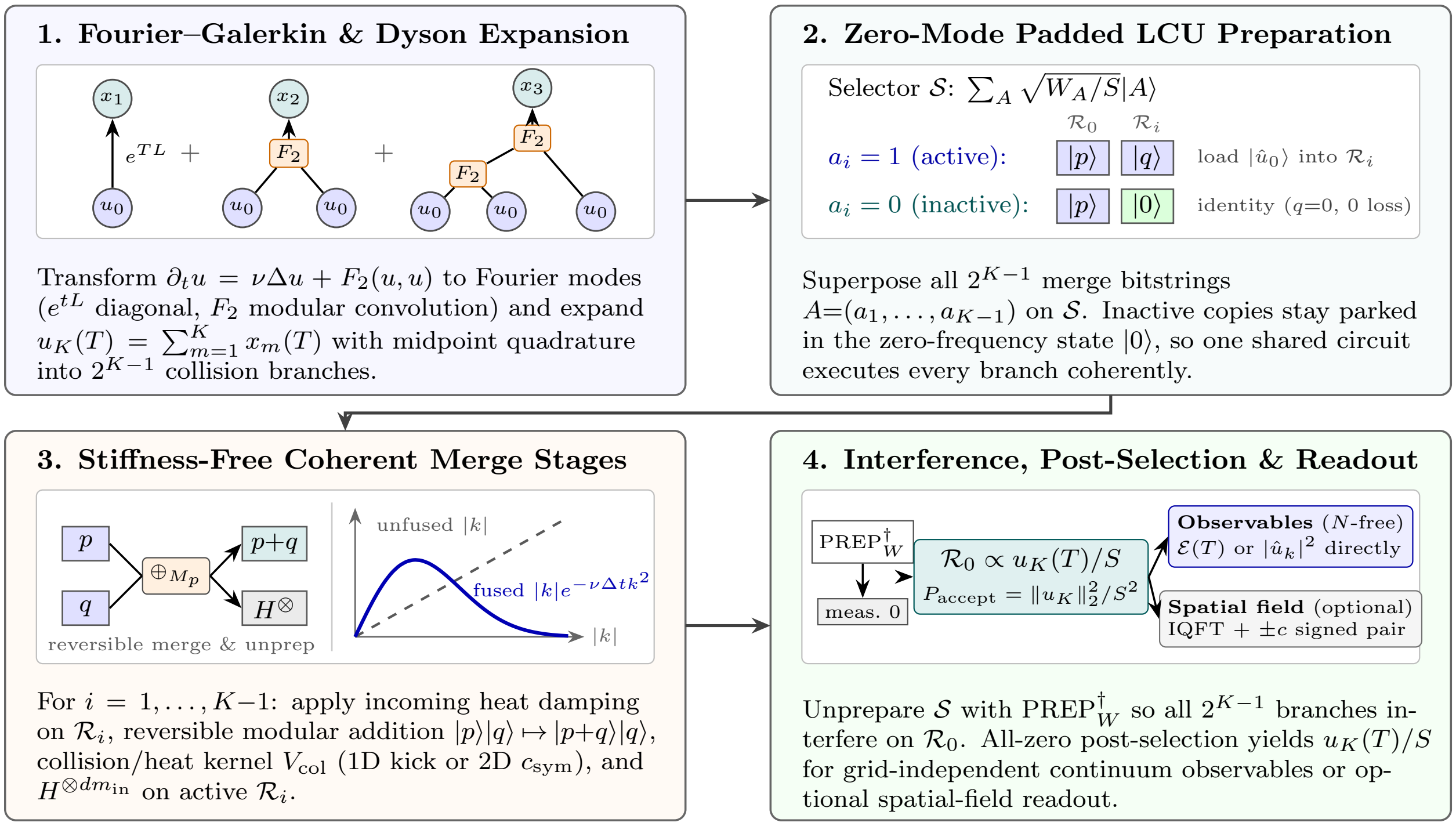
\begin{figure}[!t]
\centering
\resizebox{\textwidth}{!}{%
\begin{tikzpicture}[
  font=\footnotesize,
  box/.style={draw=black!60, rounded corners=3.5pt, line width=0.65pt, fill=white, inner sep=0pt},
  hdr/.style={font=\footnotesize\bfseries, anchor=west},
  sub/.style={font=\scriptsize, align=left, text width=7.12cm, anchor=north west},
  flow/.style={-{Stealth[length=6pt,width=5pt]}, line width=0.95pt, draw=black!75},
  mini/.style={line width=0.65pt},
  slot/.style={draw=black!65, line width=0.5pt, minimum width=0.58cm, minimum height=0.38cm, font=\scriptsize, inner sep=1pt},
  nodec/.style={circle, draw=black!70, fill=blue!12, line width=0.55pt, inner sep=1.2pt, font=\tiny}
]
  % ==================== BOX 1: Top-Left (Step 1) ====================
  \draw[box, fill=blue!3] (0, 4.75) rectangle (7.6, 9.10);
  \node[hdr] at (0.22, 8.76) {1. Fourier--Galerkin \& Dyson Expansion};

  % Mini-visual 1: Dyson collision trees (x1, x2, x3)
  \begin{scope}[shift={(0.35, 6.50)}]
    \draw[draw=black!25, fill=white, rounded corners=2pt] (0,0) rectangle (6.9, 1.94);
    % x1 branch
    \node[nodec] (t1a) at (0.85, 0.34) {$u_0$};
    \node[nodec, fill=teal!15] (t1b) at (0.85, 1.56) {$x_1$};
    \draw[mini, ->, >=Stealth] (t1a) -- node[right, font=\tiny] {$e^{TL}$} (t1b);

    % x2 branch
    \node[nodec] (t2a) at (2.30, 0.34) {$u_0$};
    \node[nodec] (t2b) at (3.35, 0.34) {$u_0$};
    \node[draw=orange!80!black, fill=orange!15, rounded corners=1.5pt, font=\tiny, inner sep=1.8pt] (f2a) at (2.82, 0.95) {$F_2$};
    \node[nodec, fill=teal!15] (t2c) at (2.82, 1.56) {$x_2$};
    \draw[mini] (t2a) -- (f2a);
    \draw[mini] (t2b) -- (f2a);
    \draw[mini, ->, >=Stealth] (f2a) -- (t2c);

    % x3 branch (left-branching comb)
    \node[nodec] (t3a) at (4.40, 0.30) {$u_0$};
    \node[nodec] (t3b) at (5.25, 0.30) {$u_0$};
    \node[nodec] (t3c) at (6.25, 0.30) {$u_0$};
    \node[draw=orange!80!black, fill=orange!15, rounded corners=1.5pt, font=\tiny, inner sep=1.5pt] (f3a) at (4.82, 0.72) {$F_2$};
    \node[draw=orange!80!black, fill=orange!15, rounded corners=1.5pt, font=\tiny, inner sep=1.5pt] (f3b) at (5.54, 1.12) {$F_2$};
    \node[nodec, fill=teal!15] (t3d) at (5.54, 1.68) {$x_3$};
    \draw[mini] (t3a) -- (f3a);
    \draw[mini] (t3b) -- (f3a);
    \draw[mini] (f3a) -- (f3b);
    \draw[mini] (t3c) -- (f3b);
    \draw[mini, ->, >=Stealth] (f3b) -- (t3d);

    \node[font=\scriptsize, text=black!65] at (1.72, 0.95) {$+$};
    \node[font=\scriptsize, text=black!65] at (3.88, 0.95) {$+$};
  \end{scope}
  \node[sub] at (0.22, 6.32) {\raggedright
    Transform $\partial_t u = \nu\Delta u + F_2(u,u)$ to Fourier modes ($e^{tL}$ diagonal, $F_2$ modular convolution) and expand $u_K(T) = \sum_{m=1}^K x_m(T)$ with midpoint quadrature into $2^{K-1}$ collision branches.
  };

  % ==================== BOX 2: Top-Right (Step 2) ====================
  \draw[box, fill=teal!3] (8.55, 4.75) rectangle (16.15, 9.10);
  \node[hdr] at (8.77, 8.76) {2. Zero-Mode Padded LCU Preparation};

  % Mini-visual 2: Register-slot diagram (active vs inactive zero-mode)
  \begin{scope}[shift={(8.90, 6.50)}]
    \draw[draw=black!25, fill=white, rounded corners=2pt] (0,0) rectangle (6.9, 1.94);
    % Top row: selector + column headers
    \node[font=\scriptsize, anchor=west] at (0.16, 1.68) {Selector $\mathcal{S}$: $\sum_A \sqrt{W_A/S}\ket{A}$};
    \node[font=\tiny, text=black!65] at (3.14, 1.28) {$\mathcal{R}_0$};
    \node[font=\tiny, text=black!65] at (3.86, 1.28) {$\mathcal{R}_i$};

    % Active branch row
    \node[font=\scriptsize, anchor=west, text=blue!65!black] at (0.16, 0.90) {$a_i = 1$ (active):};
    \node[slot, fill=blue!12] at (3.14, 0.90) {$\ket{p}$};
    \node[slot, fill=blue!12] at (3.86, 0.90) {$\ket{q}$};
    \node[font=\tiny, anchor=west, text=black!75] at (4.28, 0.90) {load $\ket{\hat{u}_0}$ into $\mathcal{R}_i$};

    % Inactive branch row
    \node[font=\scriptsize, anchor=west, text=teal!65!black] at (0.16, 0.36) {$a_i = 0$ (inactive):};
    \node[slot, fill=blue!12] at (3.14, 0.36) {$\ket{p}$};
    \node[slot, fill=green!14] at (3.86, 0.36) {$\ket{0}$};
    \node[font=\tiny, anchor=west, text=black!75] at (4.28, 0.36) {identity ($q{=}0$, $0$ loss)};
  \end{scope}
  \node[sub] at (8.77, 6.32) {\raggedright
    Superpose all $2^{K-1}$ merge bitstrings {$A{=}(a_1,\dots,a_{K-1})$} on $\mathcal{S}$. Inactive copies stay parked in the zero-frequency state $\ket{0}$, so one shared circuit executes every branch coherently.
  };

  % ==================== BOX 3: Bottom-Left (Step 3) ====================
  \draw[box, fill=orange!4] (0, 0) rectangle (7.6, 4.35);
  \node[hdr] at (0.22, 4.01) {3. Stiffness-Free Coherent Merge Stages};

  % Mini-visual 3: Left = Draper merge, Right = Fused bounded kernel vs unfused |k|
  \begin{scope}[shift={(0.35, 1.75)}]
    \draw[draw=black!25, fill=white, rounded corners=2pt] (0,0) rectangle (6.9, 1.94);
    % Left sub-panel: modular frequency merge
    \node[slot, fill=blue!12, minimum width=0.52cm] (mp) at (0.55, 1.34) {$p$};
    \node[slot, fill=blue!12, minimum width=0.52cm] (mq) at (0.55, 0.62) {$q$};
    \node[draw=black!70, fill=orange!12, rounded corners=1.5pt, font=\tiny, inner sep=2.2pt] (madd) at (1.56, 0.98) {$\oplus_{M_p}$};
    \node[slot, fill=teal!14, minimum width=0.72cm] (ms) at (2.66, 1.34) {$p{+}q$};
    \node[slot, fill=black!8, minimum width=0.72cm] (mr) at (2.66, 0.62) {$H^{\otimes}$};
    \draw[mini] (mp.east) -- (madd.west);
    \draw[mini] (mq.east) -- (madd.west);
    \draw[mini, ->, >=Stealth] (madd.east) -- (ms.west);
    \draw[mini, ->, >=Stealth] (madd.east) -- (mr.west);
    \node[font=\tiny, text=black!65] at (1.62, 0.20) {reversible merge \& unprep};

    % Divider
    \draw[black!20, line width=0.5pt] (3.30, 0.14) -- (3.30, 1.80);

    % Right sub-panel: unfused |k| vs fused |k| e^{-a k^2} (|k| kept strictly inside white box)
    \begin{scope}[shift={(3.56, 0.30)}]
      \draw[->, >=Stealth, black!60, line width=0.5pt] (0,0) -- (2.56, 0) node[right, font=\tiny, inner sep=2pt] {$|k|$};
      \draw[->, >=Stealth, black!60, line width=0.5pt] (0,0) -- (0, 1.44);
      % Unfused linear |k|
      \draw[dashed, black!65, line width=0.8pt] (0,0) -- (2.32, 1.30);
      \node[font=\tiny, text=black!65, anchor=west] at (0.10, 1.24) {unfused $|k|$};
      % Fused bounded hump |k| e^{-a k^2}
      \draw[blue!70!black, line width=1.15pt, smooth, samples=30, domain=0:2.38]
        plot (\x, {2.10*\x*exp(-1.10*\x*\x)});
      \node[font=\tiny, text=blue!70!black, anchor=west] at (1.18, 0.56) {fused $|k|e^{-\nu\Delta t k^2}$};
    \end{scope}
  \end{scope}
  \node[sub] at (0.22, 1.57) {\raggedright
    For $i=1,\dots,K{-}1$: apply incoming heat damping on $\mathcal{R}_i$, reversible modular addition $\ket{p}\ket{q}\!\mapsto\!\ket{p{+}q}\ket{q}$, collision/heat kernel $V_{\mathrm{col}}$ (1D kick or 2D $\csym$), and $H^{\otimes d m_{\mathrm{in}}}$ on active $\mathcal{R}_i$.
  };

  % ==================== BOX 4: Bottom-Right (Step 4) ====================
  \draw[box, fill=green!4] (8.55, 0) rectangle (16.15, 4.35);
  \node[hdr] at (8.77, 4.01) {4. Interference, Post-Selection \& Readout};

  % Mini-visual 4: Post-selection -> R0 -> two-output fork
  \begin{scope}[shift={(8.90, 1.75)}]
    \draw[draw=black!25, fill=white, rounded corners=2pt] (0,0) rectangle (6.9, 1.94);
    % PREP^\dagger + meters
    \node[draw=black!70, fill=white, font=\tiny, inner sep=2.2pt] (up) at (0.68, 1.36) {$\mathrm{PREP}_W^\dagger$};
    \node[draw=black!70, fill=black!6, font=\tiny, inner sep=2.2pt] (ps) at (0.68, 0.58) {meas.\ $0$};
    \draw[mini, ->, >=Stealth] (up) -- (ps);

    % R0 output box
    \node[draw=teal!70!black, fill=teal!12, rounded corners=2pt, font=\scriptsize, align=center, inner sep=2.6pt] (r0) at (2.56, 0.97) {$\mathcal{R}_0 \propto u_K(T)/S$\\[1pt]\tiny $\Pacc=\|u_K\|_2^2/S^2$};
    \draw[mini, ->, >=Stealth] (1.22, 0.97) -- (r0.west);

    % Fork to two readouts
    \node[draw=blue!65!black, fill=blue!7, rounded corners=2pt, font=\tiny, align=left, inner sep=2.6pt] (obs) at (5.46, 1.42) {\textbf{Observables} ($N$-free)\\$\mathcal{E}(T)$ or $|\hat{u}_k|^2$ directly};
    \node[draw=black!55, fill=black!4, rounded corners=2pt, font=\tiny, align=left, inner sep=2.6pt] (fld) at (5.46, 0.50) {\textbf{Spatial field} (optional)\\IQFT + $\pm c$ signed pair};
    \draw[mini, ->, >=Stealth] (r0.east) -- (obs.west);
    \draw[mini, ->, >=Stealth] (r0.east) -- (fld.west);
  \end{scope}
  \node[sub] at (8.77, 1.57) {\raggedright
    Unprepare $\mathcal{S}$ with $\mathrm{PREP}_W^\dagger$ so all $2^{K-1}$ branches interfere on $\mathcal{R}_0$. All-zero post-selection yields $u_K(T)/S$ for grid-independent continuum observables or optional spatial-field readout.
  };

  % ==================== FLOW CONNECTORS ====================
  % Step 1 -> Step 2
  \draw[flow] (7.6, 6.925) -- (8.55, 6.925);
  % Step 2 -> Step 3 (clean stepped Z-connector through horizontal gutter)
  \draw[flow] (12.35, 4.75) -- (12.35, 4.55) -- (3.80, 4.55) -- (3.80, 4.35);
  % Step 3 -> Step 4
  \draw[flow] (7.6, 2.175) -- (8.55, 2.175);
\end{tikzpicture}}
\caption{\textbf{Overview of the interaction-picture Dyson--Carleman quantum algorithm.} Starting from a periodic viscous fluid PDE (Step~1), the algorithm superposes all $2^{K-1}$ collision branches via zero-mode padded LCU preparation (Step~2), applies $K-1$ stiffness-free coherent merge stages using reversible modular addition and bounded collision/heat kernels (Step~3), and interferes all branches onto $\mathcal{R}_0$ upon all-zero post-selection for continuum-observable or spatial-field readout (Step~4).}
\label{fig:overview}
\end{figure}

\paragraph{This work.}
We disentangle Layer~1 from Layer~2 by compiling the terminating interaction-picture Dyson--Carleman series (whose Picard/homotopy recursion is due to Xue--Wu--Guo~\cite{Xue2021QHPM}),
\begin{equation}
  u_K(T) = \sum_{m=1}^K x_m(T), \qquad x_1(T) = e^{TL}u_0, \qquad x_m(T) = \sum_{i+j=m}\int_0^T e^{(T-s)L} F_2\bigl(x_i(s), x_j(s)\bigr)\,ds,
  \label{eq:dc_intro}
\end{equation}
directly onto a dealiased Fourier--Galerkin register where diffusion $e^{tL}$ is diagonal and contractive (\Cref{fig:overview}). Eliminating these Layer~1 overheads reduces all compilation and discretization errors below $10^{-4}$ and exposes the true Layer~2 barriers: an exact complex-amplitude Cole--Hopf convergence wall, a degree-independent holomorphic post-selection no-go theorem separated from bounded physical distinguishability, and a wider contour-pinch horizon with grid-independent readout for continuum integral observables.

\paragraph{Main results.}
Our results fall into five groups (summarized by scope and generality in \Cref{tab:scope}):
\begin{enumerate}[label=\textbf{(\Roman*)},leftmargin=2.4em]
  \item \emph{Stiffness-free interaction-picture compilation (\Cref{thm:compilation}).} Parking inactive input copies in the zero-frequency state $\ket{0}$ compiles all $2^{K-1}$ branches of \eqref{eq:dc_intro} in one coherent pipeline with exact acceptance $\Pacc = \|u_K^{\mathrm{quad}}(T)\|_2^2/S^2$, avoiding linear-system inversion and stabilizing spectral shifts. Fusing $ik$ with $e^{-\nu\Delta t k^2}$ via a Gaussian-derivative Hubbard--Stratonovich LCU removes $k_{\max}$ stiffness in 1D ($\alpha_{\mathrm{fused}} = \min(\frac{1}{2\sqrt{\pi\nu\Delta t}}, \frac{M}{4})$), while Biot--Savart symmetrization cuts 2D merge-1 normalization by $\frac{8}{\sqrt{3}} \approx 4.62\times$ and raises $K=3$ acceptance $40$--$50\times$.
  \item \emph{Entangled-input block-encoding floor and homotopy equivalence (\Cref{thm:floor,thm:qham}).} Any state-independent two-copy unitary block encoding or CPTP instrument for a symmetric bilinear collision $B$ must satisfy $\alpha \ge \|B\|_{\op}$, which strictly exceeds the physical product-state norm $\|B\|_{\inj}$ by $\to \sqrt{3}$ (1D Burgers) and $\sqrt{8/3}$ (2D NS); our evaluated normalizations sit within $1.1\times$--$1.5\times$ of this floor (1D Gaussian-weighted projection evaluated numerically; 2D $\csym$ compiled). Moreover, at fixed quantum copy budget $K$, expanding around the linear heat flow $u_{\mathrm{lin}}(t) = e^{tL}u_0$ is algebraically identical to order-$K$ Carleman linearization; claimed dimensional or window gains in heat- or Oseen-base quantum homotopy strictly require classical base-flow access (\Cref{cor:classical_access}).
  \item \emph{Exact continuum complex-singularity wall (\Cref{thm:wall} and \Cref{cor:darboux}).} For periodic 1D viscous Burgers ($u_0 = \varepsilon A\sin x$), Cole--Hopf $\varphi$-zeros and Hurwitz's theorem yield the exact asymptotic floor $\lim_{t\to\infty}\rho(t) = 2j_{0,1}\nu/A \approx 4.81\,\nu/A$ (with $L^2$ Darboux law $m^{-1/4}\rho^{-m}$), proving finite-time Carleman divergence whenever $A/\nu > 2j_{0,1}$ despite global exponential stability. A numerical 2D viscous Navier--Stokes analogue exhibits the same wall ($t_*^{\mathrm{2D}} \approx 2.3$).
  \item \emph{Holomorphic post-selection no-go separated from bounded physics (\Cref{thm:nogo} and \Cref{prop:distinguish}).} For \emph{every} holomorphic (no-$O^\dagger$) coherent $K$-copy circuit---including plain Carleman, Dyson--Carleman, and conformal-map LCU resummations---approximating $u(T; z u_0)$ to accuracy $\delta$ on $[0,1]$ past a pole at $z_* = i\rho$ ($\rho < 1$), phase covariance and Nevanlinna's Two-Constants theorem enforce the degree-independent collapse $\Pacc(1) \le C\exp(-\Omega(\rho^{-1/2}\ln(1/\delta)))$ ($C\exp(-\Omega(\sqrt{\ReNum}\ln(1/\delta)))$ for viscous Burgers). In contrast, zero-mean physical distinguishability $G(T) = O(1)$ stays uniformly bounded for all $T \ge 0$ in 1D Burgers (and $G(T) \le 10.9$ up to $T=32$ in 2D NS), isolating non-holomorphic ($O+O^\dagger$) primitives as mathematically necessary to bypass this wall (\Cref{rem:nonholo}).
  \item \emph{Wider horizon and grid-independent readout for continuum observables (\Cref{thm:pinch,prop:readout} and \S\ref{sec:verification}).} Continuum Fourier modes and kinetic energy continue analytically past $R_{\mathrm{field}}(t)$ to a wider contour-pinch horizon (radius $1.3$--$1.5\times$ larger; 1D Burgers horizon extended from $t_* = 0.973$ to $T_{\mathrm{pinch}} \approx 1.77$, $\approx 1.8\times$) while requiring grid-independent shot complexity $O(1/(\Pacc\varepsilon^2))$ versus $\Omega(N/(P_c\varepsilon^2))$ for signed full-field readout. Four gate-level circuits ($12$--$16$ qubits, $170$--$438$ native two-qubit gates) are compiled and verified by exact statevector and noiseless shot-sampling simulation alongside an honest classical pseudo-spectral ETDRK4 baseline.
\end{enumerate}

\begin{table}[htbp]
\centering
\caption{\textbf{Scope, generality, and literature impact of our main results.} Distinguishes general PDE/circuit theorems from 1D-exact and 2D-numerical results, and flags rigorous counterexamples to prior conjectures.}
\label{tab:scope}
\scriptsize
\renewcommand{\arraystretch}{1.18}
{\rowcolors{2}{white}{tabstripe}
\begin{tabularx}{\textwidth}{P{3.2cm} P{3.9cm} L}
\ttoprule
\rowcolor{tabheadbg}
\thead{Result} & \thead{Scope / Generality} & \thead{What it addresses or refutes} \\
\tmidrule
\Cref{thm:compilation} (Compilation) & General periodic quadratic PDEs (a); 1D Burgers (b); 2D NS (c) & Addresses open stiffness / spectral-shift overhead~\cite[Sec.~3.4]{Yuan2026FOQHAM} (periodic domains) \\
\Cref{thm:floor}, \Cref{rem:cptp} (Operator floor) & General symmetric bilinear Fourier collision maps (1D, 2D, $d$D) & Proves irreducible entangled-input tax $\|B\|_{\op} > \|B\|_{\inj}$ for all state-independent circuits \\
\Cref{thm:qham}, \Cref{cor:classical_access} (Homotopy equiv.) & General finite-dimensional quadratic ODEs & Proves heat-base quantum homotopy equals Carleman at fixed copy budget without classical $\bar{u}$ \\
\Cref{thm:wall}, \Cref{cor:darboux} (Continuum wall) & Exact 1D viscous Burgers ($A\sin x$); numerical 2D NS ($K \le 14$) & \textbf{Counterexample} to single-attractor Carleman convergence intuition~\cite{Novikau2025Globalizing}; replaces finite-$N$ bounds \\
\Cref{thm:nogo}, \Cref{prop:distinguish} (Holomorphic no-go) & \emph{Any} PDE/ODE with complex-amplitude pole; $G(T)$ proved 1D, num.\ 2D & Rules out conformal LCU fixes~\cite{Zhu2026AnalyticContinuation} within the holomorphic (no-$O^\dagger$) model; separates barrier from chaos bounds~\cite{Lewis2024Quantum,Ameri2026LowerBounds} \\
\Cref{thm:pinch}, \Cref{prop:readout} (Observables) & Exact 1D analytic periodic Burgers (\Cref{thm:pinch}); general $N$-grid (\Cref{prop:readout}) & Answers observable-vs-field open question~\cite[Sec.~6]{Ameri2026LowerBounds} \\
\tbottomrule
\end{tabularx}}
\end{table}

\paragraph{Organization.}
\Cref{sec:background} introduces the four mathematical and quantum ingredients, and \Cref{sec:setting} fixes the problem statement, assumptions, model systems, and notation. \Cref{sec:circuits} presents the interaction-picture circuits, operator-norm floor, and homotopy equivalence; \Cref{sec:wall} establishes the exact continuum complex-singularity wall and its 2D analogue; \Cref{sec:nogo} proves the holomorphic Two-Constants barrier and separates it from bounded physical distinguishability; and \Cref{sec:observables} proves the wider horizon and grid-independent readout for continuum observables. \Cref{sec:verification} reports compiled circuit verification and classical baselines, \Cref{sec:discussion} synthesizes implications and open problems, and \Cref{app:proofs_1_3,app:proofs_4_6,app:verification,app:qtt} collect full proofs and supplementary baselines.

\begin{table}[p]
\centering
\caption{\textbf{Landscape of quantum nonlinear PDE algorithms (2021--2026).} Grouped by algorithmic class, PDE setting, compilation/convergence bottleneck, and circuit status.}
\label{tab:landscape}
\footnotesize
{\rowcolors{2}{white}{tabstripe}
\begin{tabularx}{\textwidth}{P{3.3cm} P{2.5cm} P{5.1cm} L}
\ttoprule
\rowcolor{tabheadbg}
\thead{Work \& Class} & \thead{PDE / Setting} & \thead{Compilation \& Convergence Bottleneck} & \thead{Circuit / Verification} \\
\tmidrule
Liu et al.~\cite{Liu2021PNAS}; Krovi~\cite{Krovi2023Quantum}; Jennings~\cite{Jennings2026General}; Li--An~\cite{Li2026FastForward} (Carleman QLSA/LCHS) & Quadratic dissipative / stable ODEs & Matrix norms blow up as $N \to \infty$; finite-$N$ sufficient conditions ($R<1$, $R_P<1$) & Oracle / asymptotic \\
An et al.~\cite{An2023CMP} (Carleman $\ell_\infty$) & Reaction--diffusion (Dirichlet) & Local $\|F_2\|_\infty = O(1)$ gives grid-indep.\ $R_D < 1$; fails for advection $-uu_x$ ($\Theta(N)$) & Oracle / asymptotic \\
Gakkhar et al.~\cite{Gakkhar2026Semigroups} (Fock semigroup) & Hyperviscous Burgers ($\Delta^M$) & Relative bound $K_M < \infty$ requires $M > 2$; fails for standard viscosity ($M=1$) & Theory only \\
Wu--Wang--Li~\cite{Wu2025SISC}; Wang et al.~\cite{Wang2026Pivot} (Non-res.\ / pivot) & Non-resonant / shifted ODEs & Gap $\Delta \to 0$ or $t^* = O(1/(\nu N^2)) \to 0$; $R_r \sim 10^4$ on viscous Burgers & Classical numerics \\
Bharadwaj~\cite{Bharadwaj2025QHA}; Choi~\cite{Choi2026LHAM}; Yuan~\cite{Yuan2026FOQHAM} (QHAM / LHAM / FOQHAM) & Burgers, NS (base flow $\bar{u}$) & Requires classical base flow $\bar{u}$; shift $e^{\delta_{\mathrm{sh}}T}$ reaches $6.1\times 10^{15}$~\cite{Yuan2026FOQHAM} & Classical emulation \\
Tan et al.~\cite{Tan2026CompressibleNS} (Nilpotent HAM) & Compressible NS ($L=\partial_t$) & Nilpotent LCU: $\alpha \sim 10^5$--$10^7$, $\Pacc \sim 10^{-51}$--$10^{-23}$; norm bound $100$--$200\times$ loose & Logical sim ($4.1\text{k}$--$295\text{k}$ Toffoli) \\
Sabharwal et al.~\cite{Sabharwal2026PMR} (PMR + LCHS) & 1D Burgers (grid basis) & $\Gamma_X = O(L\nu N^2 + L^2 N)$, shift $e^{Lt/(a\sqrt{2})}$; assumes Carleman convergence & Asymptotic resource \\
Setty~\cite{Setty2025QSVT}; Sanavio~\cite{Sanavio2024ADR} (FD + BE/QSVT) & 1D Burgers / ADR & Stiff $\kappa = O(N^2)$; $p_0 \lesssim 1/64$ per step~\cite{Sanavio2024ADR}; no convergence proof & $2.4$--$3.4\text{M}$ 2q depth ($S=7$)~\cite{Setty2025QSVT} \\
Kanno~\cite{Kanno2026LBM}; Ueno~\cite{Ueno2026Obstacle}; Jennings~\cite{Jennings2025CFD} (Carleman LBM) & 1D/2D LBM + QSVT & $\lambda_L = O(1)$, but acoustic $\kappa(L) \propto N_t \propto N_x$; empirical $\ReNum_T$ threshold only & 27q, $d_{\mathrm{QSVT}}=71\text{k}$, $\sim 10^8$ oracle calls \\
Zhu et al.~\cite{Zhu2026AnalyticContinuation}; Novikau~\cite{Novikau2025Globalizing} (Analytic cont.\ / charts) & Conformal LCU / multi-chart & Unbounded LCU 1-norm $\Lambda$ past poles; tomography restarts between charts & 3q logistic sim (no meas.) \\
Lewis~\cite{Lewis2024Quantum}; Ameri~\cite{Ameri2026LowerBounds} (Lower bounds) & Chaotic ODEs; KdV, 2D Euler & State-discrimination lower bounds require chaos or inviscid instability & Theory only \\
da Costa Jesus~\cite{daCostaJesus2026}; Mastorakis~\cite{Mastorakis2025}; Bastida-Zamora~\cite{Quanscient2026LBM} (NISQ) & Hardware Burgers / LBM & Variational optimizer per step or classical nonlinear update reloaded each step & Hardware (IBM / AQT) \\
\tsep
\rowcolor{tabhl}
\textbf{This work} & \textbf{1D viscous Burgers \& 2D viscous NS} & \textbf{No QLSA or spectral shift; 1D $k_{\max}$-free fused LCU; 2D symmetrized kernel ($4.62\times$ gain); exact convergence wall, holomorphic no-go, and wider observable horizon} & \textbf{12--16q, 170--438 native 2q (noiseless sim; no HW)} \\
\tbottomrule
\end{tabularx}}
\end{table}
\clearpage

% =============================================================================
% SECTION 2: BACKGROUND
% =============================================================================
\section{Background}
\label{sec:background}

This section introduces the four ingredients of the paper at the level needed to read the theorems self-contained: Fourier--Galerkin discretization of viscous fluid PDEs (\S\ref{sec:bg_pde}), Carleman linearization and the interaction-picture Dyson series (\S\ref{sec:bg_carleman}), complex-amplitude singularities and Nevanlinna's Two-Constants theorem (\S\ref{sec:bg_complex}), and the quantum circuit primitives used in our compilation (\S\ref{sec:bg_quantum}).

\subsection{From viscous fluid PDEs to Fourier--Galerkin quadratic ODEs}
\label{sec:bg_pde}
We study periodic dissipative quadratic PDEs on the $d$-dimensional torus $\T^d = [0, 2\pi)^d$ ($d \in \{1, 2\}$) of the form
\begin{equation}
  \partial_t u = L u + F_2(u, u), \qquad u(0) = u_0,
  \label{eq:bg_pde}
\end{equation}
where $L = \nu\Delta$ ($\nu > 0$) is the viscous diffusion operator and $F_2$ is a quadratic advective nonlinearity. Expanding $u(x, t) = \sum_{k \in \Z^d} \hat{u}_k(t) e^{i k\cdot x}$ in the Fourier basis transforms \eqref{eq:bg_pde} into a coupled ODE system with two structural features that drive our compilation:
\begin{enumerate}
  \item \emph{Diagonal contractive diffusion:} $(L\hat{u})_k = -\nu|k|^2 \hat{u}_k$, so the linear heat semigroup is diagonal and contractive, $(e^{tL}\hat{u})_k = e^{-\nu|k|^2 t}\hat{u}_k \in (0, 1]$ for all $t \ge 0$.
  \item \emph{Convolutional quadratic coupling:} $(F_2(a, b))_k = \sum_{p+q=k} c(p, q)\,a_p b_q$, coupling each pair of frequencies $(p, q)$ to the single sum frequency $k = p + q$:
  \begin{itemize}
    \item \textbf{1D viscous Burgers ($d=1$):} $u_t + \frac{1}{2}\partial_x(u^2) = \nu u_{xx}$ has symmetric kernel $c_{\mathrm{1D}}(p, q) = -\frac{i}{2}(p+q) = -\frac{i}{2}k$.
    \item \textbf{2D viscous vorticity Navier--Stokes ($d=2$):} $\omega_t + (\mathbf{v}\cdot\nabla)\omega = \nu\Delta\omega$ with streamfunction $-\Delta\psi = \omega$ and velocity convention $\mathbf{v} = (\partial_y\psi, -\partial_x\psi)$ (so $\nabla\times\mathbf{v} = +\omega$) has raw advection--vorticity kernel $c_{\mathrm{2D}}(p, q) = (q\times p)/|p|^2$ for $p \neq 0$ (and $0$ for $p = 0$), where $q\times p := q_x p_y - q_y p_x$.
  \end{itemize}
\end{enumerate}
In physical-space finite differences, the Laplacian eigenvalues reach $-\Theta(\nu k_{\max}^2)$, making the generator increasingly stiff as the grid is refined. Moving to the Fourier interaction picture turns the stiff generator $L$ into the bounded, contractive propagator $e^{tL}$.

\subsection{Carleman linearization and the interaction-picture Dyson series}
\label{sec:bg_carleman}
Carleman linearization lifts \eqref{eq:bg_pde} to an infinite linear ODE on tensor powers $y_j = u^{\otimes j}$ ($j \ge 1$), $\dot{y}_j = L^{(j)}y_j + B^{(j)}y_{j+1}$, truncated at order $K$ by setting $B^{(K)} = 0$. Scaling the initial datum as $u(0) = \varepsilon u_0$ ($\varepsilon \in \C$) and expanding $u(t;\varepsilon) = \sum_{m=1}^\infty \varepsilon^m x_m(t)$ yields the triangular Duhamel hierarchy \eqref{eq:dc_intro}. As proved in \Cref{app:proof_thm3}, the first block $y_1^{(K)}(T)$ of the order-$K$ Carleman system equals the terminating Dyson--Carleman polynomial $u_K(T) = \sum_{m=1}^K x_m(T)$ \emph{identically} for every $K \ge 1$ and $T \ge 0$. For $K \in \{2, 3\}$, every collision tree is a left-branching comb:
\begin{align}
  x_2(T) &= \int_0^T e^{(T-s)L} F_2\bigl(e^{sL}u_0, e^{sL}u_0\bigr)\,ds, \label{eq:x2} \\
  x_3(T) &= 2\int_0^T\int_0^{s_2} e^{(T-s_2)L} F_2^{\mathrm{sym}}\!\Bigl(e^{(s_2-s_1)L} F_2\bigl(e^{s_1 L}u_0, e^{s_1 L}u_0\bigr),\, e^{s_2 L}u_0\Bigr)\,ds_1\,ds_2, \label{eq:x3}
\end{align}
where $F_2^{\mathrm{sym}}(a, b) := \frac{1}{2}[F_2(a, b) + F_2(b, a)]$. Replacing the 1D and 2D simplex integrals by midpoint and centroid quadrature turns $u_K(T)$ into an explicit finite linear combination of $2^{K-1}$ collision branches. Specifically, at $K = 2$ (midpoint $s = T/2$, $2$ branches) and $K = 3$ (simplex centroid $(s_1, s_2) = (T/3, 2T/3)$, $4$ branches, with $x_2(T)$ split evenly across the two single-collision slots $s = T/3$ and $s = 2T/3$):
\begin{align}
  u_2^{\mathrm{quad}}(T) &= e^{TL}u_0 + T\, e^{\frac{T}{2}L} F_2\!\bigl(e^{\frac{T}{2}L}u_0,\, e^{\frac{T}{2}L}u_0\bigr), \label{eq:u2_quad} \\
  u_3^{\mathrm{quad}}(T) &= e^{TL}u_0
    + \frac{T}{2} e^{\frac{2T}{3}L} F_2\!\bigl(e^{\frac{T}{3}L}u_0, e^{\frac{T}{3}L}u_0\bigr)
    + \frac{T}{2} e^{\frac{T}{3}L} F_2\!\bigl(e^{\frac{2T}{3}L}u_0, e^{\frac{2T}{3}L}u_0\bigr) \nonumber \\
    &\quad + T^2\, e^{\frac{T}{3}L} F_2^{\mathrm{sym}}\!\Bigl(e^{\frac{T}{3}L} F_2\!\bigl(e^{\frac{T}{3}L}u_0, e^{\frac{T}{3}L}u_0\bigr),\, e^{\frac{2T}{3}L}u_0\Bigr). \label{eq:u3_quad}
\end{align}
Notice that the four terms of \eqref{eq:u3_quad} correspond one-to-one with the binary merge patterns $A = (a_1, a_2) \in \{00, 10, 01, 11\}$: no collision ($00$), merge at $s_1 = T/3$ only ($10$), merge at $s_2 = 2T/3$ only ($01$), and two sequential merges at $s_1 = T/3$ and $s_2 = 2T/3$ ($11$).

\subsection{Complex-amplitude singularities, Cole--Hopf, and Nevanlinna's Two-Constants theorem}
\label{sec:bg_complex}
Because $u_K(T)$ is the degree-$K$ Maclaurin polynomial of $u(T;\varepsilon)$ in the complex amplitude $\varepsilon \in \C$, the Carleman series at physical amplitude $\varepsilon = 1$ converges if and only if the nearest singularity of $u(T;\cdot)$ in $\C$ lies outside the unit disk ($\rho(T) > 1$). For 1D viscous Burgers, the Cole--Hopf transformation~\cite{Cole1951,BentonPlatzman1972} $u(x,t;\varepsilon) = -2\nu \varphi_x/\varphi$ maps the nonlinear PDE exactly to the linear heat equation $\varphi_t = \nu\varphi_{xx}$ with $\varphi(x,0;\varepsilon) = \exp(-\frac{\varepsilon}{2\nu}\int^x u_0)$. For every \emph{real} $\varepsilon \in \R$, $\varphi(x,t;\varepsilon) > 0$ by the heat maximum principle, so the physical solution is globally smooth and decays exponentially to zero. In the \emph{complex} $\varepsilon$-plane, however, the entire function $\varphi(x,t;\varepsilon)$ develops zeros at $\varepsilon = \pm i\rho(t)$, creating poles of $u$ that block Carleman convergence even though the physical PDE has a single globally stable equilibrium.

To analyze whether \emph{any} holomorphic quantum circuit can bypass such a pole, we use two classical tools of complex analysis:
\begin{itemize}
  \item \emph{Harmonic measure $\omega(z_*, E_0; \Omega)$:} Given a bounded domain $\Omega \subset \C$ (here the slit disk $D(0,\rho_1)\setminus [0,r_1]$ with $0 < \rho < r_1 \le \rho_1 \le 1$, taking $r_1 = \rho_1 = 1$ when $\partial\D$ is pole-free) and boundary subset $E_0 = [0,r_1]$, $\omega(z_*, E_0; \Omega) \in (0,1)$ is the unique bounded harmonic function equal to $1$ on $E_0$ and $0$ on $\partial D(0,\rho_1)$ (probabilistically, the chance a Brownian motion from $z_*$ hits $E_0$ before $|z|=\rho_1$).
  \item \emph{Nevanlinna's Two-Constants theorem:} If $h$ is holomorphic on $\Omega$ with $|h| \le m$ on $E_0$ and $|h| \le M$ on $\partial\Omega\setminus E_0$, then $|h(z_*)| \le m^{\omega(z_*)} M^{1-\omega(z_*)}$. Thus forcing a holomorphic approximant to be $\delta$-close to a meromorphic function on $[0,1]$ while clearing a pole at $z_* = i\rho$ forces its norm on $|z|=1$ to blow up as $\delta^{-\omega/(1-\omega)}$, independently of polynomial degree.
\end{itemize}

\subsection{Quantum primitives}
\label{sec:bg_quantum}
Our circuits combine four standard coherent primitives:
\begin{itemize}
  \item \emph{Block-encoding:} A unitary $U$ is an $(\alpha, a)$-block encoding of $A$ if $(I \otimes \bra{0^a})U(I \otimes \ket{0^a}) = A/\alpha$. Post-selecting the $a$ ancillas in $\ket{0^a}$ applies $A/\alpha$ with acceptance probability $\|A\psi\|_2^2/\alpha^2$.
  \item \emph{Linear combination of unitaries (LCU):} Preparing a selector $\mathrm{PREP}\ket{0} = \sum_A \sqrt{W_A/S}\ket{A}$ ($S = \sum_A W_A$), applying $\mathrm{SEL} = \sum_A \ket{A}\bra{A}\otimes U_A$, and unpreparing with $\mathrm{PREP}^\dagger$ block-encodes $\sum_A (W_A/S) U_A$.
  \item \emph{Draper modular adder:} Applying the QFT to the target register $\mathcal{R}_0$, controlled phase rotations from $\mathcal{R}_i$, and $\mathrm{QFT}^\dagger$ implements the reversible frequency addition $\ket{p}_{\mathcal{R}_0}\ket{q}_{\mathcal{R}_i} \mapsto \ket{p+q \bmod M_p}_{\mathcal{R}_0}\ket{q}_{\mathcal{R}_i}$~\cite{Draper2000Adder}.
  \item \emph{Hubbard--Stratonovich Gaussian kick:} Writing a Gaussian $e^{-ak^2} = (4\pi a)^{-1/2}\int e^{-\xi^2/(4a)} e^{i\xi k}\,d\xi$ (and its derivative $-\frac{i}{2}k e^{-ak^2}$) as a discretized LCU of diagonal phase kicks $e^{i\delta y k}$~\cite{Chowdhury2017QIC} implements diagonal heat and fused derivative--heat multipliers with $k_{\max}$-independent normalization.
\end{itemize}

% =============================================================================
% SECTION 3: SETTING, ASSUMPTIONS AND NOTATION
% =============================================================================
\section{Setting, assumptions and notation}
\label{sec:setting}

\begin{assumption}[Periodic Band-Limited Zero-Mean Data]
\label{ass:band}
The PDE \eqref{eq:bg_pde} evolves on $\T^d = [0, 2\pi)^d$ ($d \in \{1, 2\}$) with viscosity $\nu > 0$ and zero-mean initial data $u_0$ satisfying $\supp(\hat{u}_0) \subseteq B(k_{\mathrm{in}}) := \{-k_{\mathrm{in}}, \dots, k_{\mathrm{in}}\}^d$ and $n_0 := \|\hat{u}_0\|_2 > 0$.
\end{assumption}

\begin{assumption}[Signed Two's-Complement Fourier Registers]
\label{ass:reg}
The main register $\mathcal{R}_0$ uses $m_p$ qubits per axis ($M_p = 2^{m_p}$, box $B_p = \{-M_p/2, \dots, M_p/2 - 1\}^d$) and each input-copy register $\mathcal{R}_i$ uses $m_{\mathrm{in}}$ qubits per axis ($M_{\mathrm{in}} = 2^{m_{\mathrm{in}}} \ge 2k_{\mathrm{in}} + 2$). When $M_p/2 - 1 \ge K k_{\mathrm{in}}$, all order-$\le K$ convolutions are alias-free.
\end{assumption}

\begin{assumption}[Input State Preparation]
\label{ass:input}
A unitary $U_0\ket{0} = |\hat{u}_0\rangle := \hat{u}_0 / n_0$ with known norm $n_0 = \|\hat{u}_0\|_2$ is available; repeated calls prepare tensor copies $|\hat{u}_0\rangle^{\otimes m}$ (repeated preparation of a classically specified initial condition, not unknown-state cloning).
\end{assumption}

\begin{center}
\fbox{\parbox{0.96\textwidth}{%
\begin{problem}[Final-State and Continuum-Observable Preparation]
\label{prob:main}
Given a periodic viscous PDE \eqref{eq:bg_pde} satisfying \Cref{ass:band,ass:reg,ass:input}, a final time $T > 0$, a truncation order $K \in \{2, 3\}$, and target accuracy $\varepsilon \in (0,1)$:
\begin{itemize}[leftmargin=1.4em,topsep=2pt,itemsep=1pt]
  \item \emph{State preparation:} Output a flagged quantum state $\ket{\psi}$ on $\mathcal{R}_0$ approximating $u(T)/\|u(T)\|_2$ in $\ell^2$ norm, with known acceptance scale $S$ so that $\Pacc = \|u_K^{\mathrm{quad}}(T)\|_2^2/S^2$.
  \item \emph{Observable estimation:} Estimate a continuum scalar observable---kinetic energy $\mathcal{E}(T) = \rms(u(T))^2$ or Fourier-mode power $|\hat{u}_k(T)|^2$---to relative error $\varepsilon$ via repeated shots.
\end{itemize}
\end{problem}}}
\end{center}

\Cref{tab:models} lists the three model systems used uniformly throughout the paper (all on $[0, 2\pi)^d$ in standard PDE time $T$), and \Cref{tab:notation} collects recurring symbols.

\begin{table}[htbp]
\centering
\caption{\textbf{Model systems used throughout the paper.} All systems are defined on the periodic torus $\T^d = [0, 2\pi)^d$ in standard PDE time $T$.}
\label{tab:models}
\footnotesize
{\rowcolors{2}{white}{tabstripe}
\begin{tabularx}{\textwidth}{P{3.2cm} P{3.5cm} P{2.4cm} L}
\ttoprule
\rowcolor{tabheadbg}
\thead{System} & \thead{Initial condition} & \thead{Parameters} & \thead{Role in this paper} \\
\tmidrule
1D Burgers (single-mode) & $u_0(x) = \sin x$ & $\nu = 2\pi\cdot 0.01 \approx 0.0628$ & Exact Cole--Hopf convergence wall ($t_* = 0.973$), Nevanlinna post-selection barrier, observable pinch horizon ($T_{\mathrm{pinch}} \approx 1.77$), and $K=3$ circuit benchmark (\texttt{B1-K3}) \\
1D Burgers (two-mode) & $u_0(x) = 0.34\sin x + 0.10\sin 2x$ & $\nu = 0.02$, $T = 0.8$ & Multi-mode $K=3$ circuit benchmark (\texttt{B2-K3}), full compilation error budget, $K=4$ homotopy tree comparison, and grid-independent observable readout test \\
2D vorticity NS & $\omega_0(x,y) = \sin y + \cos(x+y)$ & $\nu = 0.02$, $T \in \{0.6, 0.9\}$ & Symmetrized Biot--Savart kernel $\csym$, $K=2,3$ circuit benchmarks (\texttt{NS-a}, \texttt{NS-b}), numerical 2D convergence wall ($t_*^{\mathrm{2D}} \approx 2.3$), and 2D physical distinguishability $G(T)$ \\
\tbottomrule
\end{tabularx}}
\end{table}

\begin{table}[htbp]
\centering
\caption{\textbf{Notation used throughout.}}
\label{tab:notation}
\footnotesize
{\rowcolors{2}{white}{tabstripe}
\begin{tabularx}{\textwidth}{P{3.4cm} L}
\ttoprule
\rowcolor{tabheadbg}
\thead{Symbol} & \thead{Meaning} \\
\tmidrule
$L = \nu\Delta$, $F_2$, $c(p,q)$ & Viscous diffusion operator ($\nu > 0$), bilinear advection map, and Fourier convolution kernel \\
$u_K(T) = \sum_{m=1}^K x_m(T)$ & Order-$K$ terminating Dyson--Carleman polynomial (degree-$K$ amplitude Taylor sum); $u_K^{\mathrm{quad}}(T)$ denotes its midpoint/centroid time quadrature \\
$M_p = 2^{m_p}$, $M_{\mathrm{in}} = 2^{m_{\mathrm{in}}}$ & Main ($\mathcal{R}_0$) and input-copy ($\mathcal{R}_i$) Fourier register sizes per axis ($k_{\mathrm{in}}$ input bandwidth) \\
$S$, $\Pacc = \|u_K^{\mathrm{quad}}\|_2^2/S^2$ & LCU subnormalization constant and exact post-selection acceptance probability \\
$\alpha$, $\|B\|_{\op}$, $\|B\|_{\inj}$ & Per-merge block-encoding factor, two-copy operator norm, and physical product-state norm \\
$\csym(p,q)$ & Symmetrized 2D Biot--Savart vorticity kernel $\frac{1}{2}(q\times p)(|p|^{-2}-|q|^{-2})$ \\
$\varphi(x,t;\varepsilon)$, $\rho(t)$, $\rho_\infty$ & Cole--Hopf heat potential, continuum amplitude convergence radius, and $t\to\infty$ Hurwitz floor $2j_{0,1}\nu/A$ \\
$\omega(i\rho, E_0; \Omega)$ & Harmonic measure of $E_0 = [0, r_1]$ evaluated at pole $z_* = i\rho$ in the slit disk $\Omega = D(0,\rho_1)\setminus E_0$ \\
$G(T)$ & Physical state-distinguishability amplification factor (maximum sensitivity of normalized output $u(T)/\|u(T)\|_2$ to initial-state perturbations) \\
$R_{\mathrm{field}}(t)$, $R_{\mathrm{pinch}}(t)$ & Pointwise/$L^2$ field convergence radius and wider opposite-side contour-pinch radius for integral observables \\
\tbottomrule
\end{tabularx}}
\end{table}

% =============================================================================
% SECTION 4: INTERACTION-PICTURE DYSON-CARLEMAN CIRCUITS
% =============================================================================
\section{Interaction-picture Dyson--Carleman circuits and structural floors}
\label{sec:circuits}

\subsection{The zero-mode padded circuit and collision gadgets}
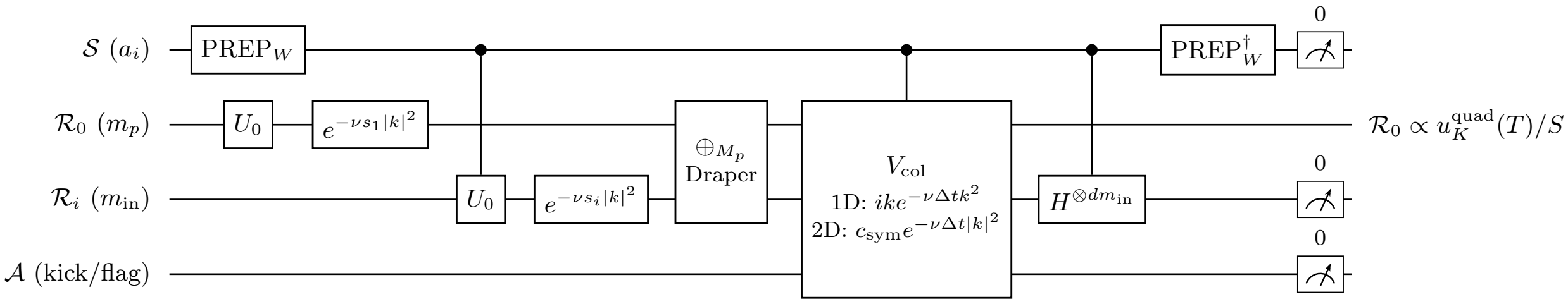
\begin{figure}[t]
\centering
\resizebox{\textwidth}{!}{%
\begin{tikzpicture}[
  font=\footnotesize,
  gate/.style={draw=black, fill=white, line width=0.65pt, minimum height=0.60cm, inner sep=3.5pt, align=center},
  ctrl/.style={circle, fill=black, inner sep=1.5pt},
  wire/.style={line width=0.6pt}
]
  % Wire y-coordinates
  \def\yS{2.6}
  \def\yRo{1.65}
  \def\yRi{0.7}
  \def\yA{-0.25}

  % Wire labels
  \node[anchor=east] at (0,\yS) {$\mathcal{S}$ ($a_i$)};
  \node[anchor=east] at (0,\yRo) {$\mathcal{R}_0$ ($m_p$)};
  \node[anchor=east] at (0,\yRi) {$\mathcal{R}_i$ ($m_{\mathrm{in}}$)};
  \node[anchor=east] at (0,\yA) {$\mathcal{A}$ (kick/flag)};

  % Horizontal wires
  \draw[wire] (0.1,\yS) -- (15.1,\yS);
  \draw[wire] (0.1,\yRo) -- (15.1,\yRo);
  \draw[wire] (0.1,\yRi) -- (15.1,\yRi);
  \draw[wire] (0.1,\yA) -- (15.1,\yA);

  % PREP on S
  \node[gate] (prep) at (1.10,\yS) {$\mathrm{PREP}_W$};
  % U0 + initial heat on R0
  \node[gate] (u0) at (1.10,\yRo) {$U_0$};
  \node[gate] (h0) at (2.65,\yRo) {$e^{-\nu s_1 |k|^2}$};

  % Controlled U0 on Ri (zero-mode padding when a_i = 0)
  \node[ctrl] (c1) at (4.05,\yS) {};
  \node[gate] (u0i) at (4.05,\yRi) {$U_0$};
  \draw[wire] (c1) -- (u0i.north);

  % Incoming heat on Ri only (acts as 1 on |0> when a_i = 0)
  \node[gate] (hin) at (5.45,\yRi) {$e^{-\nu s_i |k|^2}$};

  % Draper adder (unconditional since q=0 on inactive branch)
  \node[gate, minimum height=1.55cm] (add) at (7.10,1.175) {$\oplus_{M_p}$\\[-1pt]\scriptsize Draper};

  % Collision + outgoing heat kernel V_col
  \node[ctrl] (c2) at (9.45,\yS) {};
  \node[gate, minimum height=2.50cm, minimum width=2.40cm] (vcol) at (9.45,0.7) {$V_{\mathrm{col}}$\\[2pt]\scriptsize 1D: $ik e^{-\nu\Delta t k^2}$\\[-1pt]\scriptsize 2D: $\csym e^{-\nu\Delta t |k|^2}$};
  \draw[wire] (c2) -- (vcol.north);

  % Controlled H on Ri
  \node[ctrl] (c3) at (11.80,\yS) {};
  \node[gate] (hri) at (11.80,\yRi) {$H^{\otimes d m_{\mathrm{in}}}$};
  \draw[wire] (c3) -- (hri.north);

  % Unprep on S
  \node[gate] (unprep) at (13.40,\yS) {$\mathrm{PREP}_W^\dagger$};

  % Meters on S, Ri, A; output label on R0
  \qmeter{mS}{14.70,\yS}
  \node[anchor=south, font=\scriptsize] at (mS.north) {$0$};
  \qmeter{mRi}{14.70,\yRi}
  \node[anchor=south, font=\scriptsize] at (mRi.north) {$0$};
  \qmeter{mA}{14.70,\yA}
  \node[anchor=south, font=\scriptsize] at (mA.north) {$0$};
  \node[anchor=west] at (15.18,\yRo) {$\mathcal{R}_0 \propto u_K^{\mathrm{quad}}(T)/S$};
\end{tikzpicture}}
\caption{\textbf{Interaction-picture zero-mode padded Dyson--Carleman circuit} (\Cref{alg:dc}, showing initial heat $e^{-\nu s_1 |k|^2}$ on $\mathcal{R}_0$ and one merge stage $i \in \{1,\dots,K-1\}$). Filled circles denote control on $a_i = 1$. When $a_i = 0$, $\mathcal{R}_i$ stays parked in $\ket{0}$ ($q=0$), so its incoming heat satisfies $e^{-\nu s_i \cdot 0^2} = 1$, the Draper adder acts as the identity, $\mathcal{R}_0$ receives outgoing heat $e^{-\nu\Delta t_i |k|^2}$ (not shown separately inside $V_{\mathrm{col}}$), and $H^{\otimes d m_{\mathrm{in}}}$ is skipped with zero norm loss. All-zero measurement on $\mathcal{S}, \mathcal{R}_i, \mathcal{A}$ leaves $u_K^{\mathrm{quad}}(T)/S$ on $\mathcal{R}_0$ with $\Pacc = \|u_K^{\mathrm{quad}}(T)\|_2^2/S^2$.}
\label{fig:circuit_main}
\end{figure}

To evaluate $u_K^{\mathrm{quad}}(T)$ coherently without forming or inverting a stiff Carleman matrix, we allocate a $(K-1)$-qubit LCU selector $\mathcal{S}$, a main register $\mathcal{R}_0$, $K-1$ input-copy registers $\mathcal{R}_1, \dots, \mathcal{R}_{K-1}$, and a shared ancilla pool $\mathcal{A}$ (\Cref{fig:circuit_main} and \Cref{alg:dc}). With quadrature nodes $s_i = iT/K$ and uniform step $\Delta t_i = T/K$ ($i=1,\dots,K-1$), $\mathcal{R}_0$ is initialized with $e^{-\nu s_1 |k|^2}\ket{\hat{u}_0}$ once before the loop. Each selector basis state $\ket{A}_{\mathcal{S}}$ ($A = (a_1,\dots,a_{K-1}) \in \{0,1\}^{K-1}$) then activates a subset of the $K-1$ merge stages:
\begin{itemize}
  \item When $a_i = 1$ (active collision at stage $i$), $\mathcal{R}_i$ is loaded with $|\hat{u}_0\rangle$ and receives incoming heat $e^{-\nu s_i |k|^2}$ (while $\mathcal{R}_0$ has already reached time $s_i$ via its initial $s_1$ step and the preceding $i-1$ intervals $\Delta t_j$), the Draper modular adder maps $\ket{p}_{\mathcal{R}_0}\ket{q}_{\mathcal{R}_i} \mapsto \ket{p+q}_{\mathcal{R}_0}\ket{q}_{\mathcal{R}_i}$, the collision/outgoing-heat kernel $V_{\mathrm{col}}$ applies the bilinear multiplier divided by $\alpha_i$ together with $e^{-\nu\Delta t_i |k|^2}$, and $\mathcal{R}_i$ is unprepared through $H^{\otimes d m_{\mathrm{in}}}$.
  \item When $a_i = 0$ (inactive stage via zero-mode padding), $\mathcal{R}_i$ stays parked in the zero-frequency state $\ket{0}$ ($q = 0$), so its incoming heat satisfies $e^{-\nu s_i \cdot 0^2} = 1$, adding $q = 0$ is the identity on $\mathcal{R}_0$, $\mathcal{R}_0$ advances by outgoing heat $e^{-\nu\Delta t_i |k|^2}$, and unpreparation on $\mathcal{R}_i$ is skipped with zero norm loss.
\end{itemize}
Consequently, all $2^{K-1}$ collision branches share one gate sequence and interfere directly on $\mathcal{R}_0$.

\paragraph{State evolution through \Cref{alg:dc} (illustrated for $K=2$).}
Tracking the joint register state $\mathcal{S}\otimes\mathcal{R}_0\otimes\mathcal{R}_1\otimes\mathcal{A}$ clarifies how every branch contributes in one attempt (a single post-selected trial succeeding with probability $\Pacc$; repeating $O(1/\Pacc)$ times or using amplitude amplification yields $O(1)$ success):
\begin{enumerate}[leftmargin=2em,itemsep=2pt]
  \item \emph{Preparation (Line~1):} $(\sqrt{W_0/S}\ket{0}_{\mathcal{S}} + \sqrt{W_1/S}\ket{1}_{\mathcal{S}}) \otimes e^{\frac{T}{2}L}\ket{\hat{u}_0}_{\mathcal{R}_0} \otimes \ket{0}_{\mathcal{R}_1} \otimes \ket{0}_{\mathcal{A}}$.
  \item \emph{Controlled copy load (Line~3):}
  \[
    \sqrt{W_0/S}\ket{0}_{\mathcal{S}} e^{\frac{T}{2}L}\ket{\hat{u}_0}_{\mathcal{R}_0}\ket{0}_{\mathcal{R}_1}\ket{0}_{\mathcal{A}}
    + \sqrt{W_1/S}\ket{1}_{\mathcal{S}} e^{\frac{T}{2}L}\ket{\hat{u}_0}_{\mathcal{R}_0}\ket{\hat{u}_0}_{\mathcal{R}_1}\ket{0}_{\mathcal{A}}.
  \]
  \item \emph{Incoming heat on $\mathcal{R}_1$, Draper merge, $V_{\mathrm{col}}$ + outgoing heat, and $\mathcal{R}_1$ unprep (Lines~4--6):} Projected onto $\ket{0}_{\mathcal{R}_1}\ket{0}_{\mathcal{A}}$, the $a_1=0$ branch carries $\frac{1}{n_0} e^{TL}\hat{u}_0$ on $\mathcal{R}_0$, while the $a_1=1$ branch sums over all $(p,q)$ with $p+q=k$ to produce $\frac{1}{\alpha_1 n_0^2 M_{\mathrm{in}}^{d/2}} e^{\frac{T}{2}L}F_2(e^{\frac{T}{2}L}\hat{u}_0, e^{\frac{T}{2}L}\hat{u}_0)$ on $\mathcal{R}_0$.
  \item \emph{Interference and post-selection (Lines~8--9):} Applying $\mathrm{PREP}_W^\dagger$ to $\mathcal{S}$ with $W_0 = n_0$ and $W_1 = T n_0^2 M_{\mathrm{in}}^{d/2}\alpha_1$ aligns the branch weights into $\ket{0}_{\mathcal{S}}\otimes \frac{1}{S}\ket{u_2^{\mathrm{quad}}(T)}_{\mathcal{R}_0}\otimes \ket{0}_{\mathcal{R}_1}\ket{0}_{\mathcal{A}} + \ket{\perp}$, so all-zero post-selection succeeds with exact probability $\Pacc = \|u_2^{\mathrm{quad}}(T)\|_2^2/S^2$.
\end{enumerate}

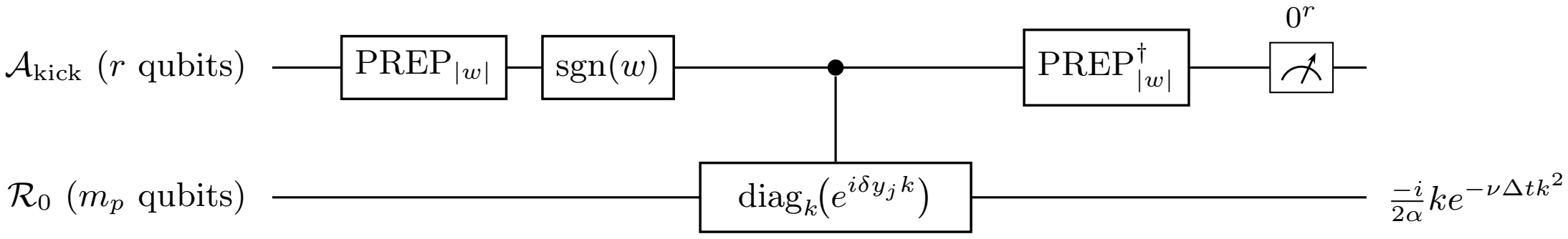
\begin{figure}[t]
\centering
\begin{tikzpicture}[
  font=\footnotesize,
  gate/.style={draw=black, fill=white, line width=0.65pt, minimum height=0.58cm, inner sep=3.5pt, align=center},
  ctrl/.style={circle, fill=black, inner sep=1.5pt},
  wire/.style={line width=0.6pt}
]
  \def\yA{1.2}
  \def\yRo{0.0}

  \node[anchor=east] at (0,\yA) {$\mathcal{A}_{\mathrm{kick}}$ ($r$ qubits)};
  \node[anchor=east] at (0,\yRo) {$\mathcal{R}_0$ ($m_p$ qubits)};

  \draw[wire] (0.1,\yA) -- (10.2,\yA);
  \draw[wire] (0.1,\yRo) -- (10.2,\yRo);

  \node[gate] (pw) at (1.5,\yA) {$\mathrm{PREP}_{|w|}$};
  \node[gate] (sg) at (3.2,\yA) {$\mathrm{sgn}(w)$};

  % Controlled phase kick e^{i delta y k}
  \node[ctrl] (ck) at (5.3,\yA) {};
  \node[gate, minimum width=2.5cm] (kick) at (5.3,\yRo) {$\mathrm{diag}_k\!\bigl(e^{i \delta y_j k}\bigr)$};
  \draw[wire] (ck) -- (kick.north);

  \node[gate] (upw) at (7.8,\yA) {$\mathrm{PREP}_{|w|}^\dagger$};
  \qmeter{mK}{9.6,\yA}
  \node[anchor=south, font=\scriptsize] at (mK.north) {$0^r$};
  \node[anchor=west] at (10.25,\yRo) {$\frac{-i}{2\alpha} k e^{-\nu\Delta t k^2}$};
\end{tikzpicture}
\caption{\textbf{Fused 1D derivative--heat Gaussian-kick LCU gadget.} Preparing half-integer kick amplitudes $\sqrt{|w(y_j)|/\|w\|_1}$ on an $r$-qubit ancilla ($R = 2^r$), applying controlled linear-phase kicks $e^{i\delta y_j k}$ to $\mathcal{R}_0$ (costing $O(r m_p)$ controlled-$R_z$ gates), and unpreparing block-encodes $-\frac{i}{2}k e^{-\nu\Delta t k^2}$ with $k_{\max}$-free normalization $\frac{1}{2\sqrt{\pi\nu\Delta t}}$. For the companion Gaussian heat kernel $h_r(k)$, the discretization error obeys the explicit Poisson-summation bound \eqref{eq:G}.}
\label{fig:circuit_kick}
\end{figure}

In 1D, block-encoding $-\frac{i}{2}k$ via a Pauli-$Z$ LCU incurs $\alpha = M/4 \propto k_{\max}$ (where $M = M_p$ is the register Fourier grid size). Differentiating the Gaussian Fourier identity $e^{-ak^2} = (4\pi a)^{-1/2}\int e^{-\xi^2/(4a)} e^{i\xi k}\,d\xi$ ($a = \nu\Delta t$) fuses $-\frac{i}{2}k e^{-\nu\Delta t k^2}$ into a single derivative-Gaussian LCU (\Cref{fig:circuit_kick}) whose $L^1$ norm $\frac{1}{2\sqrt{\pi\nu\Delta t}}$ is completely independent of $k_{\max}$. In 2D, symmetrizing $c_{\mathrm{2D}}(p,q)$ to $\csym(p,q) = \frac{1}{2}(q\times p)(|p|^{-2}-|q|^{-2})$ kills all same-shell interactions ($|p|=|q|$) and cuts merge-1 normalization by $\frac{8}{\sqrt{3}} \approx 4.62\times$.

\begin{algorithm}[htbp]
\caption{Interaction-picture zero-mode padded Dyson--Carleman circuit (one attempt)}
\label{alg:dc}
\begin{algorithmic}[1]
\State Prepare $\mathrm{PREP}_W\ket{0}_{\mathcal{S}} = \sum_{A \in \{0,1\}^{K-1}} \sqrt{W_A/S}\ket{A}_{\mathcal{S}}$ on $\mathcal{S}$ and $e^{-\nu s_1 |k|^2} U_0\ket{0}$ on $\mathcal{R}_0$ ($s_1 = T/K$).
\For{$i = 1, \dots, K-1$}
  \State Controlled on $a_i = 1$, apply $U_0$ to $\mathcal{R}_i$ (leaving $\mathcal{R}_i$ in $\ket{0}$ when $a_i = 0$).
  \State Apply incoming diagonal heat gadget $e^{-\nu s_i |k|^2}$ to $\mathcal{R}_i$ (acts as $e^{-\nu s_i \cdot 0^2} = 1$ on $\ket{0}$ when $a_i = 0$).
  \State Apply Draper modular addition $\ket{p}_{\mathcal{R}_0}\ket{q}_{\mathcal{R}_i} \mapsto \ket{p+q \bmod M_p}_{\mathcal{R}_0}\ket{q}_{\mathcal{R}_i}$.
  \State Controlled on $a_i = 1$, apply the collision/outgoing-heat gadget $V_{\mathrm{col}}$ (1D derivative--heat kick or 2D $\csym$ oracle followed by $e^{-\nu\Delta t_i |k|^2}$) and unprepare $\mathcal{R}_i$ via $H^{\otimes d m_{\mathrm{in}}}$; controlled on $a_i = 0$, apply outgoing heat $e^{-\nu\Delta t_i |k|^2}$ to $\mathcal{R}_0$.
\EndFor
\State Apply $\mathrm{PREP}_W^\dagger$ to $\mathcal{S}$ and measure $\mathcal{S}, \mathcal{R}_1, \dots, \mathcal{R}_{K-1}, \mathcal{A}$.
\State Accept iff all measured registers read $0$; $\mathcal{R}_0$ then holds $u_K^{\mathrm{quad}}(T)/S$.
\end{algorithmic}
\end{algorithm}

\FloatBarrier

\begin{theorem}[Stiffness-Free Interaction-Picture Dyson--Carleman Compilation]
\label{thm:compilation}
Under \Cref{ass:band,ass:reg,ass:input} with $K \in \{2, 3\}$, \Cref{alg:dc} satisfies:
\begin{enumerate}[label=(\alph*)]
  \item \textbf{Zero-mode padded LCU, aliasing, and quadrature:}
  \begin{enumerate}[label=(\roman*)]
    \item \emph{(Exact acceptance)} With exact stage gadgets, upon all-zero post-selection $\mathcal{R}_0$ holds $u_K^{\mathrm{quad}}(T)/S$ (approximating $u_K(T)/S$ up to the quadrature bound in~(iii) and the gadget discretization error in~(b)), with
    \begin{equation}
      \Pacc = \frac{\|u_K^{\mathrm{quad}}(T)\|_2^2}{S^2}, \qquad S = n_0 \sum_{j=0}^{K-1} \frac{T^j (n_0 M_{\mathrm{in}}^{d/2})^j}{\binom{K-1}{j}}\, e_j(\alpha_1,\dots,\alpha_{K-1})
    \end{equation}
    (stated for uniform input-copy projection; in 2D on $B_1$, $M_{\mathrm{in}}^{d/2}$ is replaced by $\sqrt{9} = 3$), with no linear-system inversion, no history-state $1/N_t$ dilution, and no stabilizing spectral shift.
    \item \emph{(Alias-free band and wrapped taint-majorant)} If $M_p/2 - 1 \ge K k_{\mathrm{in}}$, aliasing error is identically zero. When wrapped ($M_p/2 - 1 < K k_{\mathrm{in}}$), partitioning $m$-tuples into untainted $\mathcal{U}_m$ and tainted $\mathcal{T}_m$ paths gives
    \begin{equation}
      \|u_K^{\wrap} - u_K^{\mathrm{exact}}\|_2 \le \sum_{m=1}^K \bigl(\|X_{m,\mathcal{T}}^{\wrap,\mathrm{abs}}\|_2 + \|X_{m,\mathcal{T}}^{\mathrm{exact,abs}}\|_2\bigr), \qquad \Gamma_m \le e^{\nu(m k_{\mathrm{in}})^2 T},
    \end{equation}
    where $\Gamma_m$ bounds post-wrap heat amplification.
    \item \emph{(Non-asymptotic midpoint quadrature)} For $z = 2\nu(p\cdot q)T$ and $S(z) := \sinh(z/2)/(z/2)$, per-triad relative errors satisfy
    \begin{equation}
      0 \le 1 - \frac{1}{S(z)} \le \frac{z^2}{24} \quad (K=2), \qquad 0 \le 1 - \frac{\cosh(z/6)}{S(z)} \le \frac{z^2}{36} \quad (K=3),
    \end{equation}
    and per-quartet centroid errors satisfy $0 \le 1 - Q_3(a,b)/I_3(a,b) \le \frac{T^2(a^2+ab+b^2)}{36} e^{M_{aT,bT}} = O((\nu k_{\mathrm{in}}^2 T)^2)$.
  \end{enumerate}
  \item \textbf{1D fused derivative--heat LCU:} Fusing $-\frac{i}{2}k$ with $e^{-\nu\Delta t k^2}$ yields the $k_{\max}$-free normalization
  \begin{equation}
    \alpha_{\mathrm{fused}}(\nu,\Delta t) = \min\!\left(\frac{1}{2\sqrt{\pi\nu\Delta t}},\ \frac{M}{4}\right),
  \end{equation}
  discretized by an $R = 2^r$-point half-integer Gaussian-kick LCU (whose companion heat kernel $h_r(k)$ obeys the explicit Poisson-summation and tail error bound \eqref{eq:G} in \Cref{app:proof_thm1}), and further tightened by sum/difference heat splitting and Gaussian-weighted projection. For small occupied bands (as in our compiled 1D benchmarks \texttt{B1-K3} and \texttt{B2-K3}), the circuits use the split form---a Gaussian-kick heat gadget plus a separately fitted sine kick for $k/2$ on the occupied band ($\alpha = k_b/2$)---while the fused kick provides the $k_{\max}$-free large-band construction.
  \item \textbf{2D symmetrized Biot--Savart kernel:} On all symmetric and summed collisions, $F_2$ is identically reproduced by $\csym(p,q) = \frac{1}{2}(q\times p)(|p|^{-2} - |q|^{-2})$, which takes only $\{0, \pm\frac{1}{4}\}$ on $B_1\times B_1$ (multiplicities $49,16,16$), cuts merge-1 normalization from $2\sqrt{3}$ to $\frac{3}{4}$ (exact ratio $\frac{8}{\sqrt{3}} \approx 4.62\times$), and cuts merge-2 normalization from $11.7$--$34.3$ to $5.25$.
\end{enumerate}
\end{theorem}

The full proof is in \Cref{app:proof_thm1}. Unlike the Fourier-space Navier--Stokes sketch of Sabharwal et al.~\cite[Sec.~V]{Sabharwal2026PMR}---which leaves derivative and heat kernels unfused and retains $O(L^2 k_{\max})$, $O(L\nu k_{\max}^2)$, and $O(L k_{\max})$ shift factors---every compilation error in our benchmark circuits sits at $\le 10^{-4}$ (\Cref{sec:verification}).

\subsection{The entangled-input block-encoding floor}
\begin{figure}[t]
  \centering
  \includegraphics[width=0.90\textwidth]{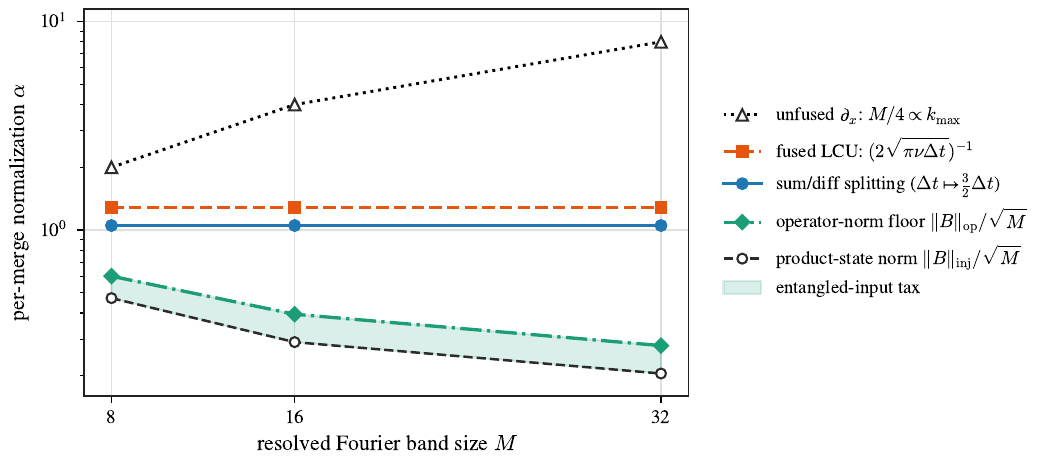}
  \caption{\textbf{Stiffness removal (\Cref{thm:compilation}(b)) and operator-norm floor (\Cref{thm:floor}) for 1D viscous Burgers ($\nu = 0.08$, $T = 1.2$, log scale).} Unfused $\partial_x$ normalization grows linearly with band size $M$, whereas fused outgoing-heat and sum/difference splitting remain $k_{\max}$-free and track the provable operator-norm floor $\|B\|_{\op}/\sqrt{M}$, which lies strictly above the physical product-state norm $\|B\|_{\inj}/\sqrt{M}$ (shaded entangled-input tax).}
  \label{fig:stiffness}
\end{figure}

Even after removing $k_{\max}$ stiffness and antisymmetric slack, each bilinear merge retains a residual subnormalization factor (\Cref{fig:stiffness}). Because physical PDE collisions act only on identical product states $\ket{\psi}\otimes\ket{\psi}$, one might hope to normalize by the physical product-state norm $\|B\|_{\inj}$. Linearity and polarization prevent this: any state-independent unitary acting as $\frac{1}{\alpha}B$ on all product states must act as $\frac{1}{\alpha}B$ on the entire symmetric two-copy subspace $\Sym^2(\Hilb)$, including \emph{entangled} states $\ket{\Psi^*}$ that focus all pairs $(p, q)$ constructively onto the single highest-gain mode $k^*$.

\begin{theorem}[Bilinear Collision Operator-Norm Floor and Entangled-Input Separation]
\label{thm:floor}
Let $B : \Hilb \otimes \Hilb \to \Hilb_{\mathrm{out}}$ be a nonzero symmetric bilinear Fourier--Galerkin collision map $(B\Psi)_k = \sum_{p+q=k} w(p,q)\Psi_{p,q}$, with operator norm $\|B\|_{\op} := \sup_{\|\Psi\|_2=1}\|B\Psi\|_2$ and injective norm $\|B\|_{\inj} := \sup_{\|\psi\|_2=1}\|B(\psi\otimes\psi)\|_2$.
\begin{enumerate}
  \item \emph{(Block-encoding floor)} Any state-independent $(\alpha, a)$-block encoding of $B$ agreeing with $\frac{1}{\alpha} B$ even just on identical product states $\psi\otimes\psi$ satisfies $\alpha \ge \|B\|_{\op}$.
  \item \emph{(Closed-form floor and entangled witness)} Because output rows have disjoint $(p,q)$ supports, $\|B\|_{\op} = \max_k (\sum_{p+q=k}|w(p,q)|^2)^{1/2}$, attained by $\Psi^* = \|B\|_{\op}^{-1}\sum_{p+q=k^*} \overline{w(p,q)}\,\ket{p}\otimes\ket{q} \in \Sym^2(\Hilb)$.
  \item \emph{(Exact quantitative separation)} For 1D inviscid Burgers on cyclic $\Z_M$ ($M \ge 4$ even),
  \begin{equation}
    \|B_0\|_{\op} = \frac{M}{4}\sqrt{M}, \quad \|B_0\|_{\inj} = \|B_0\|_{\prodn} = \frac{1}{2}\sqrt{\frac{M(M^2+2)}{12}}, \quad \frac{\|B_0\|_{\op}}{\|B_0\|_{\inj}} = \sqrt{\frac{3M^2}{M^2+2}} \to \sqrt{3}.
  \end{equation}
  For 2D Navier--Stokes ($\csym$ on $B_1\times B_1$), $\|B_{\mathrm{2D},B_1}\|_{\op} = \frac{1}{2}$ (Schmidt-rank-4 witness), $\|B_{\mathrm{2D},B_1}\|_{\inj} = \|B_{\mathrm{2D},B_1}\|_{\prodn} = \frac{\sqrt{6}}{8}$, and $\|B_{\mathrm{2D},B_1}\|_{\op}/\|B_{\mathrm{2D},B_1}\|_{\inj} = \sqrt{8/3} \approx 1.6330$.
  \item \emph{(Near-optimality)} Across tested 1D viscous Burgers regimes ($M \in \{8,16,32\}$, $\nu \in \{0.02,0.08\}$), the numerically evaluated Gaussian-weighted projection sits at $1.11\times$--$1.32\times$ of $\|B_{\nu,T}\|_{\op}$; in 2D NS on $B_1\times B_1$, our compiled uniform-9 $\csym$ circuit sits at $1.50\times$ ($\sqrt{2}\times$ excluding $k=0$).
\end{enumerate}
\end{theorem}

\begin{remark}[Extension to CPTP Instruments]
\label{rem:cptp}
Even a general state-independent two-copy CPTP quantum instrument preparing a pure output proportional to $B(\psi\otimes\psi)$ on the accept branch cannot beat $\|B|_{\Sym^2}\|_{\op} = \|B\|_{\op}$: purity for all $\psi$ forces every Kraus operator to satisfy $K_j\ket{\psi\otimes\psi} = c_j B(\psi\otimes\psi)$ ($\sum_j |c_j|^2 = \alpha^{-2}$), and $\sum_j K_j^\dagger K_j \le I$ on $\Sym^2(\Hilb)$ yields $\alpha \ge \|B\|_{\op}$.
\end{remark}

\subsection{Fixed-copy equivalence with quantum homotopy}
Recent quantum homotopy algorithms~\cite{Bharadwaj2025QHA,Choi2026LHAM,Yuan2026FOQHAM} expand around the linear heat flow $u_{\mathrm{lin}}(t) = e^{tL}u_0$ or a frozen-Oseen base profile $\bar{u}$, reporting lifted dimension $O(NM)$ versus Carleman's $O(N^K)$. We prove that without classical access to the base flow, heat-base homotopy is algebraically identical to Carleman linearization.

\begin{theorem}[Fixed-Copy Equivalence of Heat-Base Homotopy and Carleman]
\label{thm:qham}
For any quadratic ODE $\dot{u} = Lu + B(u,u)$ with $u(0) = u_0$ on a finite-dimensional space $V$, write $u(t) = u_{\mathrm{lin}}(t) + v(t)$ where $u_{\mathrm{lin}}(t) = e^{tL}u_0$, so $\dot{v} = Lv + 2 B_{\mathrm{sym}}(u_{\mathrm{lin}}(t), v) + B(v,v) + B(u_{\mathrm{lin}}(t), u_{\mathrm{lin}}(t))$, $v(0)=0$.
\begin{enumerate}
  \item Truncating the full heat-base expansion at total copy budget $K$ of $u_0$ reproduces the order-$K$ Carleman/Dyson polynomial $u_K(t) = \sum_{m=1}^K x_m(t)$ \emph{identically} for every $K \ge 1$.
  \item The order-1-only (comb) truncation $u_{\mathrm{lin}} + v^{(1)}$ matches Carleman term-by-term at $K \in \{2, 3\}$, and at $K = 4$ drops the unique balanced binary tree $\int_0^t e^{(t-s)L} B(x_2(s), x_2(s))\,ds$ ($21.3\%$ of $\|x_4\|_2$ on our 1D two-mode benchmark).
\end{enumerate}
\end{theorem}

\begin{corollary}[Classical-Access Dichotomy]
\label{cor:classical_access}
Every output of the fixed-$K$-copy quantum state model (applying a $u_0$-independent linear map to $\bigoplus_{m=0}^K u_0^{\otimes m}$) is a polynomial of degree $\le K$ in $u_0$. Whenever the heat-base propagator $U(t,s)$ has infinitely many nonzero Dyson terms, $U(t,0)$ and $v^{(1)}(t)$ are \emph{transcendental entire} functions of $u_0$. Hence any dimensional or convergence-window gain in heat-base or frozen-Oseen homotopy~\cite{Bharadwaj2025QHA,Choi2026LHAM,Yuan2026FOQHAM} strictly requires classical oracle access to $\bar{u}(t)$ (or $\Omega(N)$ tomographic copies).
\end{corollary}

% =============================================================================
% SECTION 5: THE CONTINUUM COMPLEX-SINGULARITY TIME WALL
% =============================================================================
\section{The continuum complex-singularity time wall}
\label{sec:wall}

With compilation errors reduced below $10^{-4}$ and heat-base recentering proved equivalent at fixed copy budget, the sole remaining error is Carleman series truncation. Consider periodic 1D viscous Burgers on $\T = [0, 2\pi)$:
\begin{equation}
  u_t + u u_x = \nu u_{xx}, \qquad u(x,0;\varepsilon) = \varepsilon A \sin x \qquad (\nu > 0,\ A > 0).
  \label{eq:burgers1d}
\end{equation}
Under Cole--Hopf, $u(x,t;\varepsilon) = -2\nu \varphi_x/\varphi$ where $\varphi(x,t;\varepsilon) = \sum_{n\in\Z} I_n(\frac{\varepsilon A}{2\nu}) e^{-\nu n^2 t} e^{inx}$ is entire in $\varepsilon \in \C$. As $t \to \infty$, all $n \ge 1$ heat modes decay and $\varphi \to I_0(\frac{\varepsilon A}{2\nu}) = J_0(-i\frac{\varepsilon A}{2\nu})$, whose nearest zeros sit at $\pm i j_{0,1}$.

\begin{theorem}[Exact Continuum Analyticity Wall for Viscous 1D Burgers]
\label{thm:wall}
For \eqref{eq:burgers1d}, let $\rho(t) := \inf_{x \in (0,\pi)} \min\{|\varepsilon| : \varphi(x,t;\varepsilon) = 0,\ \varphi_x(x,t;\varepsilon) \neq 0\}$ be the continuum $L^2$ and $L^\infty$ Maclaurin convergence radius of $u(\cdot, t; \varepsilon)$, and let $j_{0,1} \approx 2.40482556$ be the first positive zero of $J_0$. Then:
\begin{enumerate}
  \item \emph{(Exact Hurwitz floor)} $\lim_{t\to\infty} \rho(t) = \rho_\infty := \frac{2 j_{0,1}\nu}{A} \approx 4.809651\,\frac{\nu}{A}$.
  \item \emph{(Large-$t$ minimum at $x=\pi/2$)} For all sufficiently large $t$, the nearest zero $z_+(x,t) = i j_{0,1} + \delta z_+(x,t)$ ($z = \frac{\varepsilon A}{2\nu}$) satisfies
  \begin{equation}
    |z_+(x,t)| = j_{0,1} + \frac{4}{j_{0,1}} e^{-2\nu t}\cos^2 x + O(e^{-3\nu t}),
  \end{equation}
  uniquely minimized at $x = \pi/2$ where $\varphi_x \neq 0$, yielding
  \begin{equation}
    \rho(t) = \rho_\infty + \frac{8\nu}{A j_{0,1}} e^{-4\nu t} + O(e^{-8\nu t}) > \rho_\infty.
  \end{equation}
  \item \emph{(Guaranteed finite-time divergence)} Whenever $A/\nu > 2j_{0,1}$, there exists $t_* \in (0, \infty)$ such that $\rho(t) < 1$ and $\limsup_{m\to\infty} \|x_m(\cdot,t)\|_{L^2}^{1/m} = \rho(t)^{-1} > 1$ for all $t > t_*$, even though $u \equiv 0$ is the unique globally asymptotically stable equilibrium.
\end{enumerate}
\end{theorem}

\begin{corollary}[Exact $L^2$ vs.\ $L^\infty$ Darboux Scaling]
\label{cor:darboux}
Under hypotheses (H1)--(H3) of \Cref{app:proof_thm4} (proved for all large $t$ by \Cref{thm:wall}), with pole curvature $\kappa > 0$ and phase slope $\omega \neq 0$ at $x = \pi/2$, both odd and even orders $m \to \infty$ satisfy
\begin{equation}
  \|x_m(\cdot,t)\|_{L^\infty(\T)} = C_\infty \rho^{-m}\bigl(1 + O(m^{-1})\bigr), \qquad \|x_m(\cdot,t)\|_{L^2(\T)} = C_2 m^{-1/4}\rho^{-m}\bigl(1 + O(m^{-1})\bigr),
\end{equation}
with $C_\infty = 2|R_0|/\rho$ and $C_2 = C_\infty (\pi\rho/\kappa)^{1/4}$ (verified numerically in \Cref{fig:darboux}, \Cref{app:proof_thm4}).
\end{corollary}

\begin{figure}[t]
  \centering
  \includegraphics[width=0.76\textwidth]{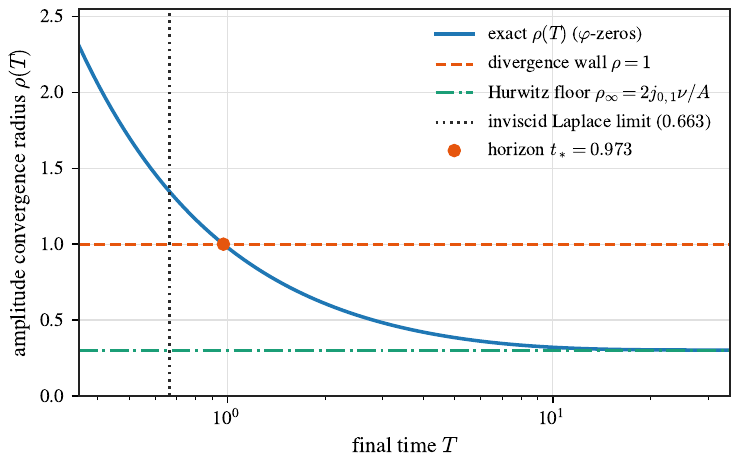}
  \caption{\textbf{Exact continuum complex-singularity wall for 1D viscous Burgers (\Cref{thm:wall}).} For single-mode 1D Burgers ($A=1$, $\nu = 0.0628$), $\rho(T)$ crosses $\rho = 1$ at $t_* = 0.973$, delayed above the inviscid Laplace limit $0.663$~\cite{Rampf2022PRF}, and descends to the exact Hurwitz floor $\rho_\infty = 2j_{0,1}\nu/A = 0.3022$.}
  \label{fig:burgers_wall}
\end{figure}

\begin{figure}[t]
  \centering
  \includegraphics[width=0.76\textwidth]{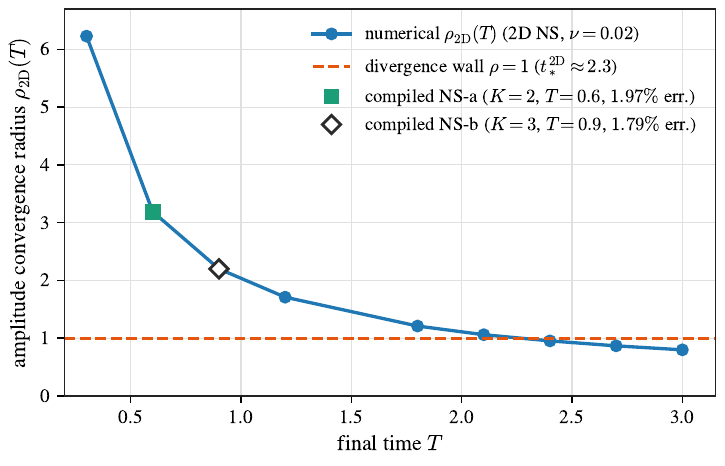}
  \caption{\textbf{Numerical 2D viscous Navier--Stokes analogue ($\nu = 0.02$).} Exact Taylor-series extraction through order $K=14$ reveals the same complex-amplitude wall at $t_*^{\mathrm{2D}} \approx 2.3$, with our compiled circuits \texttt{NS-a} ($K=2$) and \texttt{NS-b} ($K=3$) operating safely inside the convergent region $\rho_{\mathrm{2D}} > 1$.}
  \label{fig:ns_wall}
\end{figure}

Global monotonicity $\rho(t) \ge \rho_\infty$ for all $t > 0$ is verified numerically (\Cref{fig:burgers_wall}); in the inviscid limit $\nu \downarrow 0$, $t_*$ connects to the classical Laplace limit $\tau_{\mathrm{Lap}} \approx 0.662743$ at $x = \pi/2$~\cite{Rampf2022PRF} (well before the real-axis shock at $\tau = 1$). \Cref{thm:wall} refutes the intuition that single-attractor dissipative systems avoid Carleman divergence~\cite{Novikau2025Globalizing}, is consistent with the empirical Reynolds-number threshold $\ReNum_T$ of~\cite{Jennings2025CFD}, and replaces degenerate finite-dimensional operator-norm criteria with an exact continuum threshold (\Cref{tab:criteria}). In 2D viscous Navier--Stokes ($\omega_0 = \sin y + \cos(x+y)$, $\nu = 0.02$), exact Taylor extraction up to $K=14$ numerically exhibits the same complex-amplitude wall at $t_*^{\mathrm{2D}} \approx 2.3$ with $\rho_{\mathrm{2D}}(T)\cdot T \approx 1.9$--$2.4$ (\Cref{fig:ns_wall}).

\begin{table}[htbp]
\centering
\caption{\textbf{Prior Carleman convergence criteria vs.\ exact continuum radius $\rho(t)$ on our 1D and 2D model systems.} Finite-dimensional operator-norm criteria fail by orders of magnitude or degenerate as $N \to \infty$, whereas $\rho(t) > 1$ predicts convergence sharply.}
\label{tab:criteria}
\footnotesize
{\rowcolors{2}{white}{tabstripe}
\begin{tabularx}{\textwidth}{P{3.6cm} L L L}
\ttoprule
\rowcolor{tabheadbg}
\thead{Criterion} & \thead{1D two-mode} \newline ($T=0.8$) & \thead{1D single-mode} \newline ($T=0.377$) & \thead{2D NS} \newline ($T=0.6$) \\
\tmidrule
Liu et al.\ $R < 1$~\cite{Liu2021PNAS} & $R = 65$--$12{,}730$ (fails) & $R = 58$--$11{,}434$ (fails) & $R \gg 10^2$ (fails) \\
An et al.\ $R_D < 1$~\cite{An2023CMP} & Undef.\ / $\Theta(N)\to\infty$ & Undef.\ / $\Theta(N)\to\infty$ & Undef.\ / $\Theta(N)\to\infty$ \\
Wu--Wang--Li $R_r < 1$~\cite{Wu2025SISC} & $\Delta\to 0$, $R_r \sim 10^4$ & $\Delta\to 0$, $R_r \sim 10^4$ & $\Delta\to 0$ (fails) \\
Gakkhar et al.~\cite{Gakkhar2026Semigroups} & $K_1 = \infty$ (needs $M > 2$) & $K_1 = \infty$ (needs $M > 2$) & Fails for $M=1$ \\
Wang et al.\ $t^*$~\cite{Wang2026Pivot} & $O(1/(\nu N^2)) \to 0$ & $O(1/(\nu N^2)) \to 0$ & $O(1/(\nu N^2)) \to 0$ \\
\tsep
\rowcolor{tabhl}
\textbf{Continuum $\rho(t) > 1$ (\Cref{thm:wall})} & \textbf{$\rho = 2.08$ (converges)} & \textbf{$\rho = 2.164$ (conv.; $t_*=0.973$)} & \textbf{$\rho_{\mathrm{2D}} = 3.19$ (num.; $t_*^{\mathrm{2D}}\approx 2.3$)} \\
\tbottomrule
\end{tabularx}}
\end{table}

% =============================================================================
% SECTION 6: HOLOMORPHIC POST-SELECTION BARRIER & PHYSICAL SEPARATION
% =============================================================================
\section{Holomorphic post-selection barrier and physical separation}
\label{sec:nogo}

Can analytic-continuation resummations---such as M\"obius conformal maps implemented coherently via LCU~\cite{Zhu2026AnalyticContinuation}---cross $\rho(t) < 1$ without exponential post-selection loss? We prove they cannot within any holomorphic (no-$O^\dagger$) coherent $K$-copy model.

\begin{definition}[Holomorphic $K$-Copy Model]
\label{def:holo}
Given a fixed reference profile $\psi_0 \in \C^N$ ($\|\psi_0\|_2 = 1$) and complex amplitude $z \in \C$, a \emph{holomorphic $K$-copy circuit} receives one of two input states, with \emph{no} conjugate copies $\ket{\psi_0^*}$ or inverse oracle $O(z)^\dagger$:
\begin{enumerate}[label=(\alph*),leftmargin=2em,itemsep=1pt,topsep=2pt]
  \item \emph{Product-copy input:} $\ket{\Psi_{\mathrm{in}}(z)} = \ket{\tilde{\psi}_0(z)}^{\otimes K}$ with $\ket{\tilde{\psi}_0(z)} = (\ket{0} + z\ket{1}\ket{\psi_0})/\sqrt{1+|z|^2}$; or
  \item \emph{Fock-superposition input:} $\ket{\Psi_{\mathrm{in}}(z)} = \sum_{m=0}^K c_m \ket{m} (z\ket{\psi_0})^{\otimes m}$ with fixed weights $\sum_{m=0}^K |c_m|^2 = 1$.
\end{enumerate}
Applying a $z$-independent unitary $U$ and projector $\Pi = \ket{0}\bra{0}_{\mathrm{flag}} \otimes I_{\mathrm{out}}$ yields $\ket{\psi_{\mathrm{out}}(e^{i\theta})} = \alpha\, p(e^{i\theta})$ on $|z|=1$, where $p(z) = \sum_{m=0}^K p_m z^m \not\equiv 0$ is a $\C^N$-valued holomorphic polynomial.
\end{definition}

\begin{theorem}[Holomorphic Phase-Covariance and Nevanlinna Two-Constants Obstruction]
\label{thm:nogo}
Let $u(z) := u(T; z u_0) \in \C^N$ be holomorphic on $[0,1]$ with $u(1) \neq 0$, and meromorphic on a neighborhood of $\overline{D(0,\rho_1)}$ ($0 < \rho < r_1 \le \rho_1 \le 1$) with no poles on $\partial D(0,\rho_1)$ and a pole of order $m_1 \ge 1$ at $z_* = i\rho$. Let $p : \overline{\D} \to \C^N$ be \emph{any} holomorphic map (of \emph{any} degree $K$) arising from \Cref{def:holo} satisfying $\sup_{x \in [0,1]} \|u(x) - p(x)\|_2 \le \delta$. Setting $E_0 := [0, r_1]$ and $\omega := \omega(i\rho, E_0; D(0,\rho_1)\setminus E_0)$:
\begin{enumerate}
  \item \emph{(Phase-covariance bound)}
  \begin{equation}
    \Pacc(1) \le \frac{\|p(1)\|_2^2}{\max_{\theta\in[0,2\pi)} \|p(e^{i\theta})\|_2^2} \le \frac{\|p(1)\|_2^2}{\sum_{m=0}^K \|p_m\|_2^2}.
  \end{equation}
  \item \emph{(Exact harmonic measure)} $\omega \ge \omega(i\rho, [0,r_1]; D(0,r_1)\setminus [0,r_1]) = 1 - \frac{2}{\pi}\arctan\!\bigl(\frac{\sqrt{2\rho/r_1}}{1 - \rho/r_1}\bigr)$.
  \item \emph{(Degree-independent collapse)} There exist constants $\delta_0, C > 0$ (independent of $p$ and $K$) such that for all $0 < \delta < \delta_0$,
  \begin{equation}
    \Pacc(1) \le C \exp\!\left(-\frac{2\omega}{1-\omega}\ln\frac{1}{\delta}\right) \le C \exp\!\left(-\Omega\!\left(\frac{1}{\sqrt{\rho}}\ln\frac{1}{\delta}\right)\right).
  \end{equation}
  For 1D viscous Burgers ($u_0 = A\sin x$, $\ReNum = A/\nu$, $T \gtrsim 1/\nu$), $\rho(T) = \Theta(\ReNum^{-1})$ yields $\Pacc(1) \le C \exp(-\Omega(\sqrt{\ReNum}\ln(1/\delta)))$.
\end{enumerate}
\end{theorem}

\begin{figure}[t]
  \centering
  \includegraphics[width=0.96\textwidth]{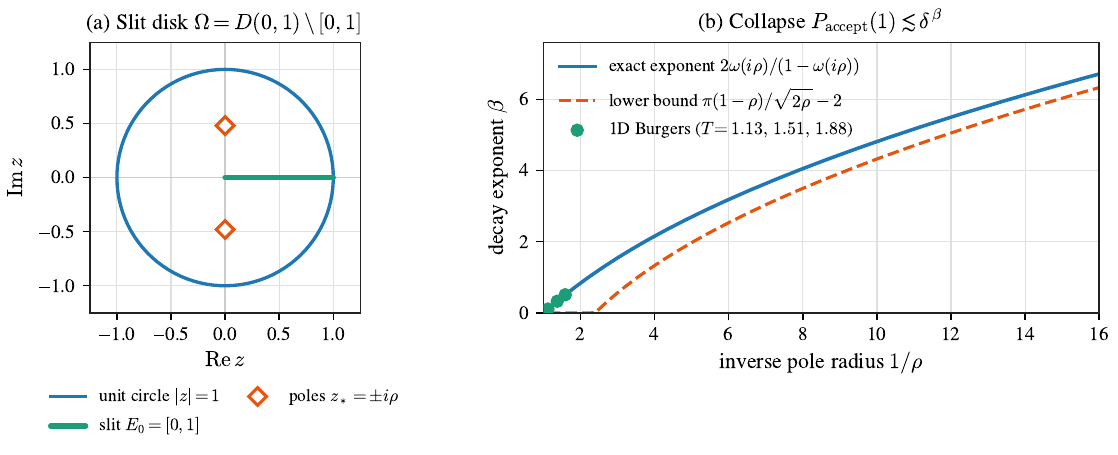}
  \caption{\textbf{Degree-independent holomorphic post-selection barrier (\Cref{thm:nogo}).} (a)~Slit-disk geometry $\Omega = D(0,1)\setminus [0,1]$ (special case $r_1 = \rho_1 = 1$) in the complex amplitude plane separating the approximation segment $E_0 = [0,1]$ from the imaginary poles $z_* = \pm i\rho$. (b)~Exact Nevanlinna decay exponent $\beta = \frac{2\omega(i\rho)}{1-\omega(i\rho)}$ and its $\Omega(\rho^{-1/2})$ lower bound versus inverse pole radius $1/\rho$, with 1D viscous Burgers points at $T = 1.13, 1.51, 1.88$.}
  \label{fig:nevanlinna}
\end{figure}

\begin{figure}[t]
  \centering
  \includegraphics[width=0.76\textwidth]{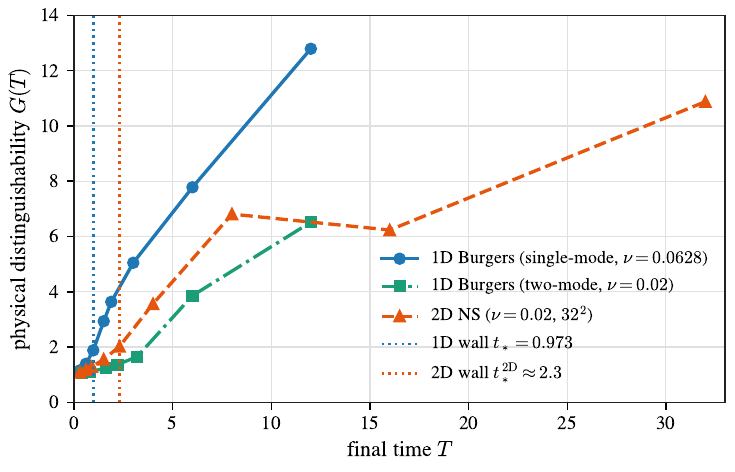}
  \caption{\textbf{Bounded physical state distinguishability $G(T)$ (\Cref{prop:distinguish}).} Both 1D viscous Burgers and 2D viscous Navier--Stokes ($32^2$) maintain $O(1)$ physical distinguishability far past their respective complex-singularity walls $t_*$, sharply separating \Cref{thm:nogo} from chaos-based quantum lower bounds~\cite{Lewis2024Quantum,Ameri2026LowerBounds}.}
  \label{fig:distinguish}
\end{figure}

Crucially, this collapse is \emph{not} caused by physical chaos or sensitivity to initial conditions (\Cref{fig:distinguish}).

\begin{proposition}[Separation from Physical Distinguishability $G(T)$]
\label{prop:distinguish}
For periodic 1D viscous Burgers with smooth zero-mean $u_0 \not\equiv 0$ and Cole--Hopf potential $\varphi_0 \in [m_0, M_0]$ ($m_0 > 0$), the tangent propagator $J(T) = D_{u_0} u(T)$ is $L^1$-contractive ($\|J(T)v_0\|_{L^1} \le \|v_0\|_{L^1}$), and on the invariant zero-mean subspace the normalized-state distinguishability $G_{\mathrm{zero\text{-}mean}}(T) := \frac{\|u_0\|_{L^2}}{\|u(T)\|_{L^2}} \sigma_{\max}(P_\perp(u(T)) J(T) P_\perp(u_0))$ satisfies
\begin{equation}
  G_{\mathrm{zero\text{-}mean}}(T) \le \frac{M_0}{m_0}\|u_0\|_{L^2}\left(\frac{\sup_{k\ge 1} k e^{-\nu k^2 T}}{\|u(T)\|_{L^2}} + \frac{\sqrt{2\pi}}{2\nu}\right) = O(1) \qquad \forall T \in [0, \infty)
\end{equation}
whenever $\hat{\varphi}_1(0) \neq 0$. Numerically, $G_{\mathrm{zero\text{-}mean}}(T)$ peaks at $2.31$ and saturates to $1.49$ for single-mode 1D Burgers, and $G(T) \le 10.9$ up to $T = 32$ for 2D NS.
\end{proposition}

\begin{remark}[The Non-Holomorphic $O + O^\dagger$ Escape Hatch]
\label{rem:nonholo}
Because $\varphi(x,T;\varepsilon) > 0$ for all real $\varepsilon \in \R$, viscous Burgers has no real-axis $\varepsilon$-singularities. Granting both $O(z)$ and $O(z)^\dagger$ allows forming $\operatorname{Re}(e^{i\theta}) = \cos\theta \in [-1,1]$, where Chebyshev polynomials achieve $O(1)$ unit-circle norm and escape \Cref{thm:nogo}. Extending this from a scalar amplitude $z$ to an $N$-dimensional spatial-field oracle $O_{u_0}, O_{u_0}^\dagger$ is Open Problem~1 (\Cref{sec:discussion}).
\end{remark}

\FloatBarrier

% =============================================================================
% SECTION 7: CONTINUUM INTEGRAL OBSERVABLES
% =============================================================================
\section{Continuum integral observables}
\label{sec:observables}

\begin{figure}[htbp]
  \centering
  \includegraphics[width=0.76\textwidth]{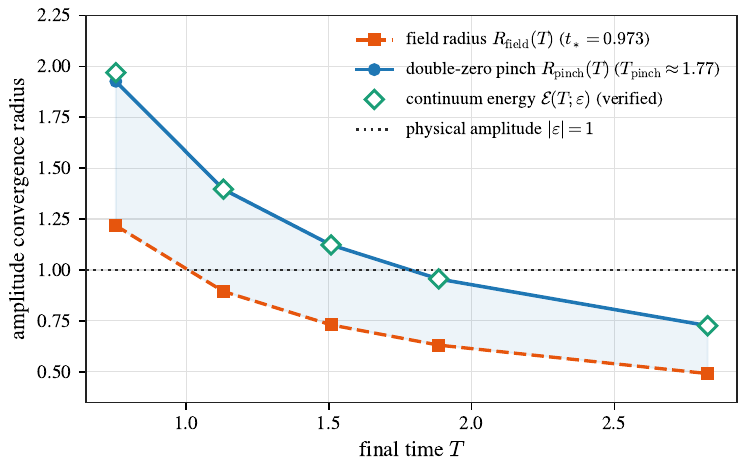}
  \caption{\textbf{Observable vs.\ field analyticity horizon (\Cref{thm:pinch}).} For single-mode 1D Burgers ($\nu = 0.0628$), continuum kinetic energy (green diamonds) matches the opposite-side double-zero pinch radius $R_{\mathrm{pinch}}(T)$ ($\varphi=\varphi_x=0$), achieving a $1.3$--$1.5\times$ larger convergence radius and extending the analyticity horizon $\approx 1.8\times$ in time ($T_{\mathrm{pinch}} \approx 1.77$ vs.\ $t_* = 0.973$).}
  \label{fig:pinch}
\end{figure}

\begin{figure}[htbp]
  \centering
  \includegraphics[width=0.76\textwidth]{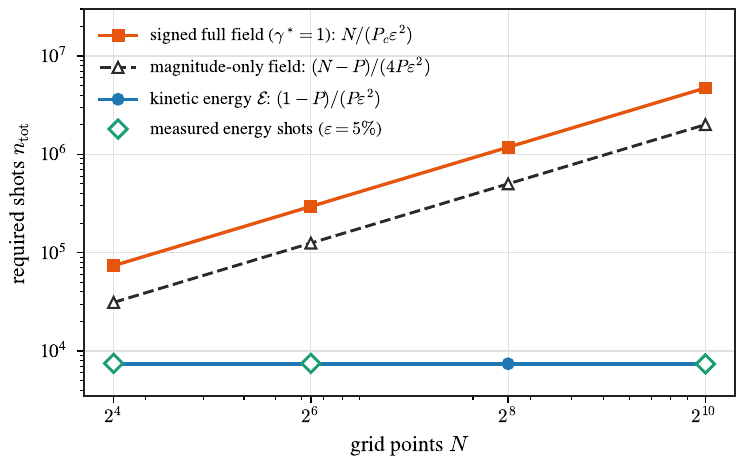}
  \caption{\textbf{Grid-independent observable readout (\Cref{prop:readout}).} At $\varepsilon = 5\%$ on 1D two-mode Burgers, full-field shot counts grow linearly with grid size $N$, whereas kinetic-energy shots remain flat at $\approx 7.5\times 10^3$ across $N \in [16, 1024]$.}
  \label{fig:readout}
\end{figure}

Responding to the open question of Ameri et al.~\cite[Sec.~6]{Ameri2026LowerBounds}, we prove that continuum spatial-integral observables---Fourier modes $\hat{u}_k(t;\varepsilon)$ and kinetic energy $\mathcal{E}(t;\varepsilon) = \frac{1}{2\pi}\int_0^{2\pi} u(x,t;\varepsilon)^2\,dx$---enjoy a double advantage in both analyticity horizon (\Cref{fig:pinch}) and readout shot complexity (\Cref{fig:readout}).

\begin{theorem}[Continuum Observable-vs-Field Pinch-Radius Separation]
\label{thm:pinch}
For periodic viscous 1D Burgers with $2\pi$-periodic analytic zero-mean $u_0$, write $w = e^{ix} \in \C^*$ and $\Phi(w;\varepsilon) := \varphi(-i\ln w, t; \varepsilon)$, with field radius $R_{\mathrm{field}}(t)$ and nearest opposite-side double-zero pinch radius $R_{\mathrm{pinch}}(t)$.
\begin{enumerate}
  \item Every continuum Fourier mode $\hat{u}_k(t;\varepsilon)$ ($k \neq 0$) and kinetic energy $\mathcal{E}(t;\varepsilon)$ continue analytically past $R_{\mathrm{field}}(t)$ until an opposite-side double-zero pinch $\varphi = \varphi_x = 0$ occurs, giving $R_{\mathrm{obs}}(t) \ge R_{\mathrm{pinch}}(t) > R_{\mathrm{field}}(t)$ whenever the nearest unit-circle zero is simple.
  \item For odd $u_0$ ($\Phi(1/w;\varepsilon) = \Phi(w;\varepsilon)$), every non-degenerate zero $\varepsilon_c$ of $\varphi(0,t;\varepsilon)=0$ or $\varphi(\pi,t;\varepsilon)=0$ is automatically an opposite-side pinch via inversion-symmetric contour continuation.
  \item At a non-degenerate opposite-side pinch $(x_c, \varepsilon_c)$ with $\kappa = \sqrt{-2\varphi_\varepsilon/\varphi_{xx}}$, $\hat{u}_k^{\mathrm{sing}} = \mp 2\nu k \kappa e^{-ikx_c}(\varepsilon - \varepsilon_c)^{1/2}$ ($k \neq 0$) and $\mathcal{E}^{\mathrm{sing}} = \pm \frac{4\nu^2 i}{\kappa}(\varepsilon - \varepsilon_c)^{-1/2}$.
  \item \emph{(Continuum-vs-grid caveat)} Finite $N$-point DFTs inherit poles at $R_{\mathrm{field}}^{(N)}(t) \to R_{\mathrm{field}}(t)$, though their first $m \ll N$ Taylor coefficients track $R_{\mathrm{pinch}}^{-m}$ up to $O(e^{-cN})$ aliasing. For $u_0 = A\sin x$, $R_{\mathrm{pinch}}(t) - R_{\mathrm{field}}(t) = \frac{8\nu}{A j_{0,1}} e^{-2\nu t} + O(\frac{\nu}{A} e^{-3\nu t})$ as $\nu t \to \infty$ (with $R_{\mathrm{pinch}} \approx 1.3$--$1.5\, R_{\mathrm{field}}$ at $t = O(1)$, extending the horizon $\approx 1.8\times$ in time from $t_* = 0.973$ to $T_{\mathrm{pinch}} \approx 1.77$).
\end{enumerate}
\end{theorem}

\begin{proposition}[Readout Shot Complexity: Full Field vs.\ Observables]
\label{prop:readout}
For a post-selected amplitude encoding of a zero-mean $N$-grid field $u$ with acceptance $\Pacc = \rms(u)^2/S^2$ and relative RMS target $\varepsilon$:
\begin{enumerate}[label=(\roman*),leftmargin=2.2em,itemsep=2pt,topsep=2pt]
  \item \emph{Magnitude-only readout} ($u_j \neq 0$) requires $n_{\mathrm{tot}} = (N - \Pacc)/(4\Pacc\varepsilon^2)$.
  \item \emph{Signed full-field readout} via an unbiased $\pm c$ zero-mode offset pair ($\gamma = c^2/\rms(u)^2$, common acceptance $P_c$) requires
  \begin{equation}
    n_{\mathrm{tot}} = \frac{N(1+\gamma)^2}{4\gamma P_c \varepsilon^2}\,\Xi, \qquad \Xi := 1 - \frac{\sum_j ((p_j^+)^2 + (p_j^-)^2)}{2P_c} \in [1-P_c, 1],
  \end{equation}
  minimized at fixed $P_c$ by $\gamma^* = 1 \implies n_{\mathrm{tot}}^* = \Omega(N/(P_c\varepsilon^2))$.
  \item \emph{Continuum observables:} kinetic energy ($S^2\Pacc$) and single Fourier-mode power ($S^2\Pacc\tilde{p}_k$, conditional probability $\tilde{p}_k = |\hat{u}_k|^2/\rms(u)^2$) require
  \begin{equation}
    n_{\mathrm{tot}}^{(E)} = \frac{1-\Pacc}{\Pacc\varepsilon^2}, \qquad n_{\mathrm{tot}}^{(k)} = \frac{1-\Pacc\tilde{p}_k}{\Pacc\tilde{p}_k\varepsilon^2},
  \end{equation}
  both completely independent of $N$.
\end{enumerate}
\end{proposition}

\FloatBarrier

% =============================================================================
% SECTION 8: NUMERICAL VERIFICATION AND CLASSICAL BASELINE
% =============================================================================
\section{Numerical verification and classical baseline}
\label{sec:verification}

We compile four gate-level benchmark circuits (\texttt{B1-K3}, \texttt{B2-K3}, \texttt{NS-a}, and \texttt{NS-b}) onto a standard native single-qubit and $ZZ$-rotation gate set using mid-circuit measurement and reset (which reuses ancilla qubits across merge stages so the total qubit count remains $12$--$16$). For each benchmark we compile four circuit variants---$16$ circuits in total:
\begin{itemize}[leftmargin=1.8em,itemsep=4pt,topsep=6pt]
  \item \emph{Base nonlinear circuit:} yields $|u_K^{\mathrm{quad}}|^2$ and continuum observables (kinetic energy and Fourier-mode powers);
  \item \emph{Matched-acceptance linear control:} evolves the pure linear heat equation $e^{TL}u_0$ scaled to the exact same acceptance probability $\Pacc$, verifying that the observed nonlinear signal is not a post-selection artifact;
  \item \emph{$\pm c$ signed offset pair (two circuits):} loads $\pm c$ into the zero Fourier mode of the no-collision branch at initialization (preserved unchanged through every merge stage since mode $0$ is untouched by heat and collision kernels), so that after the inverse QFT subtracting the two probability profiles recovers the signed spatial field $u_K(x,T) = [(u_K+c)^2 - (u_K-c)^2]/(4c)$.
\end{itemize}

Every circuit is verified at two independent levels: a standalone exact statevector simulator (matching analytic $\Pacc$ to $10$ digits) and noiseless shot-sampling simulation checked via a $\chi^2$ goodness-of-fit $p$-value (\Cref{app:verification}). No quantum hardware runs were performed.

\Cref{tab:circuits} summarizes the gate counts, acceptance probabilities, and errors of the four benchmark circuits, while \Cref{tab:error_budget} breaks down the error budget for 1D (\texttt{B2-K3}) and 2D (\texttt{NS-a}), confirming that every compilation and discretization error sits at $\le 10^{-4}$---two orders of magnitude below series truncation.

\begin{table}[t]
\centering
\caption{\textbf{Four independently verified Dyson--Carleman benchmark circuits (noiseless exact statevector and noiseless shot-sampling simulation; no hardware runs performed).} Errors are relative $L^2$ signed-field errors against exact Cole--Hopf (1D) or converged $64^2$ spectral RK4 (2D); the $\chi^2$ $p$-value tests noiseless shot histograms against exact statevector probabilities.}
\label{tab:circuits}
\footnotesize
\setlength{\tabcolsep}{4pt}
{\rowcolors{2}{white}{tabstripe}
\begin{tabularx}{\textwidth}{l L c c c c c c c}
\ttoprule
\rowcolor{tabheadbg}
\thead{Circuit} & \thead{Model System} & \thead{$K$} & \thead{Qubits} & \thead{2q (base/off.)} & \thead{$\Pacc$} & \thead{Noiseless Err.} & \thead{NL Frac.} & \thead{$\chi^2$ $p$} \\
\tmidrule
\texttt{B1-K3} & 1D 1-mode, $T{=}0.377$, $N{=}8$ & 3 & 12 & 182 / 192 & 0.218 & 1.22\% (1.66\% 64-pt) & 17.6\% & 0.62 \\
\texttt{B2-K3} & 1D 2-mode, $T{=}0.8$, $N{=}16$ & 3 & 16 & 299 / 321 & 0.051 & 1.58\% & 16.6\% & 0.69 \\
\texttt{NS-a} & 2D NS, $T{=}0.6$, $8{\times}8$ & 2 & 13 & 170 / 171 & 0.469 & 1.97\% & 14.7\% & 0.93 \\
\texttt{NS-b} & 2D NS, $T{=}0.9$, $8{\times}8$ & 3 & 14 & 438 / 439 & 0.095 & 1.79\% & 21.7\% & 0.16 \\
\tbottomrule
\end{tabularx}}
\vspace{8pt}
\end{table}

\begin{table}[t]
\centering
\caption{\textbf{Verified error budget for 1D (\texttt{B2-K3}) and 2D (\texttt{NS-a}) benchmark circuits.} All compilation and discretization errors sit at $\le 10^{-4}$, two orders of magnitude below series truncation.}
\label{tab:error_budget}
\footnotesize
\setlength{\tabcolsep}{4.5pt}
{\rowcolors{2}{white}{tabstripe}
\begin{tabularx}{\textwidth}{P{3.3cm} L c c c}
\ttoprule
\rowcolor{tabheadbg}
\thead{Error Source} & \thead{Analytic Bound} & \thead{\texttt{B2-K3} Meas.} & \thead{\texttt{NS-a} Meas.} & \thead{Meas./Bound} \\
\tmidrule
Series truncation (dom.) & Cauchy est.\ $0.298$ / $0.211$ (uncert.) & $1.58\times 10^{-2}$ & $1.97\times 10^{-2}$ & $0.053$ / $0.093$ \\
Time quadrature (midpt.) & Triangle $4.22\times 10^{-5}$ / $1.06\times 10^{-5}$ & $2.79\times 10^{-5}$ & $3.54\times 10^{-6}$ & $0.66$ / $0.33$ \\
Band aliasing (bench.) & $0$ exact ($M_p/2 - 1 \ge K k_{\mathrm{in}}$) & $< 10^{-18}$ & $< 10^{-18}$ & Exact ($0$) \\
Band aliasing (wrapped) & Taint-majorant (\Cref{thm:compilation}(a)(ii)) & $6.41\times 10^{-3}$ & $1.03\times 10^{-1}$ & $0.32$ / $0.71$ \\
Heat Gaussian kick ($r{=}3$) & \eqref{eq:G}: $5.8\times 10^{-6}$--$1.4\times 10^{-5}$ & $1.2\times 10^{-7}$--$2.0\times 10^{-6}$ & $\lesssim 10^{-14}$ (QSP) & $0.02$--$0.14$ \\
Combined gadgets (1D) & $2.57\times 10^{-4}$ (a priori) & $3.94\times 10^{-5}$ & $\lesssim 10^{-14}$ & $0.15$ \\
Post-selection identity & Exact $\Pacc = \|u_K^{\mathrm{quad}}\|_2^2/S^2$ & $0.051080$ & $0.468800$ & Exact ($<10^{-15}$) \\
\tbottomrule
\end{tabularx}}
\vspace{8pt}
\end{table}

\FloatBarrier

\vspace{4pt}
\paragraph{Classical spectral baseline.}
Across a $103$-point 1D Burgers regime sweep ($4$ initial conditions $\times$ $\ReNum \in \{10,50,100,140,300\}$ $\times$ $T/t_* \in [0.25, 1.5]$), unrestarted Dyson--Carleman ($K \le 3$) reaches $\le 5\%$ error at $34$ points and is never cheaper than a classical pseudo-spectral ETDRK4 solver: under the synthetic unit $1\text{ 2q-gate}\cdot\text{shot} := 1\text{ FLOP}$, ETDRK4 wins by $\ge 483\times$ across the 1D sweep and by $\approx 3.8\times 10^2\times$ on 2D \texttt{NS-a} (\Cref{tab:classical}). Fixed-weight conformal resummation hits $\Pacc \sim 10^{-7}$ past $t_*$, and classical-readout restarts reach $1.35\%$ noiseless error at $T = 1.88$ only at $\sim 3.5\times 10^{13}$ 2q-gate$\cdot$shots. Supplementary classical QTT/MPS baselines~\cite{Gourianov2022NCS} are provided in \Cref{app:qtt}.

\newpage

\begin{table}[t!]
\centering
\caption{\textbf{Classical pseudo-spectral ETDRK4 baseline vs.\ noiseless DC signed-field cost ($\le 2\%$--$5\%$ target).} Classical FLOPs are model counts; wall-clock is measured on a 2-core CPU. DC costs use compiled native offset 2q counts ($192, 321, 171$) and the synthetic unit $1\text{ 2q-gate}\cdot\text{shot} := 1\text{ FLOP}$.}
\label{tab:classical}
\footnotesize
\setlength{\tabcolsep}{4pt}
{\rowcolors{2}{white}{tabstripe}
\begin{tabularx}{\textwidth}{P{3.0cm} c L P{2.9cm} c}
\ttoprule
\rowcolor{tabheadbg}
\thead{Model System} & \thead{ETDRK4 $(N,\text{steps})$} & \thead{ETDRK4 Err.\ / FLOPs / Wall} & \thead{DC 5\% Cost (2q$\cdot$shots)} & \thead{DC / ETDRK4} \\
\tmidrule
1D single-mode ($T{=}0.377$) & $(16, 1)$ & $1.9\times 10^{-3}$ / $1.9\times 10^3$ / $41\,\mu\text{s}$ & $2.1\times 10^6$ (8-pt off.) & $\approx 1.1\times 10^3\times$ \\
1D two-mode ($T{=}0.8$) & $(16, 1)$ & $2.7\times 10^{-3}$ / $1.9\times 10^3$ / $40\,\mu\text{s}$ & $2.3\times 10^7$ (signed) & $\approx 1.2\times 10^4\times$ \\
2D NS ($T{=}0.6$) & $(8^2, 1)$ & $1.25\times 10^{-2}$ / $2.4\times 10^4$ / $0.6\,\text{ms}$ & $9.1\times 10^6$ (signed) & $\approx 3.8\times 10^2\times$ \\
\tbottomrule
\end{tabularx}}
\vspace{6pt}
\end{table}

% =============================================================================
% SECTION 9: DISCUSSION AND OPEN PROBLEMS
% =============================================================================
\section{Discussion and open problems}
\label{sec:discussion}

We set out to separate removable circuit overhead from intrinsic mathematical barriers in coherent quantum algorithms for viscous fluid PDEs. Our six theorems isolate these layers in sequence.

\paragraph{Removing compilation overhead.}
The dominant compilation penalties of the 2021--2026 literature---grid-resolution stiffness, linear-system condition numbers, and stabilizing spectral shifts---are artifacts of physical-space matrix representations. Moving to a dealiased Fourier interaction picture with zero-mode padding, fused derivative--heat kicks, and Biot--Savart symmetrization removes them (\Cref{thm:compilation}), lowering all compilation errors below $10^{-4}$ and addressing the spectral-basis open problem of~\cite[Sec.~3.4]{Yuan2026FOQHAM} for periodic domains. Even at this limit, two structural floors remain: linearity forces any state-independent two-copy collision circuit to pay an entangled-input tax above the physical product-state norm (\Cref{thm:floor}), and recentering around the linear heat flow yields no free lunch over Carleman linearization without classical oracle access to the base flow (\Cref{thm:qham}).

\paragraph{Intrinsic complex-plane barriers and observables.}
With compilation near its provable floor, the fundamental bottleneck lies in the complex amplitude plane. Even in globally smooth, non-chaotic 1D viscous Burgers, complex-amplitude zeros of the Cole--Hopf potential trigger finite-time Carleman divergence (\Cref{thm:wall}), refuting the intuition that single-attractor dissipation prevents Carleman blow-up~\cite{Novikau2025Globalizing} and replacing degenerate finite-grid criteria with an exact continuum threshold. No polynomial resummation or conformal-map LCU~\cite{Zhu2026AnalyticContinuation} within the holomorphic (no-$O^\dagger$) model can cross this pole without an exponential, degree-independent post-selection collapse (\Cref{thm:nogo}). Because physical state distinguishability remains $O(1)$ for all time (\Cref{prop:distinguish}), this barrier is distinct from chaos-based lower bounds~\cite{Lewis2024Quantum,Ameri2026LowerBounds}: it is an obstruction of the \emph{holomorphic} (no-$O^\dagger$) circuit model rather than the fluid physics. Answering~\cite[Sec.~6]{Ameri2026LowerBounds}, continuum spatial integrals---kinetic energy and Fourier-mode powers---simultaneously gain a $1.3$--$1.5\times$ larger convergence radius (extending the 1D Burgers horizon $\approx 1.8\times$, from $t_* = 0.973$ to $T_{\mathrm{pinch}} \approx 1.77$) (\Cref{thm:pinch}) and grid-independent readout complexity (\Cref{prop:readout}).

\paragraph{Necessary conditions for quantum advantage.}
Our classical baseline (\Cref{tab:classical}) confirms that low-order unrestarted Dyson--Carleman circuits are far from competitive with pseudo-spectral solvers in 1D and 2D. Rather, our theorems map the narrow corridor where any future speedup could live, requiring four conditions simultaneously:
\begin{enumerate}[label=(\roman*),leftmargin=2.2em,itemsep=1pt,topsep=2pt]
  \item \emph{High dimension ($d \gg 3$):} PDEs with diagonal diffusion and convolutional quadratic coupling where classical grids $N = M^d$ suffer the curse of dimensionality (e.g., high-dimensional nonlinear Fokker--Planck/McKean--Vlasov, collisional kinetic, or Cole--Hopf Hamilton--Jacobi--Bellman equations), while Fourier registers use $O(d\log M)$ qubits.
  \item \emph{Scalar continuum observables:} Global quantities (energy or single Fourier modes) so readout avoids the $\Omega(N)$ full-field wall (\Cref{prop:readout}) and can be boosted via amplitude estimation.
  \item \emph{Controlled analyticity horizon:} Operating inside the wider observable pinch horizon $T_{\mathrm{pinch}}$ (\Cref{thm:pinch}) at weak nonlinearity, or using non-holomorphic ($O+O^\dagger$) primitives past $t_*$ (\Cref{thm:nogo,rem:nonholo}).
  \item \emph{Normalization vs.\ classical simulability:} Controlling the projection ($M_{\mathrm{in}}^{d/2}$) and operator-norm ($\|B\|_{\op}$) taxes (\Cref{thm:compilation,thm:floor}) without making the initial spectrum so sparse or low-rank that classical sparse-Fourier ($O(s^K)$) or tensor-network solvers (\Cref{app:qtt}) solve it directly.
\end{enumerate}
Empirically, higher truncation orders ($K \ge 4$, where balanced collision trees appear), noisy hardware execution of our $12$--$16$-qubit benchmarks, and analytical proofs of the 2D Navier--Stokes singularity wall remain open for future study. Theoretically, our results narrow the frontier to two concrete open problems:

\begin{openproblem}[Multivariate Non-Holomorphic Coherent Solvers Past $t_*$]
\Cref{thm:nogo} proves that any holomorphic $K$-copy circuit suffers exponential post-selection decay past complex-$\varepsilon$ poles even when physical distinguishability $G(T) = O(1)$ (\Cref{prop:distinguish}). While \Cref{rem:nonholo} shows scalar $O(\varepsilon) + O(\varepsilon)^\dagger$ escapes via the pole-free real axis, a real PDE solver receives an $N$-dimensional spatial-field oracle $O_{u_0}, O_{u_0}^\dagger$. Can a coherent non-holomorphic quantum primitive exploit the pole-free real axis of viscous Burgers past $t_*$ without $\Omega(N)$ classical readout or $\sqrt{N}$ amplitude-encoding collapse?
\end{openproblem}

\begin{openproblem}[Escaping the Entangled-Input Block-Encoding Tax]
\Cref{thm:floor} and \Cref{rem:cptp} prove that no state-independent two-copy unitary block encoding or CPTP instrument can reduce the per-collision subnormalization of a symmetric bilinear PDE map below $\|B\|_{\op} > \|B\|_{\inj}$. Can oracle/state-dependent access ($O_{u_0}$) or multi-copy ($m > 2$) approximate protocols restricted to smooth Sobolev balls replace $\|B\|_{\op}$ with $\|B\|_{\inj}$ (or $\|u_0\|_\infty$) at polylogarithmic gate cost?
\end{openproblem}

\bibliographystyle{unsrt}
\bibliography{references}

\clearpage
\appendix
% =============================================================================
% APPENDICES A -- D
% =============================================================================

% -----------------------------------------------------------------------------
\section{Complete Proofs of Theorems 1--3 and Corollary 3.1}
\label{app:proofs_1_3}
% -----------------------------------------------------------------------------

\subsection{Proof of Theorem~\ref{thm:compilation}}
\label{app:proof_thm1}

\paragraph{Part (a): Zero-Mode Padded LCU Identity, Aliasing Bound, and Quadrature Error.}

\begin{proof}[Proof of (a)(i): Exact Zero-Mode Padded LCU Identity]
\noindent\textbf{Step 1 (Initialization and branch action).}
With quadrature nodes $s_i = iT/K$ and step $\Delta t_i = T/K$ ($i=1,\dots,K-1$), initialize the joint register state in
\[
  |\Phi_{\mathrm{in}}\rangle = |0\rangle_{\mathcal{S}} \otimes \bigl(e^{-\nu s_1 |k|^2}|\hat{u}_0\rangle\bigr)_{\mathcal{R}_0} \otimes |0\rangle_{\mathcal{R}_{1..K-1}} \otimes |0\rangle_{\mathcal{A}}, \qquad |\hat{u}_0\rangle = \frac{\hat{u}_0}{n_0}.
\]
Apply $\mathrm{PREP}_W|0\rangle_{\mathcal{S}} = \sum_{A \in \{0,1\}^{K-1}} \sqrt{W_A / S}\, |A\rangle_{\mathcal{S}}$ with $W_A > 0$ and $S = \sum_A W_A$, followed by $\mathrm{SEL} = \sum_A |A\rangle\langle A|_{\mathcal{S}} \otimes U_A$. At each merge stage $i \in \{1,\dots,K-1\}$ (where $\mathcal{R}_0$ has already reached time $s_i$ via its initial $s_1$ step and the preceding $i-1$ intervals $\Delta t_j$):
\begin{itemize}[leftmargin=1.8em,itemsep=2pt]
  \item \emph{Active collision ($a_i = 1$):} $\mathcal{R}_i$ is loaded with $|\hat{u}_0\rangle$ and receives incoming diagonal heat $e^{-\nu s_i |k|^2}$ (operator norm $1$), the Draper modular adder maps $|p\rangle_{\mathcal{R}_0}|q\rangle_{\mathcal{R}_i} \mapsto |p+q\rangle_{\mathcal{R}_0}|q\rangle_{\mathcal{R}_i}$, the collision/outgoing-heat gadget applies $c/\alpha_i$ together with $e^{-\nu\Delta t_i |k|^2}$, and $\mathcal{R}_i$ is projected onto $|+_{M_{\mathrm{in}}}\rangle$ (contributing $M_{\mathrm{in}}^{-1/2}$). Each active stage thus applies the bilinear collision divided by $n_0 \sqrt{M_{\mathrm{in}}}\,\alpha_i$.
  \item \emph{Inactive stage ($a_i = 0$, zero-mode padding):} $\mathcal{R}_i$ stays parked in $|0\rangle_{\mathcal{R}_i}$ ($q = 0$). Its incoming heat gadget satisfies $e^{-\nu s_i \cdot 0^2} = 1$, modular addition of $q = 0$ is the identity on $\mathcal{R}_0$, $\mathcal{R}_0$ advances by outgoing heat $e^{-\nu\Delta t_i |k|^2}$, and unpreparation on $\mathcal{R}_i$ is skipped, so $\langle 0|_{\mathcal{R}_i}|0\rangle_{\mathcal{R}_i} = 1$ with zero norm loss.
\end{itemize}

\smallskip
\noindent\textbf{Step 2 (Branch interference and post-selection).}
Conditioned on branch $A$ and post-selecting $\mathcal{R}_{1..K-1}, \mathcal{A}$ in $|0\rangle$, the unnormalized output on $\mathcal{R}_0$ is
\[
  (I_{\mathcal{R}_0} \otimes \langle 0|_{\mathcal{R}_{1..K-1},\mathcal{A}})\, U_A\, \bigl((e^{-\nu s_1|k|^2}|\hat{u}_0\rangle)_{\mathcal{R}_0}|0\rangle_{\mathcal{R}_{1..K-1},\mathcal{A}}\bigr) = \frac{u_A}{W_A},
\]
with $W_A = n_0 \frac{T^{|A|}}{\binom{K-1}{|A|}} \prod_{i:a_i=1}(n_0\sqrt{M_{\mathrm{in}}}\,\alpha_i)$ in 1D. Grouping $S = \sum_A W_A$ by cardinality $j = |A|$ yields
\[
  S = n_0\sum_{j=0}^{K-1} \frac{T^j (n_0\sqrt{M_{\mathrm{in}}})^j}{\binom{K-1}{j}}\, e_j(\alpha_1,\dots,\alpha_{K-1}).
\]
Applying $(\mathrm{PREP}_W^\dagger\otimes I)\mathrm{SEL}(\mathrm{PREP}_W\otimes I)$ and projecting $\mathcal{S},\mathcal{R}_{1..K-1},\mathcal{A}$ onto $|0\rangle$ gives
\[
  |\Psi_{\mathrm{post}}\rangle_{\mathcal{R}_0}
  = \sum_{A \in \{0,1\}^{K-1}} \left(\sqrt{\frac{W_A}{S}}\right)^2 \frac{u_A}{W_A}
  = \frac{1}{S}\sum_{A} u_A
  = \frac{u_K^{\mathrm{quad}}(T)}{S}.
\]
Taking the squared norm gives $\Pacc = \||\Psi_{\mathrm{post}}\rangle_{\mathcal{R}_0}\|_2^2 = \|u_K^{\mathrm{quad}}(T)\|_2^2 / S^2$, with no linear-system condition number, no history-state $1/N_t$ dilution, and no stabilizing spectral shift.
\end{proof}

\begin{proof}[Proof of (a)(ii): Alias-Free Condition and Wrapped Taint-Majorant Bound]
\noindent\textbf{Step 1 (Alias-free band).}
Assume $\operatorname{supp}(\hat{u}_0) \subseteq B(k_{\mathrm{in}})$ and $M_{\mathrm{in}}/2 - 1 \ge k_{\mathrm{in}}$. By induction on $m \ge 1$, $\operatorname{supp}(\hat{x}_m(t)) \subseteq B(m k_{\mathrm{in}})$: $e^{tL}$ is diagonal for $m=1$, and for $m \ge 2$ every nonzero convolution term has $k = p + q$ with $|k|_\infty \le |p|_\infty + |q|_\infty \le j k_{\mathrm{in}} + (m-j)k_{\mathrm{in}} = m k_{\mathrm{in}}$. Hence $M_p/2 - 1 \ge K k_{\mathrm{in}}$ ensures $B(K k_{\mathrm{in}}) \subset B_p = \{-M_p/2,\dots,M_p/2-1\}^d$ strictly, making every modular addition exact integer arithmetic with zero aliasing error.

\smallskip
\noindent\textbf{Step 2 (Wrapped taint-majorant).}
When $M_p/2 - 1 < K k_{\mathrm{in}}$, partition all $m$-tuples $\mathbf{p} = (p_1,\dots,p_m) \in B(k_{\mathrm{in}})^m$ into untainted paths $\mathcal{U}_m$ (all partial sums $s_r = \sum_{\ell=1}^r p_\ell$ equal the wrapped sums $\tilde{s}_r$) and tainted paths $\mathcal{T}_m$. Untainted paths cancel identically in $u_K^{\mathrm{wrap}} - u_K^{\mathrm{exact}}$, so the triangle inequality yields
\[
  \|u_K^{\mathrm{wrap}} - u_K^{\mathrm{exact}}\|_2 \le \sum_{m=1}^K \bigl(\|X_{m,\mathcal{T}}^{\mathrm{wrap,abs}}\|_2 + \|X_{m,\mathcal{T}}^{\mathrm{exact,abs}}\|_2\bigr).
\]
Because $\tilde{s}_r = \operatorname{wrap}_{M_p}(s_r)$ is a minimum-modulus residue modulo $M_p$, $|\tilde{s}_r| \le |s_r|$ unconditionally. Thus each post-wrap heat factor satisfies
\[
  e^{-\nu|\tilde{s}_r|^2\Delta t_r} = e^{\nu(|s_r|^2 - |\tilde{s}_r|^2)\Delta t_r} e^{-\nu|s_r|^2\Delta t_r} \ge e^{-\nu|s_r|^2\Delta t_r}.
\]
In 1D Burgers, $|\tilde{s}_r| \le |s_r|$ also bounds the derivative factor, giving $|a_m^{\mathrm{wrap}}(\mathbf{p})| \le \Gamma_m |a_m^{\mathrm{exact}}(\mathbf{p})|$ with $\Gamma_m := e^{\nu (m k_{\mathrm{in}})^2 T}$.
\end{proof}

\begin{proof}[Proof of (a)(iii): Non-Asymptotic Triad and Quartet Quadrature Bounds]
\noindent\textbf{Step 1 (Order-$2$ triads).}
For $m = 2$, any pair $(p,q)$ with $k = p+q$ has integrand $A_{p,q} e^{\beta_{p,q} s}$, where $\beta_{p,q} = \nu(|p+q|^2 - |p|^2 - |q|^2) = 2\nu(p\cdot q)$. Setting $z = \beta_{p,q} T$, the exact integral is $I_2(z) = T e^{z/2} S(z)$ with $S(z) := \sinh(z/2)/(z/2) \ge 1$.
\begin{itemize}[leftmargin=1.8em,itemsep=2pt]
  \item For $K = 2$ (midpoint rule $Q_2^{(K=2)} = T e^{z/2}$), $-\delta_2^{(K=2)}(z) = 1 - 1/S(z) \ge 0$. With $x = |z|/2 \ge 0$, the bound $1 - 1/S(z) \le z^2/24$ is equivalent to $(1 - x^2/6)\sinh x \le x$, which is trivial for $x \ge \sqrt{6}$ and holds for $0 \le x < \sqrt{6}$ because
  \[
    \left(1 - \frac{x^2}{6}\right)\sinh x = x + \sum_{n=1}^\infty x^{2n+1}\frac{6 - 2n(2n+1)}{6(2n+1)!} \le x
  \]
  (the $n=1$ term vanishes and $6 - 2n(2n+1) < 0$ for all $n \ge 2$).
  \item For $K = 3$ (two-node rule $Q_2^{(K=3)} = T e^{z/2}\cosh(z/6)$), set $x = |z|/6 \ge 0$. Then $S(6x) - \cosh x = \sum_{n=1}^\infty \frac{3^{2n} - (2n+1)}{(2n+1)!} x^{2n} \ge 0$, and $(1-x^2)S(6x) - \cosh x \le 0$ for all $x \ge 0$ (trivial for $x \ge 1$; for $0 \le x < 1$, the $n=0,1$ terms vanish and every $n \ge 2$ coefficient $\frac{3^{2n-2}(9 - 2n(2n+1)) - (2n+1)}{(2n+1)!}$ is strictly negative). Thus $0 \le -\delta_2^{(K=3)}(z) \le z^2/36$.
\end{itemize}
Since $|p\cdot q| \le d k_{\mathrm{in}}^2$, we have $|z| \le 2d\nu k_{\mathrm{in}}^2 T$, giving $z^2/24 \le \frac{d^2}{6}(\nu k_{\mathrm{in}}^2 T)^2$ and $z^2/36 \le \frac{d^2}{9}(\nu k_{\mathrm{in}}^2 T)^2$.

\smallskip
\noindent\textbf{Step 2 (Order-$3$ quartets).}
For $m = 3$, $K = 3$, any triple $(p,q,r)$ with $k_1 = p+q$, $k = k_1+r$ has simplex integral $I_3(a,b) = \iint_{0 < s_1 < s_2 < T} e^{a s_1 + b s_2}\,ds_1\,ds_2$ ($a = 2\nu(p\cdot q)$, $b = 2\nu(r\cdot k_1)$) and centroid rule $Q_3(a,b) = \frac{T^2}{2} e^{aT/3 + 2bT/3}$. Setting $u = aT$, $v = bT$, and $(X,Y) = (S_1/T - 1/3, S_2/T - 2/3)$ for $(S_1/T, S_2/T)$ uniform on $\{0 < \tau_1 < \tau_2 < 1\}$, we obtain $I_3/Q_3 = \mathbb{E}[e^{W}]$ where $W = uX + vY$ satisfies
\begin{align*}
  \mathbb{E}[W] &= 0, \qquad \mathbb{E}[W^2] = \frac{u^2 + uv + v^2}{18}, \\
  |W| &\le M_{u,v} := \max\!\left(\left|-\frac{u}{3}-\frac{2v}{3}\right|,\ \left|-\frac{u}{3}+\frac{v}{3}\right|,\ \left|\frac{2u}{3}+\frac{v}{3}\right|\right).
\end{align*}
Jensen's inequality gives $I_3/Q_3 \ge 1$, while $e^w \le 1 + w + \frac{w^2}{2}e^M$ for $|w| \le M$ yields
\[
  1 \le \frac{I_3(a,b)}{Q_3(a,b)} \le 1 + \frac{u^2 + uv + v^2}{36} e^{M_{u,v}}
  \implies
  0 \le 1 - \frac{Q_3(a,b)}{I_3(a,b)} \le \frac{u^2 + uv + v^2}{36} e^{M_{u,v}}.
\]
Since $|a| \le 2d\nu k_{\mathrm{in}}^2$ and $|b| \le 4d\nu k_{\mathrm{in}}^2$, we have $a^2+ab+b^2 \le 28 d^2(\nu k_{\mathrm{in}}^2)^2$.
\end{proof}

\paragraph{Part (b): Fused 1D Derivative--Heat LCU, Bound~\eqref{eq:G}, and Sum/Difference Splitting.}

\begin{proof}[Proof of (b)]
\noindent\textbf{Step 1 ($k_{\max}$-free normalization).}
For $a = \nu\Delta t > 0$, differentiating $e^{-ak^2} = (4\pi a)^{-1/2}\int_{-\infty}^{\infty} e^{-\xi^2/(4a)} e^{i\xi k}\,d\xi$ under the integral sign (justified by dominated convergence) and multiplying by $i/(4a)$ gives
\[
  -\frac{i}{2} k e^{-ak^2} = \int_{-\infty}^{\infty} w(\xi) e^{i\xi k}\,d\xi, \qquad w(\xi) = -\frac{\xi}{4a\sqrt{4\pi a}} e^{-\xi^2/(4a)}.
\]
Substituting $u = \xi^2/(4a)$ yields $\|w\|_{L^1(\mathbb{R})} = \frac{1}{\sqrt{4\pi a}}\int_0^\infty e^{-u}\,du = \frac{1}{2\sqrt{\pi\nu\Delta t}}$, independent of $k_{\max}$ and $M$. For the unfused Pauli-$Z$ LCU on $m$-bit two's-complement integers $k = -2^{m-1}b_{m-1} + \sum_{j=0}^{m-2} 2^j b_j$ ($b_j = (1-Z_j)/2$), the expansion $\frac{k}{2} = -\frac{1}{4} + \frac{1}{4}(2^{m-1}Z_{m-1} - \sum_{j=0}^{m-2} 2^j Z_j)$ has $\ell^1$ coefficient norm $\frac{1}{4}(1 + 2^m - 1) = M/4$. Taking the minimum gives $\alpha_{\mathrm{fused}}(\nu,\Delta t) = \min\bigl(\frac{1}{2\sqrt{\pi\nu\Delta t}}, \frac{M}{4}\bigr)$.

\smallskip
\noindent\textbf{Step 2 (Poisson-summation and tail bound~\eqref{eq:G}).}
Let $g(y) := e^{-\delta^2 y^2/(4a)}$, $Y_R := \{j+\frac{1}{2} : |j+\frac{1}{2}| \le \frac{R-1}{2}\}$, $Z_{\mathrm{tail}} := \sum_{y \in (\mathbb{Z}+\frac{1}{2})\setminus Y_R} g(y)$, and $Z_\infty^{\mathrm{lo}} := \frac{\sqrt{4\pi a}}{\delta}(1 - \bar{\eta}(0))$. Applying Poisson summation to the Schwartz function $f(x) = e^{-\delta^2(x+1/2)^2/(4a)} e^{i\delta(x+1/2)k}$ with $\hat{f}(\omega) = e^{\pi i\omega}\frac{\sqrt{4\pi a}}{\delta} e^{-a(k - 2\pi\omega/\delta)^2}$ yields
\[
  N_\infty(k) := \sum_{y \in \mathbb{Z}+1/2} g(y) e^{i\delta y k} = \frac{\sqrt{4\pi a}}{\delta}\bigl(e^{-ak^2} + \eta(k)\bigr), \qquad \eta(k) := \sum_{n \neq 0} (-1)^n e^{-a(k - 2\pi n/\delta)^2}.
\]
For $2\pi/\delta > |k|$, $|\eta(k)| \le \bar{\eta}(k) := 2\sum_{n=1}^\infty e^{-a(2\pi n/\delta - |k|)^2}$. Setting $Z_\infty := N_\infty(0)$ and $h_\infty(k) := N_\infty(k)/Z_\infty$, whenever $\bar{\eta}(0) < 1$ we have $|h_\infty(k) - e^{-ak^2}| \le \frac{\bar{\eta}(k) + \bar{\eta}(0)}{1 - \bar{\eta}(0)}$. Truncating $\mathbb{Z}+\frac{1}{2}$ to $Y_R$ removes $Z_{\mathrm{tail}}$ from the denominator and $N_{\mathrm{tail}}(k)$ ($|N_{\mathrm{tail}}(k)| \le Z_{\mathrm{tail}}$) from the numerator; since $|h_\infty(k)| \le 1$ and $Z_\infty \ge Z_\infty^{\mathrm{lo}} > Z_{\mathrm{tail}}$,
\[
  |h_r(k) - h_\infty(k)| = \left|\frac{h_\infty(k) Z_{\mathrm{tail}} - N_{\mathrm{tail}}(k)}{Z_\infty - Z_{\mathrm{tail}}}\right| \le \frac{2 Z_{\mathrm{tail}}}{Z_\infty^{\mathrm{lo}} - Z_{\mathrm{tail}}}.
\]
Combining both bounds by the triangle inequality yields the explicit discretization bound of Theorem~\ref{thm:compilation}(b):
\begin{equation}
  \bigl|h_r(k) - e^{-ak^2}\bigr| \le \frac{\bar{\eta}(k) + \bar{\eta}(0)}{1 - \bar{\eta}(0)} + \frac{2 Z_{\mathrm{tail}}}{Z_\infty^{\mathrm{lo}} - Z_{\mathrm{tail}}}.
  \tag{G}\label{eq:G}
\end{equation}

\smallskip
\noindent\textbf{Step 3 (Sum/difference heat splitting and Gaussian-weighted projection).}
By the parallelogram identity $p^2 + q^2 = \frac{1}{2}[(p+q)^2 + (p-q)^2]$, with $k = p+q$ and $p-q = k-2q$,
\[
  -\frac{i}{2}(p+q)e^{-\nu\Delta t(p+q)^2} e^{-\nu s(p^2+q^2)}
  = \left(-\frac{i}{2}k e^{-\nu(\Delta t + s/2)k^2}\right) e^{-\frac{\nu s}{2}(k-2q)^2}.
\]
Under sum/difference splitting, the contractive difference Gaussian $e^{-\frac{\nu s}{2}(k-2q)^2} \in (0,1]$ is implemented with normalization $1$ via joint phase kicks $e^{iy\delta k}\otimes e^{-2iy\delta q}$, followed by $\langle +_M|$ on $\mathcal{R}_1$ and the fused gadget with $\Delta t \mapsto \Delta t + s/2$ (a $\sqrt{2/3}$ factor at $s = \Delta t = T/2$). Under Gaussian-weighted projection, replacing $\langle +_M|$ by a $k$-controlled projection onto the normalized Gaussian $|\gamma_k\rangle = C_k^{-1}\sum_q e^{-\frac{\nu s}{2}(k-2q)^2}|q\rangle$ ($C_k = \sqrt{\sum_q e^{-\nu s(k-2q)^2}}$) replaces $\sqrt{M}$ by $C_{\max} = \max_k C_k$, tightening the normalization by $C_{\max}/\sqrt{M}$.
\end{proof}

\paragraph{Part (c): Symmetrized 2D Vorticity / Biot--Savart Kernel.}

\begin{proof}[Proof of (c)]
Relabeling $(p,q) \leftrightarrow (q,p)$ in $F_2(a,b) + F_2(b,a)$ and using $p \times q = -(q \times p)$ gives
\[
  c_{\mathrm{sym}}(p,q) = \frac{1}{2}(q\times p)\bigl(|p|^{-2} - |q|^{-2}\bigr) \qquad (p,q \neq 0),
\]
and $0$ if $p=0$ or $q=0$, vanishing whenever $|p|=|q|$ or $p \parallel q$. Partition $B_1 = S_0 \sqcup S_1 \sqcup S_2$ with $|S_0|=1$ ($|p|^2=0$), $|S_1|=4$ ($|p|^2=1$), and $|S_2|=4$ ($|p|^2=2$). The $S_0$-pairs ($17$) and same-shell pairs $S_1\times S_1 \cup S_2\times S_2$ ($32$) give $49$ zeros, while the $32$ cross-shell pairs $(S_1\times S_2)\cup(S_2\times S_1)$ have $|q\times p|=1$ and $||p|^{-2}-|q|^{-2}|=\frac{1}{2}$, splitting evenly by $(p_x,p_y)\mapsto(-p_x,p_y)$ into $16$ values $+\frac{1}{4}$ and $16$ values $-\frac{1}{4}$. On $B_1\times B_2$, checking shells $|p|^2\in\{1,2\}$ against $|q|^2\in\{1,2,4,5,8\}$ yields $\max_{B_1\times B_2}|c_{\mathrm{sym}}| = \frac{7}{8}$ (attained at $p=(1,0)$, $q=(2,2)$) across $15$ distinct values ($7$ nonzero magnitudes). With uniform-$9$ input-copy projection ($\sqrt{9}=3$), merge-1 normalization drops from $2\cdot 1\cdot \|\chi_x\|_{2,B_1} = 2\sqrt{3}$ (unsymmetrized) to $\alpha_1^{\mathrm{sym}} = \frac{3}{4}$ (exact ratio $\frac{8}{\sqrt{3}} \approx 4.6188\times$), and at merge~2, $\alpha_A^{\mathrm{sym}} + \alpha_B^{\mathrm{sym}} = 2\cdot 3\cdot \frac{7}{8} = \frac{21}{4} = 5.25$.
\end{proof}

% -----------------------------------------------------------------------------
\subsection{Proof of Theorem~\ref{thm:floor} and Remark~\ref{rem:cptp}}
\label{app:proof_thm2}

\begin{proof}[Proof of Theorem~\ref{thm:floor}]
\noindent\textbf{Step 1 (Block-encoding floor via polarization).}
Let $\Pi_{\mathrm{in}}:\Psi\mapsto \Psi\otimes|0\rangle_{\mathrm{anc}}$ (isometry) and $\Pi_{\mathrm{out}}:\Phi\mapsto (I_{\mathcal{H}_{\mathrm{out}}}\otimes\langle 0|_{\mathrm{trash}})\Phi$ (co-isometry), so $M := \Pi_{\mathrm{out}} U \Pi_{\mathrm{in}}$ satisfies $\|M\|_{\mathrm{op}} \le 1$. If $M(\psi\otimes\phi) = \alpha^{-1} B(\psi\otimes\phi)$ on all product states, linearity over the spanning set of product tensors forces $M = \alpha^{-1}B$, hence $\alpha \ge \|B\|_{\mathrm{op}}$. If $\mathcal{H}_A=\mathcal{H}_B=\mathcal{H}$, $B$ is symmetric, and the identity holds only on identical-copy product states $\psi\otimes\psi$, then polarization
\[
  \frac{1}{2}(\psi\otimes\phi + \phi\otimes\psi) = \frac{1}{2}\bigl((\psi+\phi)^{\otimes 2} - \psi^{\otimes 2} - \phi^{\otimes 2}\bigr)
\]
shows $\{\psi^{\otimes 2}\}$ spans $\operatorname{Sym}^2(\mathcal{H})$. Since symmetric $B$ vanishes on $\Lambda^2(\mathcal{H}) = \operatorname{Sym}^2(\mathcal{H})^\perp$, we have $\|B|_{\operatorname{Sym}^2(\mathcal{H})}\|_{\mathrm{op}} = \|B\|_{\mathrm{op}}$, yielding $\alpha \ge \|B\|_{\mathrm{op}}$.

\smallskip
\noindent\textbf{Step 2 (Closed-form operator norm and entangled witness).}
In the Fourier basis, $B_{k,(p,q)} = w(p,q)\mathbf{1}_{p+q=k}$ has rows with pairwise disjoint supports, so $(BB^\dagger)_{k,k'} = \delta_{k,k'}\sum_{p+q=k}|w(p,q)|^2$ is diagonal. Hence $\|B\|_{\mathrm{op}} = \max_k \sigma_k$ with $\sigma_k = (\sum_{p+q=k}|w(p,q)|^2)^{1/2}$, attained by $\Psi^* = \sigma_{k^*}^{-1}\sum_{p+q=k^*}\overline{w(p,q)}|p\rangle\otimes|q\rangle$ (which lies in $\operatorname{Sym}^2(\mathcal{H})$ whenever $w(p,q)=w(q,p)$).

\smallskip
\noindent\textbf{Step 3 (Exact 1D Burgers separation).}
Each $k \in \mathbb{Z}_M$ has $M$ cyclic pairs of weight $|\kappa_k|/2$, so $\|B_0\|_{\mathrm{op}} = \frac{M}{4}\sqrt{M}$ (at $k^* = -M/2$). For any unit vectors $\psi,\phi$, Cauchy--Schwarz gives $|\sum_{p+q\equiv k}\psi_p\phi_q| \le 1$, so
\[
  \|B_0(\psi\otimes\phi)\|_2^2 \le \frac{1}{4}\sum_{k=-M/2}^{M/2-1} k^2 = \frac{M(M^2+2)}{48},
\]
attained with equality by the flat Fourier state $\psi_p = \phi_p = M^{-1/2}$. Thus $\|B_0\|_{\mathrm{op}}/\|B_0\|_{\mathrm{inj}} = \sqrt{3M^2/(M^2+2)} \to \sqrt{3}$.

\smallskip
\noindent\textbf{Step 4 (Exact 2D Navier--Stokes separation on $B_1\times B_1$).}
By Theorem~\ref{thm:compilation}(c), each inner axial mode $k\in S_1$ has $4$ active pairs of magnitude $\frac{1}{4}$ (row norm $\frac{1}{2}$), while each outer mode has $2$ pairs (row norm $\sqrt{2}/4$), so $\|B_{\mathrm{2D},B_1}\|_{\mathrm{op}} = \frac{1}{2}$ with Schmidt-rank-4 witness $\Psi^*$ at $k^*=(0,1)$. For any unit vector $\psi\in\mathbb{C}^9$, decompose its axial components $x_\pm = \psi_{(\pm 1,0)}$, $y_\pm = \psi_{(0,\pm 1)}$ ($A_x = |x_+|^2+|x_-|^2$, $A_y = |y_+|^2+|y_-|^2$, $\alpha^2 = A_x+A_y$) and diagonal components $d_{\sigma_1\sigma_2}$ ($D_{\mathrm{top}}+D_{\mathrm{bot}} = D_{\mathrm{right}}+D_{\mathrm{left}} = \beta^2$, $\alpha^2+\beta^2\le 1$). Writing $\|B(\psi\otimes\psi)\|_2^2 = S_x + S_y$, Cauchy--Schwarz bounds the inner-mode term of $S_x$ by $\frac{1}{4}A_x\beta^2$ while $|u-v|^2 \le 2(|u|^2+|v|^2)$ bounds it by $\frac{1}{2}(|x_+|^2 D_{\mathrm{left}} + |x_-|^2 D_{\mathrm{right}})$; averaging both bounds cancels left/right asymmetry to give $S_x \le \frac{3}{8}A_x\beta^2$ and identically $S_y \le \frac{3}{8}A_y\beta^2$. Thus
\[
  \|B(\psi\otimes\psi)\|_2^2 \le \frac{3}{8}\alpha^2\beta^2 \le \frac{3}{32},
\]
attained by $\psi^* = \frac{1}{2}(|(1,0)\rangle+|(-1,0)\rangle+|(-1,1)\rangle-|(1,1)\rangle)$. The same shell splitting on $B(\psi\otimes\phi) = B(\psi_1\otimes\phi_2) + B(\psi_2\otimes\phi_1)$ yields $\|B_{\mathrm{2D},B_1}\|_{\mathrm{prod}} = \|B_{\mathrm{2D},B_1}\|_{\mathrm{inj}} = \frac{\sqrt{6}}{8}$ and ratio $\sqrt{8/3}$.

\smallskip
\noindent\textbf{Step 5 (Extension to CPTP instruments, Remark~\ref{rem:cptp}).}
Any state-independent 2-copy CPTP instrument with acceptance Kraus operators $\{K_a\}$ satisfying $\sum_a K_a^\dagger K_a \le I$ and $\sum_a K_a(\Psi\Psi^\dagger)K_a^\dagger = \alpha^{-2} B\Psi\Psi^\dagger B^\dagger$ for all $\Psi\in\operatorname{Sym}^2(\mathcal{H})$ satisfies
\[
  \alpha^{-2}\|B\Psi\|_2^2 = \operatorname{Tr}\!\left(\sum_a K_a^\dagger K_a\, \Psi\Psi^\dagger\right) \le \|\Psi\|_2^2,
\]
whence $\alpha \ge \|B|_{\operatorname{Sym}^2(\mathcal{H})}\|_{\mathrm{op}} = \|B\|_{\mathrm{op}}$.
\end{proof}

% -----------------------------------------------------------------------------
\subsection{Proof of Theorem~\ref{thm:qham} and Corollary~\ref{cor:classical_access}}
\label{app:proof_thm3}

\begin{proof}[Proof of Theorem~\ref{thm:qham} and Corollary~\ref{cor:classical_access}]
\noindent\textbf{Step 1 (Carleman--Dyson exactness).}
For $1 \le j \le m \le K$, define
\[
  z_{j,m}(t) := \sum_{\substack{m_1+\dots+m_j=m \\ m_r\ge 1}} x_{m_1}(t)\otimes\cdots\otimes x_{m_j}(t), \qquad z_j(t) := \sum_{m=j}^K z_{j,m}(t).
\]
Differentiating $z_{j,m}$ using $\dot{x}_1 = L x_1$ and $\dot{x}_r = L x_r + \sum_{a+b=r}\widetilde{B}(x_a\otimes x_b)$ yields $\dot{z}_{j,j} = L^{(j)}z_{j,j}$ and $\dot{z}_{j,m} = L^{(j)}z_{j,m} + B^{(j)}z_{j+1,m}$ ($j<m\le K$). Summing over $m$ shows $(z_1,\dots,z_K)$ satisfies the order-$K$ Carleman ODE with $z_j(0) = u_0^{\otimes j}$; by ODE uniqueness, $y_1^{(K)}(t) = z_1(t) = \sum_{m=1}^K x_m(t)$.

\smallskip
\noindent\textbf{Step 2 (Tree decomposition and heat-base equivalence).}
Replacing $u_0 \mapsto \varepsilon u_0$, we have $u_{\mathrm{lin}} = O(\varepsilon)$, $M(t;\varepsilon) = 2 B_{\mathrm{sym}}(u_{\mathrm{lin}}(t;\varepsilon),\cdot) = O(\varepsilon)$, and $B(u_{\mathrm{lin}},u_{\mathrm{lin}}) = O(\varepsilon^2)$. By induction on $r \ge 1$, $v^{(r)}(t;\varepsilon) = O(\varepsilon^{2r})$, so $u_{\mathrm{lin}} + \sum_{r\ge 1} v^{(r)}$ is a well-defined formal power series in $\varepsilon$ solving $\dot{u} = Lu + B(u,u)$. Uniqueness of the formal Maclaurin series yields $u_{\mathrm{lin}} + \sum_{r\ge 1} v^{(r)} = \sum_{m=1}^\infty \varepsilon^m x_m(t)$; truncating at total degree $\le K$ gives $u_{\mathrm{HB}}^{(K)}(t) = \sum_{m=1}^K x_m(t) = y_1^{(K)}(t)$.

By Duhamel's principle, $x_m(t) = \sum_{\tau \in \mathcal{T}_m} \Phi_\tau(t;u_0)$ where $\mathcal{T}_m$ is the set of full planar binary trees with $m$ leaves ($|\mathcal{T}_m| = C_{m-1}$). Expanding the propagator $U(t,s;\varepsilon)$ of $L + \varepsilon M_1(t)$ in its Dyson series gives $v^{(1)}(t;\varepsilon) = \sum_{m=2}^\infty \varepsilon^m c_m(t)$ with $c_2 = \Phi_{[\bullet,\bullet]}$ and
\[
  c_m(t) = \int_0^t e^{(t-s)L}\Bigl(B_{\mathrm{sym}}\bigl(u_{\mathrm{lin}}(s), c_{m-1}(s)\bigr) + B_{\mathrm{sym}}\bigl(c_{m-1}(s), u_{\mathrm{lin}}(s)\bigr)\Bigr)\,ds,
\]
which by induction is the exact sum over all $2^{m-2}$ comb trees $\mathcal{T}_m^{\mathrm{comb}}$ ($m \ge 2$). Since $2^{m-2} = C_{m-1}$ for $m \ge 2$ if and only if $m \in \{2,3\}$, $v^{(1)}$ matches Carleman term-by-term at $K=2,3$ and misses precisely the unique balanced tree $\tau_{\mathrm{bal}} = [[\bullet,\bullet],[\bullet,\bullet]]$ at $K=4$ (which enters via $v^{(2)}$).

\smallskip
\noindent\textbf{Step 3 (Classical-access dichotomy, Corollary~\ref{cor:classical_access}).}
Any $u_0$-independent linear map on $\bigoplus_{m=0}^K V^{\otimes m}$ produces a polynomial of degree $\le K$ in $u_0$. On finite-dimensional $V$, $\|U_p(t,s)\| \le C_L^{p+1} C_M^p (t-s)^p/p!$, so $U(t,s)$ and $v^{(1)}(t)$ are entire functions of $u_0$; whenever infinitely many Dyson terms are nonzero, they are transcendental (infinite degree) and cannot be realized in the fixed-$K$-copy model without classical access to $\bar{u}(t)$ (or unboundedly many copies).
\end{proof}

% =============================================================================
\section{Complete Proofs of Theorems 4--6, Corollary 4.1, and Propositions 5.1 \& 6.1}
\label{app:proofs_4_6}
% -----------------------------------------------------------------------------

\subsection{Proof of Theorem~\ref{thm:wall} and Corollary~\ref{cor:darboux}}
\label{app:proof_thm4}

\begin{proof}[Proof of Theorem~\ref{thm:wall}]
\noindent\textbf{Step 1 (Cole--Hopf meromorphy and $L^2 = L^\infty$ radius).}
With $z = \varepsilon A/(2\nu)$, the Cole--Hopf solution of $u_t + u u_x = \nu u_{xx}$ with $u(x,0;\varepsilon) = \varepsilon A\sin x$ is $u = -2\nu \varphi_x/\varphi$, where the Jacobi--Anger expansion and heat semigroup give
\[
  \varphi(x,t;\varepsilon) = \Phi(z;x,t) = I_0(z) + 2\sum_{n=1}^\infty I_n(z) e^{-\nu n^2 t}\cos(nx),
  \qquad
  \varphi_x = -2\sum_{n=1}^\infty n I_n(z) e^{-\nu n^2 t}\sin(nx).
\]
Using $|I_n(z)| \le e^R (R/2)^n / n!$ on $|z| \le R$, both series converge uniformly on compact sets, so $\varphi,\varphi_x$ are entire in $\varepsilon$ with $\varphi(x,t;0) \equiv 1$ and $u$ is meromorphic. By Weierstrass preparation, near any zero $(x_0,\varepsilon_0)$ of $\varphi$, each local Puiseux branch $\varepsilon = \gamma(x)$ gives $-\frac{1}{2\nu}u = \frac{-k\gamma'(x)}{\varepsilon-\gamma(x)} + \frac{h_x}{h}$; $\gamma'(x)$ cannot vanish identically (otherwise $\varphi(\cdot,t;\varepsilon_0)\equiv 0$, forcing $I_0(z_0)=I_1(z_0)=0$, impossible for $z_0\neq 0$ by the Bessel ODE). Thus every zero of $\varphi(x_0,t;\cdot)$ is a limit of genuine simple poles of $u(x,t;\cdot)$ for $x \in (0,\pi)$, and Cauchy's estimates plus Tonelli's theorem establish $\rho_{L^2}(t) = \rho_{L^\infty}(t) = \min_{x\in[0,\pi]}\min\{|\varepsilon|:\varphi(x,t;\varepsilon)=0\}$.

\smallskip
\noindent\textbf{Step 2 (Exact Hurwitz floor).}
Since $\sup_{x\in\mathbb{R},|z|\le R}|\Phi(z;x,t) - I_0(z)| \le 2 e^R(e^{R/2}-1)e^{-\nu t} \to 0$ uniformly in $x$, and $I_0(z) = J_0(-iz)$ has simple purely imaginary zeros $\pm i j_{0,k}$, Rouch\'e's theorem on $\overline{D(0,R)}$ ($j_{0,1} < R < j_{0,2}$) isolates exactly one simple zero $z_\pm(x,t) \in D(\pm i j_{0,1},\delta)$ for all sufficiently large $t$ and all $x\in\mathbb{R}$. Rescaling by $2\nu/A$ yields $\lim_{t\to\infty}\rho(t) = 2j_{0,1}\nu/A = \rho_\infty$.

\smallskip
\noindent\textbf{Step 3 (Large-$t$ minimum at $x = \pi/2$).}
Set $z_0 = i j_{0,1}$ and $q = e^{-\nu t}$. Expanding $\Phi(z_0+\delta z_+;x,t)=0$ through $O(q^2)$ using $I_0'(z_0)=I_1(z_0)\neq 0$ and the Bessel ODE $I_0''(z_0)=I_1'(z_0)=-z_0^{-1}I_1(z_0)$ gives $\delta_1(x) = -2\cos x$ and $\delta_2(x) = \frac{2i}{j_{0,1}}\cos^2 x$, whence
\[
  |z_+(x,t)| = \sqrt{j_{0,1}^2 + 8 q^2 \cos^2 x + O(q^3)} = j_{0,1} + \frac{4}{j_{0,1}} e^{-2\nu t}\cos^2 x + O(e^{-3\nu t}).
\]
Since $|z_+(x,t)|$ is even in $x-\pi/2$ and $\partial_x^2|z_+(\pi/2,t)| = \frac{8}{j_{0,1}}e^{-2\nu t} + O(e^{-3\nu t}) > 0$, $x = \pi/2$ is the unique global minimizer on $[0,\pi]$ for all sufficiently large $t$. At $x=\pi/2$, odd harmonics vanish and $\Phi(z;\pi/2,t) = I_0(z) - 2 I_2(z)q^4 + O(q^{16})$; using $I_2(z_0) = -\frac{2}{z_0}I_1(z_0) = \frac{2i}{j_{0,1}}I_1(z_0)$ gives $\delta z_+(\pi/2,t) = \frac{4i}{j_{0,1}}e^{-4\nu t} + O(e^{-8\nu t})$, proving
\[
  \rho(t) = \rho_\infty + \frac{8\nu}{A j_{0,1}}e^{-4\nu t} + O(e^{-8\nu t}) > \rho_\infty,
\]
while $\varphi_x(\pi/2,t;\varepsilon_+) = -2i J_1(j_{0,1})e^{-\nu t} + O(e^{-5\nu t}) \neq 0$.

\smallskip
\noindent\textbf{Step 4 (Guaranteed finite-time divergence).}
Whenever $A/\nu > 2 j_{0,1}$, we have $\rho_\infty < 1$, so by Step~2 there exists $t_* \in (0,\infty)$ such that $\rho(t) < 1$ for all $t > t_*$, forcing exponential divergence $\limsup_{m\to\infty}\|x_m\|_{L^2}^{1/m} = \rho(t)^{-1} > 1$, despite global exponential decay $\frac{1}{2}\frac{d}{dt}\|u\|_{L^2}^2 = -\nu\|u_x\|_{L^2}^2 \le -\nu\|u\|_{L^2}^2$.
\end{proof}

\paragraph{Non-degeneracy hypotheses for Corollary~\ref{cor:darboux}.}
Fix $t > 0$ and equip $\mathbb{T} = [0,2\pi)$ with the unnormalized $L^2$ norm $\|f\|_{L^2(\mathbb{T})} := (\int_0^{2\pi} |f(x)|^2\,dx)^{1/2}$. Assume:
\begin{itemize}[leftmargin=1.8em,itemsep=2pt]
  \item \textbf{(H1)} The global minimum $\rho = \rho(t) = \min_{x\in[0,\pi]}\rho(x,t)$ is attained uniquely on $[0,\pi]$ at $x = \pi/2$, where the nearest poles of $u(\pi/2,t;\cdot)$ are a single complex-conjugate pair of simple poles $\varepsilon_\pm(\pi/2) = \pm i\rho$ with nonzero real residue $R_0 := \operatorname{Res}_{\varepsilon=i\rho} u(\pi/2,t;\varepsilon) \in \mathbb{R}\setminus\{0\}$.
  \item \textbf{(H2)} On a neighborhood $I_\delta = (\pi/2-\delta, \pi/2+\delta)$, the smooth simple-pole branch $\varepsilon_*(x)$ through $\varepsilon_*(\pi/2) = i\rho$ (with residue $r_*(x) := \operatorname{Res}_{\varepsilon=\varepsilon_*(x)} u(x,t;\varepsilon)$) and its conjugate $\overline{\varepsilon_*(x)}$ are separated by a uniform radial gap $\Delta > 0$ from all other poles of $u(x,t;\cdot)$ on $\mathbb{T}$.
  \item \textbf{(H3)} At $x = \pi/2$, $|\varepsilon_*(\pi/2+s)| = \rho + \frac{\kappa}{2}s^2 + O(s^4)$ with curvature $\kappa > 0$, and $\arg\varepsilon_*(\pi/2+s) = \frac{\pi}{2} - \omega s + O(s^3)$ with phase slope $\omega \neq 0$.
\end{itemize}
(Theorem~\ref{thm:wall}(2) proves that (H1)--(H3) hold for all sufficiently large $t$.)

\begin{proof}[Proof of Corollary~\ref{cor:darboux}]
\noindent\textbf{Step 1 ($L^\infty$ asymptotic).}
Under (H1)--(H3), subtracting the principal parts of $\varepsilon_*(x)$ and $\overline{\varepsilon_*(x)}$ on $I_\delta = (\pi/2-\delta,\pi/2+\delta)$ and applying Cauchy's estimates on $|\varepsilon| = \rho + \Delta/2$ yields
\[
  x_m(\pi/2+s,t) = -2\operatorname{Re}\!\left(\frac{r_*(\pi/2+s)}{\varepsilon_*(\pi/2+s)^{m+1}}\right) + O\bigl((\rho+\Delta/2)^{-m}\bigr),
\]
and $|x_m(x,t)| = O((\rho+\Delta/2)^{-m})$ outside $I_\delta$. By symmetry $\varepsilon_*(\pi/2-s) = -\overline{\varepsilon_*(\pi/2+s)}$ and $r_*(\pi/2-s) = \overline{r_*(\pi/2+s)}$, we have $R_0 \in \mathbb{R}$ and $|r_*(\pi/2+s)| = |R_0| + O(s^2)$, giving $\|x_m\|_{L^\infty} \le \frac{2|R_0|}{\rho}\rho^{-m}(1 + O(m^{-1}))$. Evaluating at $s=0$ (odd $m$) and at the first oscillation peak $s_1 = \frac{\pi}{2(m+1)\omega}$ (even $m$) matches this bound to $1 + O(m^{-1})$.

\smallskip
\noindent\textbf{Step 2 ($L^2$ Laplace saddle-point integral).}
For $L^2(\mathbb{T})$, $\|x_m\|_{L^2}^2 = 2\int_0^\pi |x_m(x,t)|^2\,dx$. Restricting to $|s| \le \delta_m = m^{-1/2}\log m$ (the tail is $O(e^{-c(\log m)^2}\rho^{-2m})$) and substituting $u = \sqrt{(m+1)\kappa/\rho}\,s$, we obtain
\[
  \|x_m\|_{L^2}^2 = 2 \cdot \frac{4 R_0^2}{\rho^{2(m+1)}}\sqrt{\frac{\rho}{(m+1)\kappa}} \int_{-\infty}^\infty e^{-u^2}\frac{1\pm\cos(2\beta_m u + O(m^{-1/2}u^3))}{2}\bigl(1 + O(m^{-1}(u^2+u^4))\bigr)\,du,
\]
where $\beta_m = \omega\sqrt{(m+1)\rho/\kappa} = \Theta(m^{1/2})$. Integrating by parts twice bounds the oscillatory integral by $O(\beta_m^{-2}) = O(m^{-1})$, while $\int_{-\infty}^\infty e^{-u^2}\,du = \sqrt{\pi}$. Taking the square root yields $\|x_m\|_{L^2} = \frac{2|R_0|}{\rho}(\frac{\pi\rho}{\kappa})^{1/4} m^{-1/4}\rho^{-m}(1 + O(m^{-1}))$.
\end{proof}

\begin{figure}[htbp]
  \centering
  \includegraphics[width=0.72\textwidth]{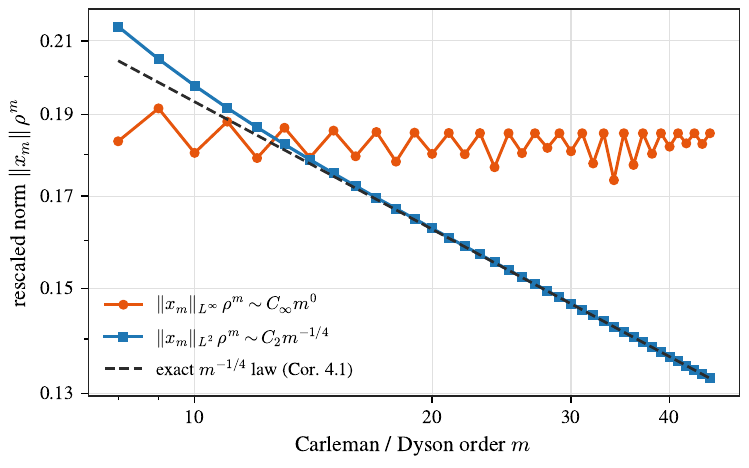}
  \caption{\textbf{Numerical verification of Corollary~\ref{cor:darboux} (1D single-mode Burgers, $T = 1.51$, $\nu = 0.0628$).} Rescaled $L^\infty$ Taylor norms $\|x_m\|_{L^\infty}\rho^m$ oscillate around the flat constant $C_\infty$, whereas $\|x_m\|_{L^2}\rho^m$ follows the exact $m^{-1/4}$ Darboux law (fitted slope $-0.2506$).}
  \label{fig:darboux}
\end{figure}

% -----------------------------------------------------------------------------
\subsection{Proof of Theorem~\ref{thm:nogo} and Proposition~\ref{prop:distinguish}}
\label{app:proof_thm5}

\begin{proof}[Proof of Theorem~\ref{thm:nogo}]
\noindent\textbf{Step 1 (Phase-covariance and Parseval bounds).}
For every $\theta \in [0,2\pi)$, $\||\Psi_{\mathrm{in}}(e^{i\theta})\rangle\| = 1$. Since $U$ is unitary and $\Pi$ is an orthogonal projector, $\alpha^2 \|p(e^{i\theta})\|^2 = \|\Pi U(|\Psi_{\mathrm{in}}(e^{i\theta})\rangle\otimes|0\rangle)\|^2 \le 1$, so $\alpha^2 \le (\max_\theta \|p(e^{i\theta})\|^2)^{-1}$ and
\[
  P_{\mathrm{accept}}(1) = \alpha^2\|p(1)\|^2 \le \frac{\|p(1)\|^2}{\max_\theta\|p(e^{i\theta})\|^2}.
\]
Averaging $\|p(e^{i\theta})\|^2$ over $[0,2\pi)$ gives $\max_\theta\|p(e^{i\theta})\|^2 \ge \sum_{m=0}^K \|p_m\|^2$.

\smallskip
\noindent\textbf{Step 2 (Exact harmonic measure).}
Rescale $\Omega_1 = D(0,r_1)\setminus[0,r_1]$ by $\zeta = z/r_1$ to $\Omega_0 = \mathbb{D}\setminus[0,1]$, sending $z_*=i\rho$ to $\zeta_* = i\tilde\rho$ ($\tilde\rho = \rho/r_1$). Compose three conformal bijections: (i) $w(\zeta) = \sqrt{\zeta}$ ($\arg\zeta\in(0,2\pi)$) maps $\Omega_0 \to \mathbb{D}_+$ with $w_* = \sqrt{\tilde\rho/2}(1+i)$; (ii) $q(w) = \frac{1+w}{1-w}$ maps $\mathbb{D}_+ \to Q_1$ with $\arg q(w) = \arctan\bigl(\frac{2\operatorname{Im}w}{1-|w|^2}\bigr)$; (iii) $W = q(w)^2$ maps $Q_1 \to \mathbb{H}$, sending $E_0 \mapsto (0,+\infty)$ and $\partial\mathbb{D} \mapsto (-\infty,0)$. By conformal invariance of harmonic measure $1 - \frac{1}{\pi}\arg W$,
\[
  \omega(i\rho, [0,r_1]; \Omega_1) = 1 - \frac{2}{\pi}\arctan\!\left(\frac{\sqrt{2\tilde\rho}}{1-\tilde\rho}\right).
\]
For $r_1 \le \rho_1$, $\Omega_1 \subseteq \Omega = D(0,\rho_1)\setminus E_0$, so the harmonic maximum principle gives $\omega(i\rho, E_0;\Omega) \ge \omega(i\rho, E_0;\Omega_1)$.

\smallskip
\noindent\textbf{Step 3 (Pole clearing and Nevanlinna's Two-Constants Theorem).}
Let $a_{-m_1}^{\mathrm{vec}} \neq 0$ be the leading Laurent vector of $u$ at $z_*=i\rho$, set $\ell(v) = \langle a_{-m_1}^{\mathrm{vec}}/\|a_{-m_1}^{\mathrm{vec}}\|, v\rangle$ ($\|\ell\|_*=1$), and let $f(z) = \ell(u(z))$. Let $z_1=z_*,\dots,z_J$ be the finitely many poles of $f$ in $D(0,\rho_1)$ with orders $m_1,\dots,m_J$, and set $q(z) = \prod_{j=1}^J (z-z_j)^{m_j}$ and $h(z) = q(z)(f(z) - \ell(p(z)))$. Then $h$ is holomorphic on $D(0,\rho_1)$ and satisfies:
\begin{itemize}[leftmargin=1.8em,itemsep=2pt]
  \item $|h(z_*)| = \|a_{-m_1}^{\mathrm{vec}}\|\prod_{j=2}^J |z_*-z_j|^{m_j} =: c_* > 0$ (strictly independent of $p$ and $K$);
  \item $|h(x)| \le Q_{E_0}\delta$ on $E_0$, where $Q_{E_0} = \max_{x\in E_0}|q(x)|$;
  \item $|h(z)| \le Q_{\rho_1}(M_f(\rho_1) + M_p)$ on $\partial D(0,\rho_1)$, where $M_p = \max_\theta \|p(e^{i\theta})\|$ (by the maximum modulus principle on $\overline{\mathbb{D}}$).
\end{itemize}
Applying Nevanlinna's Two-Constants Theorem to the subharmonic function $\ln|h(z)|$ at $z_* \in \Omega$ gives
\[
  \ln c_* \le \omega \ln(Q_{E_0}\delta) + (1-\omega)\ln\bigl(Q_{\rho_1}(M_f(\rho_1) + M_p)\bigr)
  \implies
  M_p \ge C_1 \delta^{-\frac{\omega}{1-\omega}} - M_f(\rho_1).
\]
For $0 < \delta < \delta_0$ (with $C_1\delta_0^{-\frac{\omega}{1-\omega}} \ge 2 M_f(\rho_1)$ and $\delta_0 \le \|u(1)\|$), we have $M_p \ge \frac{1}{2}C_1\delta^{-\frac{\omega}{1-\omega}}$ and $\|p(1)\| \le 2\|u(1)\|$, whence $\Pacc(1) \le \frac{16\|u(1)\|^2}{C_1^2}\delta^{\frac{2\omega}{1-\omega}}$. Finally, $\arctan s \le s$ yields $\frac{2\omega}{1-\omega} \ge \frac{\pi(1-\tilde\rho)}{\sqrt{2\tilde\rho}} - 2 = \Omega(\rho^{-1/2})$; substituting $\rho(T) = \Theta(\ReNum^{-1})$ from Theorem~\ref{thm:wall} gives $C\exp(-\Omega(\sqrt{\ReNum}\ln(1/\delta)))$.
\end{proof}

\begin{proof}[Proof of Proposition~\ref{prop:distinguish}]
\noindent\textbf{Step 1 ($L^1$ contraction).}
The tangent perturbation $v = J(t)v_0$ solves $v_t + (uv)_x = \nu v_{xx}$. Multiplying by $\eta_\epsilon'(v)$ for $\eta_\epsilon(v) = \sqrt{v^2+\epsilon^2}$ ($\eta_\epsilon''>0$), integrating over $\mathbb{T}$, integrating $\int u\eta_\epsilon'(v)v_x\,dx = -\int u_x\eta_\epsilon(v)\,dx$ by parts, and noting $|v\eta_\epsilon'(v)-\eta_\epsilon(v)| \le \epsilon$, letting $\epsilon\to 0^+$ yields $\|v(\cdot,T)\|_{L^1} \le \|v_0\|_{L^1}$.

\smallskip
\noindent\textbf{Step 2 (Uniformly bounded zero-mean $L^2$ distinguishability).}
For $\delta u_0 \in L_0^2(\mathbb{T})$, let $\delta U_0$ be its zero-mean antiderivative ($\|\delta U_0\|_{L^2} \le \|\delta u_0\|_{L^2}$ by Poincar\'e; $\|\delta U_0\|_{L^\infty} \le \sqrt{2\pi}\|\delta u_0\|_{L^2}$ by Cauchy--Schwarz). Linearizing Cole--Hopf gives $\delta\varphi_0 = -\frac{1}{2\nu}\varphi_0\delta U_0$, $\delta\varphi(T) = e^{\nu T\partial_x^2}\delta\varphi_0$, and
\[
  v(x,T) = -\frac{2\nu\,\delta\varphi_x(x,T)}{\varphi(x,T)} - u(x,T)\frac{\delta\varphi(x,T)}{\varphi(x,T)}.
\]
By the heat maximum principle ($m_0 \le \varphi \le M_0$, $\|\delta\varphi(T)\|_{L^\infty} \le \|\delta\varphi_0\|_{L^\infty}$) and the Fourier multiplier norm $\|\partial_x e^{\nu T\partial_x^2}\|_{L^2\to L^2} = \sup_{k\ge 1} k e^{-\nu k^2 T}$,
\[
  \|v(T)\|_{L^2} \le \frac{M_0}{m_0}\left(\sup_{k\ge 1} k e^{-\nu k^2 T} + \frac{\sqrt{2\pi}}{2\nu}\|u(T)\|_{L^2}\right)\|\delta u_0\|_{L^2}.
\]
Multiplying by $\|u_0\|_{L^2}/\|u(T)\|_{L^2}$ proves the bound; when $\hat\varphi_1(0) \neq 0$, $\|u(T)\|_{L^2} = \Theta(e^{-\nu T})$ cancels $\sup_{k\ge 1} k e^{-\nu k^2 T} = e^{-\nu T}$ as $T\to\infty$, establishing $\sup_{T\ge 0} G_{\mathrm{zero\text{-}mean}}(T) < \infty$.
\end{proof}

% -----------------------------------------------------------------------------
\subsection{Proof of Theorem~\ref{thm:pinch} and Proposition~\ref{prop:readout}}
\label{app:proof_thm6}

\begin{proof}[Proof of Theorem~\ref{thm:pinch}]
\noindent\textbf{Step 1 (Contour continuation past simple unit-circle zeros).}
Setting $w = e^{ix} \in \mathbb{C}^*$, $\Phi(w;\varepsilon) = \sum_{n\in\mathbb{Z}}\hat\varphi_n(t;\varepsilon) w^n$ is holomorphic on $\mathbb{C}^*\times\mathbb{C}$ for $t>0$, and for $|\varepsilon| < R_{\mathrm{field}}(t)$,
\[
  \hat{u}_k(t;\varepsilon) = -\frac{\nu}{\pi}\oint_{|w|=1}\frac{\Phi_w}{\Phi} w^{-k}\,dw,
  \qquad
  \mathcal{E}(t;\varepsilon) = \frac{2\nu^2 i}{\pi}\oint_{|w|=1} w\left(\frac{\Phi_w}{\Phi}\right)^2 dw.
\]
As $\varepsilon$ moves continuously from $0$, we deform the contour $\Gamma(\varepsilon)$ smoothly whenever a simple zero crosses $|w|=1$ so it remains on the same side of $\Gamma(\varepsilon)$; by Cauchy's theorem, this furnishes the unique analytic continuation until two zeros from opposite sides of $\Gamma(\varepsilon)$ collide at a double zero $\Phi(w_c;\varepsilon_c) = \Phi_w(w_c;\varepsilon_c) = 0$ ($\varphi = \varphi_x = 0$).

\smallskip
\noindent\textbf{Step 2 (Odd-data symmetry).}
For odd $u_0$, $\varphi(-x,t;\varepsilon)=\varphi(x,t;\varepsilon)$, so $\Phi(1/w;\varepsilon)=\Phi(w;\varepsilon)$ and $\varphi_x(x_c,t;\varepsilon)\equiv 0$ at $x_c\in\{0,\pi\}$. Because zeros come in reciprocal pairs $(w, 1/w)$, $\Gamma(\varepsilon)$ can be kept inversion-symmetric, guaranteeing an opposite-side pinch at any non-degenerate zero of $\varphi(x_c,t;\varepsilon)=0$.

\smallskip
\noindent\textbf{Step 3 (Local square-root branch points).}
Near a non-degenerate pinch $(x_c,\varepsilon_c)$, $\varphi(x_c+\xi,t;\varepsilon_c+\Delta) = a\xi^2 + b\Delta + O(\xi^3,\xi\Delta,\Delta^2)$ has two colliding roots $\xi_\pm(\Delta) = \pm\kappa\Delta^{1/2} + O(\Delta)$ ($\kappa = \sqrt{-b/a}$), and $u = -2\nu((\xi-\xi_+)^{-1} + (\xi-\xi_-)^{-1} + R_1(\xi,\Delta))$. Pushing $\Gamma(\varepsilon)$ across $\xi_+(\Delta)$ to a contour $\Gamma'$ bounded away from both roots decomposes the integral into a holomorphic $\Gamma'$ integral (symmetric in $\xi_+,\xi_-$) plus $\pm i\operatorname{Res}_{\xi=\xi_+(\Delta)}$. For $\hat{u}_k$, the residue of $u e^{-ik(x_c+\xi)}$ is $-2\nu e^{-ik(x_c+\xi_+)} = -2\nu e^{-ikx_c}(1 - ik\kappa\Delta^{1/2} + O(\Delta))$, yielding $\mp 2\nu k\kappa e^{-ikx_c}\Delta^{1/2} + O(\Delta)$. For $\mathcal{E}$, expanding $u^2$ shows the double pole $(\xi-\xi_+)^{-2}$ has zero residue while the cross term $\frac{8\nu^2}{(\xi-\xi_+)(\xi-\xi_-)}$ has residue $\frac{8\nu^2}{\xi_+-\xi_-} = \frac{4\nu^2}{\kappa}\Delta^{-1/2} + O(\Delta^{1/2})$, yielding $\pm\frac{4\nu^2 i}{\kappa}\Delta^{-1/2} + O(1)$.

\smallskip
\noindent\textbf{Step 4 (Continuum-vs-grid caveat and large-$t$ separation).}
A finite $N$-point DFT is a finite linear combination of point evaluations $u(x_j,t;\varepsilon)$ and therefore has poles at every zero of $\varphi(x_j,t;\varepsilon)$ (radius $R_{\mathrm{field}}^{(N)} \to R_{\mathrm{field}}$), while for $m \ll N$ the exponential accuracy $O(e^{-cN})$ of the periodic trapezoidal rule keeps the first $m$ discrete Taylor coefficients aligned with the continuum $R_{\mathrm{pinch}}^{-m}$ decay until $(R_{\mathrm{field}}/R_{\mathrm{pinch}})^m \lesssim e^{-cN}$. For $u_0 = A\sin x$, at $x_c = 0$ (and identically at $x_c=\pi$), Theorem~\ref{thm:wall}(2) gives $|z_+(0,t)| = j_{0,1} + \frac{4}{j_{0,1}}e^{-2\nu t} + O(e^{-3\nu t})$, whereas $R_{\mathrm{field}}(t) = \frac{2\nu}{A}(j_{0,1} + O(e^{-4\nu t}))$. Subtracting yields
\[
  R_{\mathrm{pinch}}(t) - R_{\mathrm{field}}(t) = \frac{8\nu}{A j_{0,1}}e^{-2\nu t} + O\!\left(\frac{\nu}{A}e^{-3\nu t}\right). \qedhere
\]
\end{proof}

\begin{proof}[Proof of Proposition~\ref{prop:readout}]
\noindent\textbf{Step 1 (Magnitude-only readout).}
Sampling $n_{\mathrm{tot}}$ shots from $\mathrm{Multinomial}(n_{\mathrm{tot}}; p_0,\dots,p_{N-1},1-\Pacc)$ gives $\operatorname{Var}(\hat{p}_j) = p_j(1-p_j)/n_{\mathrm{tot}}$. The first-order delta method for $|\hat{u}_j| = \sqrt{N}S\sqrt{\hat{p}_j}$ yields $\operatorname{Var}(|\hat{u}_j|) = \frac{NS^2(1-p_j)}{4 n_{\mathrm{tot}}}$. Summing over $j$ and dividing by $\|u\|_2^2 = N S^2 \Pacc$ gives $\varepsilon^2 = \frac{N-\Pacc}{4\Pacc n_{\mathrm{tot}}}$.

\smallskip
\noindent\textbf{Step 2 (Unbiased $\pm c$ signed offset-pair readout).}
For zero-mean $u$, $\frac{1}{N}\sum_j (u_j\pm c)^2 = \operatorname{rms}(u)^2 + c^2$, so both $\pm c$ circuits share $P_c = (\operatorname{rms}(u)^2 + c^2)/S_c^2$. With $n_{\mathrm{tot}} = 2n$, $\hat{u}_j = (\hat{a}_j^+ - \hat{a}_j^-)/(4c)$ is exactly unbiased with $\sum_j \operatorname{Var}(\hat{u}_j) = \frac{N^2 S_c^4 P_c}{8c^2 n}\Xi$, where $\Xi = 1 - \frac{1}{2P_c}\sum_j((p_j^+)^2 + (p_j^-)^2) \in [1-P_c, 1]$. Substituting $S_c^2 = (\operatorname{rms}(u)^2 + c^2)/P_c$, $\gamma = c^2/\operatorname{rms}(u)^2$, and $n = n_{\mathrm{tot}}/2$ gives
\[
  n_{\mathrm{tot}} = \frac{N(1+\gamma)^2}{4\gamma P_c\varepsilon^2}\Xi,
\]
uniquely minimized at $\gamma^* = 1$ with $(1+\gamma^*)^2/(4\gamma^*) = 1$.

\smallskip
\noindent\textbf{Step 3 (Continuum observables).}
The acceptance flag is $\mathrm{Bernoulli}(\Pacc)$ and the Fourier-mode outcome is $\mathrm{Bernoulli}(\Pacc\tilde{p}_k)$, yielding exact relative variances $\frac{1-\Pacc}{\Pacc n_{\mathrm{tot}}}$ and $\frac{1-\Pacc\tilde{p}_k}{\Pacc\tilde{p}_k n_{\mathrm{tot}}}$, both completely independent of $N$.
\end{proof}

% =============================================================================
\section{Circuit Compilation Details and Independent Verification Manifest}
\label{app:verification}
% -----------------------------------------------------------------------------

All 16 compiled circuits (4 benchmark families $\times$ 4 variants: base nonlinear circuit, matched-acceptance linear control \texttt{\_pmatch}, and signed offset pair \texttt{\_offsetp}/\texttt{\_offsetm}) are compiled to a native single-qubit and $ZZ$-rotation gate set supporting mid-circuit measurement and reset. No circuit has been executed on quantum hardware or hosted cloud emulators; all verification is exact statevector simulation or noiseless local shot-sampling simulation:
\begin{enumerate}[leftmargin=1.8em,itemsep=3pt]
  \item \textbf{Independent exact statevector verification:} A standalone statevector simulator written independently of the circuit-builder codebase parses all 16 exported circuit JSONs and post-selects every acceptance measurement. Across all 16 circuits, $P_{\mathrm{accept}}$ matches builder metadata to $10$ significant digits; field errors against independent references ($4096$-point Cole--Hopf in 1D; $64^2$ dealiased spectral RK4 in 2D) are $1.22\%$ (\texttt{B1-K3}, $8$-pt; $1.66\%$ trig-interpolated $64$-pt), $1.58\%$ (\texttt{B2-K3}), $1.97\%$ (\texttt{NS-a}), and $1.79\%$ (\texttt{NS-b}); every \texttt{\_pmatch} control reproduces the exact linear heat solution to $0.00\%$ with $P_{\mathrm{accept}}$ matched to $10^{-14}$; and every offset pair reproduces the signed field with zero sign errors.
  \item \textbf{Binary reproducibility and round-trip tests:} All 16 compiled circuit binaries rebuild byte-identically to their SHA-256 manifest hashes; all $8/8$ converter round-trip tests (gate conventions, LSB-first bit order, mid-circuit measure/reset, and mutant rejection) pass.
  \item \textbf{Noiseless shot-sampling simulation:} \Cref{tab:shotsim} reports the $\chi^2$ goodness-of-fit tests comparing shot-sampling histograms (plus rejection counts) of the exact compiled circuit binaries against the exact statevector distributions. All four benchmark circuits are statistically consistent with exact simulation ($p \in [0.16, 0.93]$).
  \item \textbf{Theorem proof verification scripts:} Standalone numerical verification scripts independently check all inequalities in Theorems~1--6 (including SVD vs.\ injective-norm optimizations, the $K=4$ balanced tree $21.3\%$ fraction, the $O(e^{-4\nu t})$ floor approach to ratio $1.000000$ at $t=80$, the Darboux exponent $-0.2506$ vs.\ $-0.2500$, the conformal harmonic measure to $2.22\times 10^{-16}$, and the resolution of the early-time energy-radius discrepancy as float64 Cauchy-FFT roundoff).
\end{enumerate}

\begin{table}[htbp]
\centering
\caption{\textbf{Noiseless shot-sampling simulation of the compiled benchmark circuits and exact native two-qubit ($ZZ$-rotation) gate counts.} No quantum hardware runs were performed.}
\label{tab:shotsim}
\footnotesize
\setlength{\tabcolsep}{5pt}
{\rowcolors{2}{white}{tabstripe}
\begin{tabularx}{\textwidth}{l c c c c c L}
\ttoprule
\rowcolor{tabheadbg}
\thead{Circuit} & \thead{Qubits} & \thead{Native 2q (base / off.)} & \thead{Shots} & \thead{Accepted} & \thead{Exact $\Pacc$} & \thead{$\chi^2 / \mathrm{dof}$ ($p$-value)} \\
\tmidrule
\texttt{B1-K3} & 12 & 182 / 192 & 20{,}000 & 4{,}422 & 0.2180 & $4.4 / 6$ ($p = 0.62$) \\
\texttt{B2-K3} & 16 & 299 / 321 & 10{,}000 & 532 & 0.0511 & $9.2 / 12$ ($p = 0.69$) \\
\texttt{NS-a} & 13 & 170 / 171 & 20{,}000 & 9{,}358 & 0.4688 & $39.8 / 54$ ($p = 0.93$) \\
\texttt{NS-b} & 14 & 438 / 439 & 10{,}000 & 913 & 0.0951 & $42.3 / 34$ ($p = 0.16$) \\
\tbottomrule
\end{tabularx}}
\end{table}

% =============================================================================
\section{Classical QTT/MPS Baseline Details}
\label{app:qtt}
% -----------------------------------------------------------------------------

For completeness, we also benchmarked a classical quantized tensor-train / matrix product state (QTT/MPS) solver (following Gourianov et al.~\cite{Gourianov2022NCS}) using $4$th-order finite differences and Lawson RK4. In 1D viscous Burgers ($n=10$, $N=1024$), bond dimension $\chi=4$ achieves relative $L^2$ error $1.9\times 10^{-4}\text{--}2.8\times 10^{-3}$, $\chi=6$ achieves $\le 2.9\times 10^{-6}$, and $\chi=8$ reaches the finite-difference floor ($6.8\times 10^{-8}$ at $T = 1.88$ in $7.4\,\mathrm{s}$). In 2D NS (\texttt{NS-a}, $64^2$, $T=0.6$), $\chi=4,8,12$ achieve $8.5\times 10^{-3}$, $3.9\times 10^{-5}$, and $1.04\times 10^{-6}$, respectively. Across all benchmark configurations, the classical QTT/MPS solver requires $2.0\times 10^2\times$ to $1.5\times 10^5\times$ more instrumented FLOPs than the classical spectral ETDRK4 solver. Because comparing quantum 2q-gate$\cdot$shots against unminimized QTT/MPS FLOPs is both unit-mismatched and sensitive to bond-dimension tuning (e.g., at $T = 0.377$, unminimized QTT at $n=6,\chi=3$ uses $2.34\times 10^6$ FLOPs versus $2.1\text{--}4.4\times 10^6$ noiseless DC 2q-gate$\cdot$shots), we make no cost-ordering claim between DC and QTT/MPS; the decisive classical baseline in \Cref{tab:classical} is spectral ETDRK4.

\end{document}